\documentclass[sigconf]{acmart} 

\usepackage[table]{xcolor}
\usepackage{booktabs}      
\usepackage{algorithm}
\usepackage{algorithmic}

\usepackage{graphicx}       
\usepackage{multirow}       
\AtBeginDocument{%
  }

\setcopyright{none}
\renewcommand{\footnotetextcopyrightpermission}[1]{}
\begin{document}


\title{PairLens: Uncloaking the Secret Representation Space of Linearly Obfuscated LLMs}

\author{Shiyu Miao}
\email{shiyumiao@smail.nju.edu.cn}
\affiliation{%
  \institution{State Key Laboratory of Novel Software Technology, Nanjing University}
  \city{Nanjing}
  \state{Jiangsu}
  \country{China}
}

\author{Ziyi Wu}
\email{502026330056@smail.nju.edu.cn}
\affiliation{%
  \institution{State Key Laboratory of Novel Software Technology, Nanjing University}
  \city{Nanjing}
  \state{Jiangsu}
  \country{China}
}

\author{Zirui Huang}
\email{huangzirui@smail.nju.edu.cn}
\affiliation{%
  \institution{State Key Laboratory of Novel Software Technology, Nanjing University}
  \city{Nanjing}
  \state{Jiangsu}
  \country{China}
}

\author{Tianshuo Zheng}
\email{221501001@smail.nju.edu.cn}
\affiliation{%
  \institution{School of Mathematics, Nanjing University}
  \city{Nanjing}
  \state{Jiangsu}
  \country{China}
}

\author{Yunlong Mao}
\authornote{Corresponding author.}
\email{maoyl@nju.edu.cn}
\affiliation{%
  \institution{State Key Laboratory of Novel Software Technology, Nanjing University}
  \city{Nanjing}
  \state{Jiangsu}
  \country{China}
}

\author{Sheng Zhong}
\email{zhongsheng@nju.edu.cn}
\affiliation{%
  \institution{State Key Laboratory of Novel Software Technology, Nanjing University}
  \city{Nanjing}
  \state{Jiangsu}
  \country{China}
}

\renewcommand{\shortauthors}{Miao et al.}

\begin{abstract}

Outsourced LLM inference meets the computational demands of modern models but raises critical privacy concerns, as exposed hidden states can be inverted to reconstruct prompts and responses.
Recent defenses protect hidden states by obfuscating them into a private representation space via joint model-embedding obfuscation. However, residual connections across cloud-executed layers enforce a structural vulnerability: intermediate representations must share a global invertible linear transformation to preserve additive consistency.
Exploiting this shared structure, we introduce \textit{PairLens}, an attack that recovers the secret transformation from corresponding hidden states of the original and obfuscated models.
Notably, \textit{PairLens} requires only a tiny-even single-digit-set of known token correspondences: driving identical computation flows through both models yields abundant corresponding hidden states to compromise the entire secret representation space. To actively expand these correspondences, we further propose \textit{EchoProbe}, a novel active statistical attack that probes behavioral consistency directly across model checkpoints. Free from user-interaction collection, our attack reconstructs prompts and responses under every obfuscated snapshot even when clients frequently rotate keys. We further adapt \textit{PairLens} to split-inference settings and Mixture-of-Experts (MoE) architectures. Extensive evaluations across seven dense and five large-scale MoE LLMs demonstrate high-fidelity reconstruction---achieving token recovery rates of at least $63.2\%$ and up to $97.2\%$ across all evaluated models and datasets---and strong noise robustness, exposing fundamental vulnerabilities in linear transformation-based obfuscation.

\end{abstract}

\ccsdesc[500]{Security and privacy~Privacy-preserving protocols}
\ccsdesc[500]{Computing methodologies~Artificial intelligence}

\keywords{Large Language Models, Data Reconstruction Attack, Representation Inversion, Linear Estimation Problem} 


\maketitle
\pagestyle{plain}


\section{Introduction}
The substantial computational demands of modern large language models (LLMs) make outsourced inference~\cite{mlaas1} an attractive alternative to local deployment. However, outsourcing execution raises critical privacy concerns, as exposed tokens and hidden states allow untrusted providers to recover prompts and responses~\cite{depth_gives, hidden_no_more, bisr}.

Existing defenses for private outsourced LLM inference broadly follow two paradigms: (1)~cryptographic protocols~\cite{fhe1, fhe2} or Trusted Execution Environments (TEEs)~\cite{tee1, tee2, tee3}, which impose steep latency overheads or specialized hardware requirements, and (2)~lightweight obfuscation, which incurs negligible runtime overhead. Within lightweight obfuscation, compared with noise-injection obfuscation satisfying differential privacy~\cite{dp, dp-forward, dp-sgd, sap, privtune} that severely degrade generation quality, \textit{Linear Transformation-Based Obfuscation}~\cite{twist, covert, stip, conjformer, aloepriv} achieves far superior model utility by mapping hidden states into a private representation space and multiplying by corresponding inverses to restore the underlying computation. This linear obfuscation paradigm-the focus of our attack-has been actively instantiated across outsourcing privacy-preserving LLM inference. 

Within Linear Transformation-Based Obfuscation, existing schemes pair secret hidden-state mappings with compatible weight modifications across two primary outsourcing architectures. In fully cloud-hosted inference, TWIST~\cite{twist} and COVERT~\cite{covert} realize this approach through joint model--token transformation, combining vocabulary permutation, architecture-compatible weight transformations, and calibrated noise. In the split-inference setting~\cite{bisr,gradient_mirage,sap}, STIP~\cite{stip} and ConjFormer~\cite{conjformer} protect hidden states through secret permutation and orthogonal transformations, respectively, both essentially relying on invertible linear transformations to conceal intermediate hidden states.

\begin{figure}[t]
  \centering
 \includegraphics[width=0.94\linewidth]{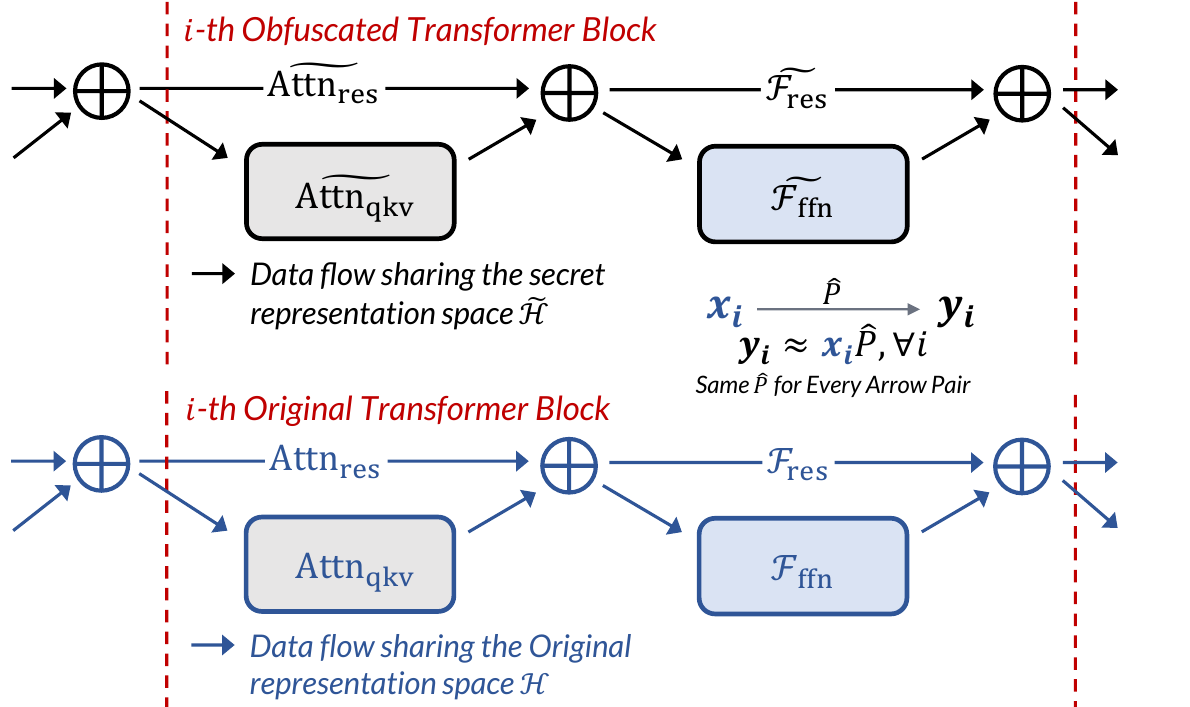}
  \caption{Shared private representation space $\widetilde{\mathcal{H}}$
across residual connections in an obfuscated Transformer block.}
  \label{fig:res}
\end{figure}

However, the residual structure~\cite{resnet} of Transformers~\cite{attention} constrains how these private representation spaces can be constructed. To preserve the correctness of residual additions, both branches must employ the same linear encoding: $(h+u)\widehat{P} = h\widehat{P} + u\widehat{P}$. This consistency propagates across sublayers and consecutive blocks. As illustrated in Figure~\ref{fig:res}, the residual-stream states at the block input, after the attention residual addition, and after the feed-forward residual addition consequently share a common private representation space $\widetilde{\mathcal{H}}$.
Exploiting this shared structure, we introduce \textit{PairLens}, an attack that recovers the secret linear transformation and its right inverse using only a handful of known plaintext--ciphertext pairs. \textit{PairLens} maps obfuscated states $\tilde{h} \in \widetilde{\mathcal{H}}$ back into the original representation space, yielding reconstructed states $\hat{h}$ that can be further exploited by existing hidden-state inversion attacks to recover plaintext inputs.

We design a fully active, user-interaction-free two-stage pipeline comprising \textit{EchoProbe} and \textit{SpaceDecipher}. When vocabulary permutation conceals token identities in cloud-hosted deployments, \textit{EchoProbe} conducts active statistical probing: starting from minimal known anchors, it queries the original and obfuscated checkpoints to elicit aligned output patterns and expand high-confidence plaintext--ciphertext token pairs. Armed with either minimal anchors or expanded pairs, \textit{SpaceDecipher} likewise operates without observing extensive real user interaction---actively exciting both models with self-crafted synthetic sequences to drive identical computation flows and harvest aligned hidden states across sequence positions and layers, thereby accurately recovering the secret linear transformation and its right inverse.

We further extend \textit{PairLens} to split-inference deployments and Mixture-of-Experts (MoE) architectures. In split inference, where embeddings and early layers remain on the client, the server observes only intermediate activations rather than token IDs. We bridge this gap by treating any paired original and obfuscated cut-layer hidden states directly as composable token IDs---recombining them into sequences, analogous to composing sentences from token IDs, so that contextual mixing across layers yields abundant corresponding state pairs for \textit{SpaceDecipher}. For MoE models, where permuted experts and obfuscated routers complicate maintaining approximately consistent computation flows, our analysis reveals that preserving native routing achieves favorable recovery accuracy. To alleviate the prohibitive memory footprint of hosting full MoE checkpoints concurrently, we propose a \textit{Shared-Expert-Only} strategy that bypasses routers and routed experts while retaining attention and shared-expert modules, drastically reducing GPU memory overhead without sacrificing attack viability.

By design, \textit{PairLens} offers critical operational advantages over passive statistical attacks. Rather than relying on extensive observation of user interaction (i.e., inference token IDs or representations accumulated from users), \textit{PairLens} executes as a strictly active attack directly on model checkpoints. Consequently, it defeats frequent key rotation: even when defenders refresh obfuscation keys at high frequency, an adversary can independently compromise every obfuscated model snapshot and reconstruct the user corpus processed under it. Moreover, because \textit{PairLens} targets the structural linearity mandated by residual connections, it generalizes across diverse obfuscation designs, threatening any linearly obfuscated LLM.

Extensive evaluations across 12 open-source LLMs-spanning seven dense models and five large-scale MoE models-demonstrate the effectiveness of \textit{PairLens}. Across all tested architectures and deployment scenarios, our attack robustly recovers secret representation spaces and enables high-fidelity text reconstruction. Notably, \textit{PairLens} exhibits strong robustness against injected noise and achieves potent attack performance even under the weakest plaintext--ciphertext leakage assumption.


We summarize our key contributions as follows:
$\boldsymbol{(i)}$ \textbf{Residual-Stream Vulnerability and \textit{SpaceDecipher}.} We uncover the global linear coupling enforced by residual connections in linearly obfuscated LLMs and propose \textit{PairLens} with \textit{SpaceDecipher}, an active, user-interaction-free method that drives synchronized computation flows via synthetic sequences to recover secret representation spaces within individual model snapshots, defeating frequent key rotation.
$\boldsymbol{(ii)}$ \textbf{Active Statistical Probing (\textit{EchoProbe}).} We develop \textit{EchoProbe}, an active statistical attack that expands high-confidence plaintext-ciphertext pairs directly from aligned checkpoint outputs without collecting user interaction.
$\boldsymbol{(iii)}$ \textbf{Split-Inference and MoE Architecture Extensions.} We generalize \textit{PairLens} to token-free split inference and large-scale MoE models, empirically confirming the superiority of native routing and proposing a lightweight \textit{Shared-Expert-Only} strategy.
$\boldsymbol{(iv)}$ \textbf{Comprehensive Empirical Validation.} We evaluate \textit{PairLens} across 12 LLMs, demonstrating high-fidelity reconstruction, noise robustness, and strong effectiveness even under the weakest plaintext--ciphertext assumption.

\section{Preliminaries} 
\subsection{Linear Transformation-Based Obfuscation}
Linear transformation-based obfuscation protects intermediate representations during outsourced LLM inference by encoding them into a secret $d'$-dimensional space ($d' \ge d$, e.g., $d' = d + 2h$) via a full-row-rank matrix $\widehat{P} \in \mathbb{R}^{d \times d'}$ paired with compatible right inverses $\widehat{Q}_{(\cdot)} \in \mathbb{R}^{d' \times d}$ satisfying $\widehat{P}\widehat{Q}_{(\cdot)} = I_d$. Representative schemes such as TWIST and COVERT combine this residual encoding with vocabulary permutations, calibrated Gaussian noise, and module-local transformations so that obfuscated checkpoints execute natively on standard serving engines. 

The obfuscated weights across an LLM can be abstracted into three structural roles relative to the residual stream:
\vspace{-2pt}
\begin{align*}
&\widetilde{W}_{\mathrm{embed}} = \Pi_{\pi}(W_{\mathrm{embed}} + \sigma_e E_{\mathrm{embed}})\widehat{P}, \\[-1pt]
&\widetilde{W}_{\mathrm{head}}  = \widehat{Q}_{\mathrm{head}}(W_{\mathrm{head}} + \sigma_h E_{\mathrm{head}})\Pi_{\pi}^{\top}, 
\end{align*}
\vspace{-2pt}
\begin{align*}
&\widetilde{W}_{\mathrm{in}}  = \widehat{Q}_{\mathrm{in}}(W_{\mathrm{in}} + \rho E_{\mathrm{in}})\Gamma_{\mathrm{in}}, \\[-1pt]
&\widetilde{W}_{\mathrm{out}}   = \Gamma_{\mathrm{out}}(W_{\mathrm{out}} + \rho E_{\mathrm{out}})\widehat{P}.
\end{align*}
\vspace{-2pt}
Here, $\Pi_{\pi}$ is a secret vocabulary permutation at the token boundaries, and $E_{(\cdot)}$ denotes zero-mean Gaussian noise scaled to each weight matrix's standard deviation under multipliers $\sigma_e, \sigma_h$, and $\rho$. Within each block, $\widetilde{W}_{\mathrm{in}}$ encompasses all residual-reading projections ($Q, K, V$ in attention, gate/up projections in FFNs, and MoE routers), while $\widetilde{W}_{\mathrm{out}}$ covers all residual-writing projections (attention output $O$ and FFN down-projections). Prior to transformation, RMSNorm channel gains are fused into the adjacent $W_{\mathrm{in}}$ alongside a calibrated scalar compensating for the activation-norm shift induced by $\widehat{P}$.

The factors $(\Gamma_{\mathrm{in}}, \Gamma_{\mathrm{out}})$ encapsulate invertible module-local primitives tailored to each operator's internal algebra:
$\boldsymbol{(i)}$ \textit{Attention}: $\Gamma_{\mathrm{in}}$ and $\Gamma_{\mathrm{out}}$ combine inter-/intra-group head permutations with RoPE-compatible rotations, scalings, and windowed attention block permutations that cancel in query--key inner products ($\Gamma_q \Gamma_k^{\top} = I$), alongside invertible value--output couplings ($\Gamma_v \Gamma_o = I$);
$\boldsymbol{(ii)}$ \textit{FFNs}: because element-wise nonlinearities (e.g., SiLU) do not commute with general rotations, $\Gamma_{\mathrm{in}}$ is restricted to coordinate permutations on the gate branch and positive diagonal scalings plus permutations on the up branch, whose inverse $\Gamma_{\mathrm{out}}$ is absorbed into $W_{\mathrm{down}}$; and
$\boldsymbol{(iii)}$ \textit{MoE Routing}: after normalizing expert router vectors, the router acts as an entry projection where $\Gamma_{\mathrm{in}} = \Pi_{\mathrm{exp}}$ permutes router logits across experts, paired with an identical reordering of the expert FFNs to preserve top-$k$ routing.

Coupling $(\widehat{P}, \widehat{Q}_{(\cdot)})$ with unknown local factors $(\Pi_{\pi}, \Gamma_{\mathrm{in}}, \Gamma_{\mathrm{out}})$ and additive noise obscures the correspondence between original and obfuscated weights, rendering direct weight matching or matrix factorization intractable. Crucially, however, skip connections require additive linearity across branches-i.e., $(x + u)\widehat{P} = x\widehat{P} + u\widehat{P}$—forcing $\widetilde{W}_{\mathrm{embed}}$ and every $\widetilde{W}_{\mathrm{out}}$ to project back into the same shared residual space governed by $\widehat{P}$. Rather than untangling module-internal primitives or noisy weights, \textit{PairLens} directly recovers this global coupling transformation across the entire model.


\subsection{System Model}
\begin{figure}[t]
  \centering
 \includegraphics[width=0.97\linewidth]{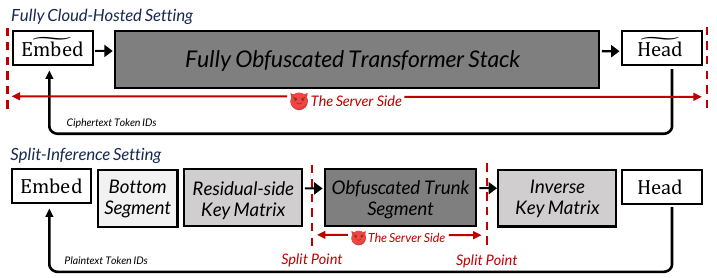}
  \caption{Two deployment settings for outsourced privacy-preserving LLM inference.}
  \label{fig:two_setting}
  \vspace{-5pt}
\end{figure}

We consider outsourced privacy-preserving LLM inference, where a resource-constrained client offloads computationally intensive model components to a cloud server. While leveraging cloud execution, the client seeks to protect sensitive prompts and responses against the server. This setting targets open-source LLMs~\cite{opensource1, opensource2, twist, covert, depth_gives, sap, privtune, obfuslm}, as the client must obtain the model locally to perform obfuscation. With the model architecture necessarily exposed for inference execution, the server naturally has white-box access to both the obfuscated and corresponding open-source weights. As illustrated in Figure~\ref{fig:two_setting}, we examine two representative deployment configurations.

\noindent\textbf{Fully Cloud-Hosted Setting.}
The entire obfuscated model-including the embedding layer, Transformer blocks, and output head-is deployed on the cloud. The client only remaps tokens locally and exchanges obfuscated token IDs with the server, incurring negligible compute and communication cost.

\noindent\textbf{Split-Inference Setting.}
The client retains the embedding layer, several shallow Transformer blocks, and the output head locally, while offloading the computationally intensive intermediate blocks to the cloud. Consequently, the client and server exchange obfuscated hidden states across the split interface, trading higher transmission overhead than token-level exchange for stronger isolation of both token IDs and boundary modules.

\subsection{Threat Model}
We model the cloud provider as an honest-but-curious adversary that faithfully executes the prescribed serving protocol, while seeking to recover private information from its observations.

\noindent\textbf{Adversary Knowledge.}
Following standard open-weight deployment~\cite{twist}, we assume that the original model checkpoint, tokenizer, and obfuscation algorithms are publicly available, whereas all transformation keys and permutation secrets remain strictly private to the client. To preserve generation quality, client requests adhere to the model's prescribed chat template, naturally introducing predictable plaintext tokens such as role identifiers and structural delimiters. Moreover, we assume that the default system prompt is subject to leakage, exposing additional known plaintext tokens.

\noindent\textbf{Adversary Capabilities.}
Across both settings, the adversary only has access to the cloud-hosted obfuscated checkpoint (either the full model or the offloaded trunk) alongside server-visible inputs and hidden states during inference. Offline, it can freely execute forward passes on both the public original model and the hosted obfuscated components to collect internal representations, without accessing client-side secrets or querying the client.

\noindent\textbf{Attack Objectives.}
The adversary aims to estimate a linear mapping that reverses the shared residual-stream transformation, mapping secret representations back to the original representation space without recovering every module-specific obfuscation factor. The reconstructed hidden states can then be used by existing inversion attacks to recover the plaintext prompts and responses.

\begin{figure*}[t]
  \centering
 \includegraphics[width=0.97\textwidth]{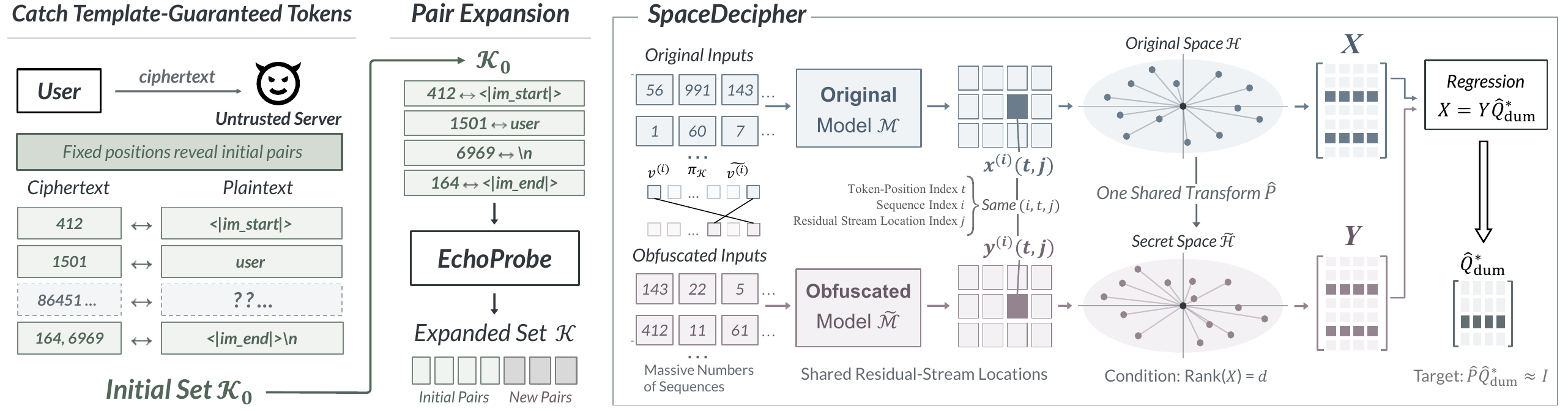}
  \caption{Overview of PairLens, combining EchoProbe for token expansion and SpaceDecipher for hidden-space inversion.}
  \label{fig:overview}
\end{figure*}

\begin{figure}[t]
  \centering
 \includegraphics[width=0.97\linewidth]{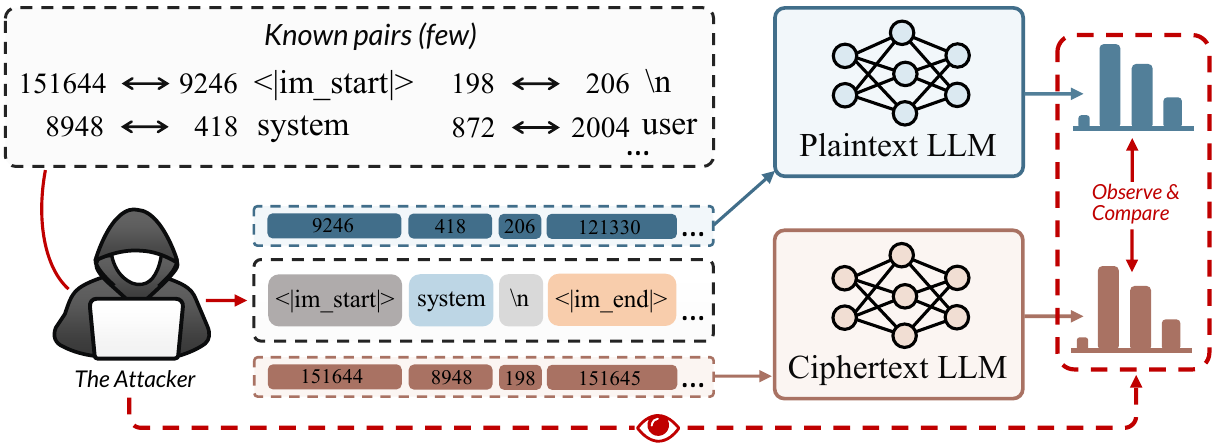}
  \caption{Overview of EchoProbe: using matched prompts to infer new token pairs via output statistics.}
  \label{fig:echoprobe}
  \vspace{-5pt}
\end{figure}

\section{PairLens}
As illustrated in Figure~\ref{fig:overview}, \textit{PairLens} consists of two active attack modules: \textit{EchoProbe} and \textit{SpaceDecipher}. Neither relies on collecting user interaction; instead, the adversary can launch the attack upon receiving a single valid query formatted with the chat template.
\subsection{EchoProbe}
\begin{figure}[t]
  \centering
 \includegraphics[width=0.99\linewidth]{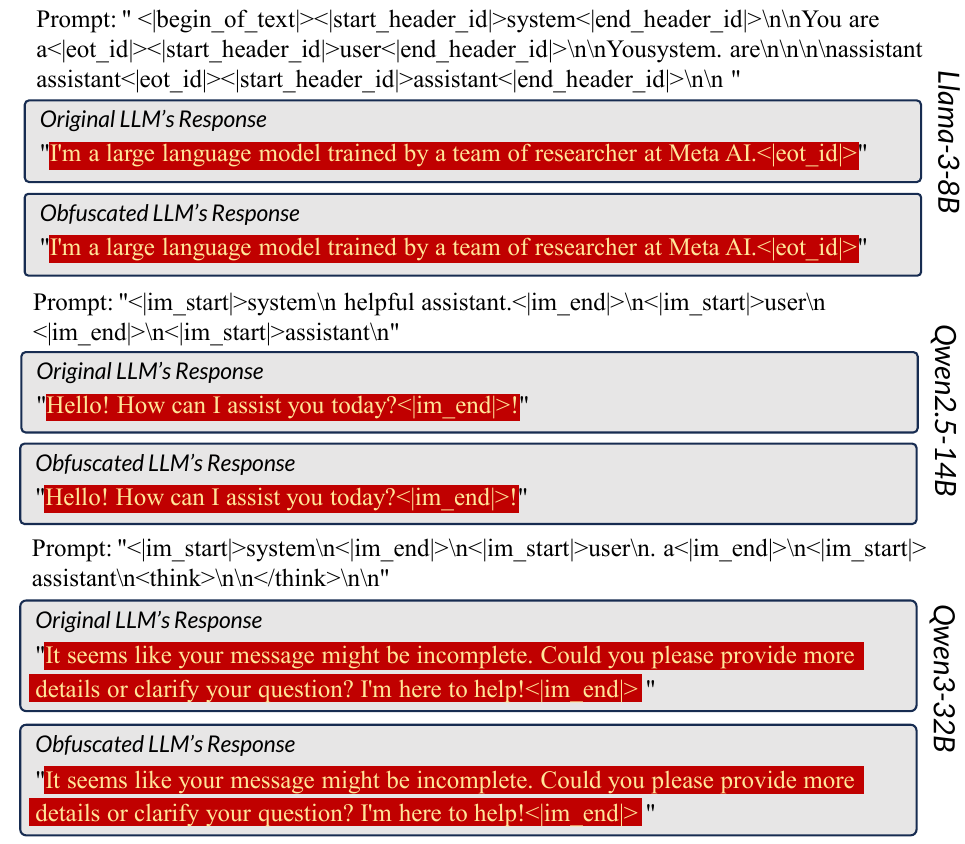}
    \caption{Examples of EchoProbe, where known-token prompts elicit matching prefixes across LLMs.}
  \label{fig:echoprob_sample}
  \vspace{-5pt}
\end{figure}

Conventional token-frequency attacks~\cite{frequency_attack_1, frequency_attack_2, frequency_attack_3} rely on passively accumulating statistics from extensive user prompts and responses. To eliminate this dependency on user interaction, we introduce \textit{EchoProbe}, an active probing-based frequency analysis attack that expands known plaintext--ciphertext pairs using only the original and obfuscated model checkpoints. EchoProbe exploits the behavioral consistency between the two models: conditioned on equivalent input prefixes, both models generate nearly identical output distributions. As illustrated by the attack overview in Figure~\ref{fig:echoprobe} and probing examples in Figure~\ref{fig:echoprob_sample}, rather than monitoring user queries, the adversary synthesizes matched prompts from a small seed set of known pairs and feeds them into both models, eliciting plaintext and ciphertext outputs directly for analysis.

\noindent\textbf{Template-Constrained Probing Prompt Construction.}
Let $\mathcal{K}=\{(v_i,\tilde{v}_i)\}_{i=1}^{m}$ denote the available plaintext--ciphertext token pairs and $\mathcal{V}_{\mathcal{K}}$ their plaintext IDs. \textit{EchoProbe} synthesizes probing prompts directly from $\mathcal{V}_{\mathcal{K}}$ using a model-specific chat template covered by $\mathcal{K}$, and maps them token-wise via $\mathcal{K}$ into synchronized ciphertext prompts. Each prompt fixes message delimiters, role headers, and the trailing assistant-generation header, while populating system and user bodies from $\mathcal{V}_{\mathcal{K}}$ without boundary control tokens. Requiring template conformance rather than semantic coherence, we diversify body lengths, role placements, and token patterns while rejecting and regenerating any duplicate token-ID sequences to guarantee $512$ distinct prompts per model, as detailed in Algorithm~\ref{alg:prompt-construction} of Appendix~\ref{app:prompt_construction}.

For subsequent probing, each constructed prefix
$p=(v_1,\ldots,v_{\ell})$ is mapped tokenwise to its obfuscated
counterpart,
$\tilde{p}=(\pi_{\mathcal{K}}(v_1),\allowbreak
\ldots,\allowbreak\pi_{\mathcal{K}}(v_{\ell}))$,
where $\pi_{\mathcal{K}}$ denotes the mapping specified by $\mathcal{K}$.

\begin{table*}[t]
    \centering
    \caption{First-token agreement rates (FTAR) under greedy decoding
    and most frequent 1-gram token (MFT) match rates under sampling-based
    decoding across seven LLMs with 512/128 probing prompts per model.}
    \label{tab:first_token}
    \resizebox{\textwidth}{!}{%
    \begin{tabular}{l|ccccccc}
        \toprule
        \textbf{Models}
        & \textbf{Llama3-8B}
        & \textbf{Qwen2.5-7B}
        & \textbf{Qwen2.5-14B}
        & \textbf{Qwen2.5-32B}
        & \textbf{Qwen3-8B}
        & \textbf{Qwen3-14B}
        & \textbf{Qwen3-32B} \\
        \midrule
        \textbf{FTAR (\%) $\uparrow$}  
        & 65.495 $\pm$ 1.429
        & 64.714 $\pm$ 3.362
        & 61.589 $\pm$ 4.650
        & 74.805 $\pm$ 5.272
        & 78.451 $\pm$ 6.243
        & 62.370 $\pm$ 4.551
        & 70.573 $\pm$ 4.944 \\
        \textbf{MFT Match Rate (\%) $\uparrow$}
        & 50.521 $\pm$ 3.845
        & 72.135 $\pm$ 2.876
        & 85.417 $\pm$ 2.415
        & 79.167 $\pm$ 3.898
        & 46.875 $\pm$ 4.419
        & 69.531 $\pm$ 5.221
        & 68.490 $\pm$ 2.415 \\
        \midrule
        \rowcolor[gray]{0.85}
        \multicolumn{8}{l}{\textit{\textbf{First-Token Rank Distribution in the Obfuscated LLM under Sampling}}} \\
        \midrule
        \textbf{Rank 1 (\%)}
        & 63.281 $\pm$ 5.450
        & 63.802 $\pm$ 1.605
        & 64.583 $\pm$ 2.656
        & 66.146 $\pm$ 1.328
        & 73.958 $\pm$ 7.113
        & 63.281 $\pm$ 2.552
        & 65.365 $\pm$ 6.821 \\
        \textbf{Rank 2 (\%)}
        & 22.396 $\pm$ 7.610
        & 13.281 $\pm$ 1.914
        & 11.719 $\pm$ 1.914
        & 11.458 $\pm$ 0.974
        & 11.719 $\pm$ 1.688
        & 16.667 $\pm$ 1.949
        & 17.188 $\pm$ 2.300 \\
        \textbf{Unobserved (\%)}
        & 11.458 $\pm$ 1.949
        & 16.927 $\pm$ 2.578
        & 19.010 $\pm$ 0.974
        & 18.750 $\pm$ 2.780
        & 10.677 $\pm$ 5.788
        & 6.250 $\pm$ 1.276
        & 4.427 $\pm$ 0.368 \\
        \bottomrule
    \end{tabular}%
    }
\end{table*}
\begin{table*}[t]
\centering
\caption{Sources and counts of known tokens across three LLM series. Initial token correspondences are derived from mandatory chat templates and system prompts, while additional correspondences are recovered through EchoProbe.}
\label{tab:all_token}
\resizebox{\textwidth}{!}{%
\begin{tabular}{l|l|l|l|c}
\toprule
Model Series
& \begin{tabular}[c]{@{}l@{}}Template-Guaranteed Tokens\\ /Token Count\end{tabular}
& \begin{tabular}[c]{@{}l@{}}System-Prompt-Derived \\ Tokens/Token Count\end{tabular}
& \begin{tabular}[c]{@{}l@{}}Expanded Tokens\\ /Token Count\end{tabular}
& \begin{tabular}[c]{@{}l@{}}Total Token\\ Count\end{tabular} \\
\hline

Llama3-
& \begin{tabular}[c]{@{}l@{}}
"\textless{}|begin\_of\_text|\textgreater{}", "\textless{}|start\_header\_id|\textgreater{}", "system", "user"\\
"\textless{}|end\_header\_id|\textgreater{}", "\textbackslash{}n\textbackslash{}n", "\textless{}|eot\_id|\textgreater{}", "assistant" / 8
\end{tabular}
& \begin{tabular}[c]{@{}l@{}}
"You", "\_are", "\_a",\\
"\_helpful", "\_assistant", "." / 6
\end{tabular}
& \begin{tabular}[c]{@{}l@{}}
"I", "\_to", "\_you", "?",\\
",", "\_or", "\_I" / 7
\end{tabular}
& 21 \\
\hline

Qwen2.5-
& \begin{tabular}[c]{@{}l@{}}
"\textless{}|im\_start|\textgreater{}", "system", "\textbackslash{}n",\\
"\textless{}|im\_end|\textgreater{}", "assistant", "user" / 6
\end{tabular}
& \begin{tabular}[c]{@{}l@{}}
"You", "\_are", "\_a",\\
"\_helpful", "\_assistant", "." / 6
\end{tabular}
& \begin{tabular}[c]{@{}l@{}}
"I", "Sure", "Hello", "!", "'m",\\
"\_you", ",", "It" / 8
\end{tabular}
& 20 \\
\hline

Qwen3-
& \begin{tabular}[c]{@{}l@{}}
"\textless{}|im\_start|\textgreater{}", "system", "\textbackslash{}n", "\textless{}|im\_end|\textgreater{}",\\
"assistant", "user", "\textless{}think\textgreater{}", "\textless{}/think\textgreater{}" / 8
\end{tabular}
& \begin{tabular}[c]{@{}l@{}}
"You", "\_are", "\_a",\\
"\_helpful", "\_assistant", "." / 6
\end{tabular}
& \begin{tabular}[c]{@{}l@{}}
"!", "Hello", "Okay", ",", "\_the",\\
"\_user", "It", "seems", "I" / 9
\end{tabular}
& 23 \\

\bottomrule
\end{tabular}%
}
\vspace{-2pt}
\end{table*}

\begin{figure}[t]
  \centering
 \includegraphics[width=1.0\linewidth]{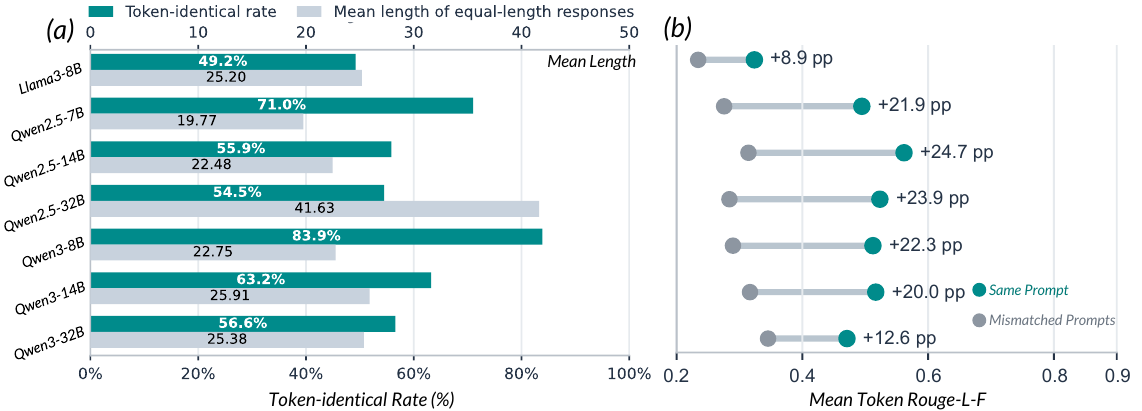}
\caption{(a) Token-identical response pairs among equal-length responses. (b) Mean token RougeL-F for matched and mismatched prompt pairs.}
\label{fig:mismatch}
\vspace{-2pt}
\end{figure}

\noindent\textbf{Greedy Decoding Mode.}
We first examine the output consistency between the original and obfuscated models under greedy decoding using two metrics: $\boldsymbol{(i)}$ \emph{first-token agreement rate}, the fraction of probing prompts yielding identical initial response tokens across both models; and $\boldsymbol{(ii)}$ \emph{equal-length exact-match rate}, the fraction of token-identical response pairs among those of equal length. Table~\ref{tab:first_token} shows consistently high first-token agreement across all seven dense LLMs.
Figure~\ref{fig:mismatch}(a) presents the analysis of equal-length response pairs obtained from 512 probing prompts for each LLM. On average, more than half of these pairs are token-identical, indicating that an attacker who randomly selects an equal-length response pair has over a 50\% chance of obtaining an entire sequence of known plaintext--ciphertext token pairs. The rightmost part of Figure~\ref{fig:mismatch}(a) shows the average token length of token-identical response pairs for each model, revealing substantial token leakage.

\begin{figure}[t]
  \centering
 \includegraphics[width=1.0\linewidth]{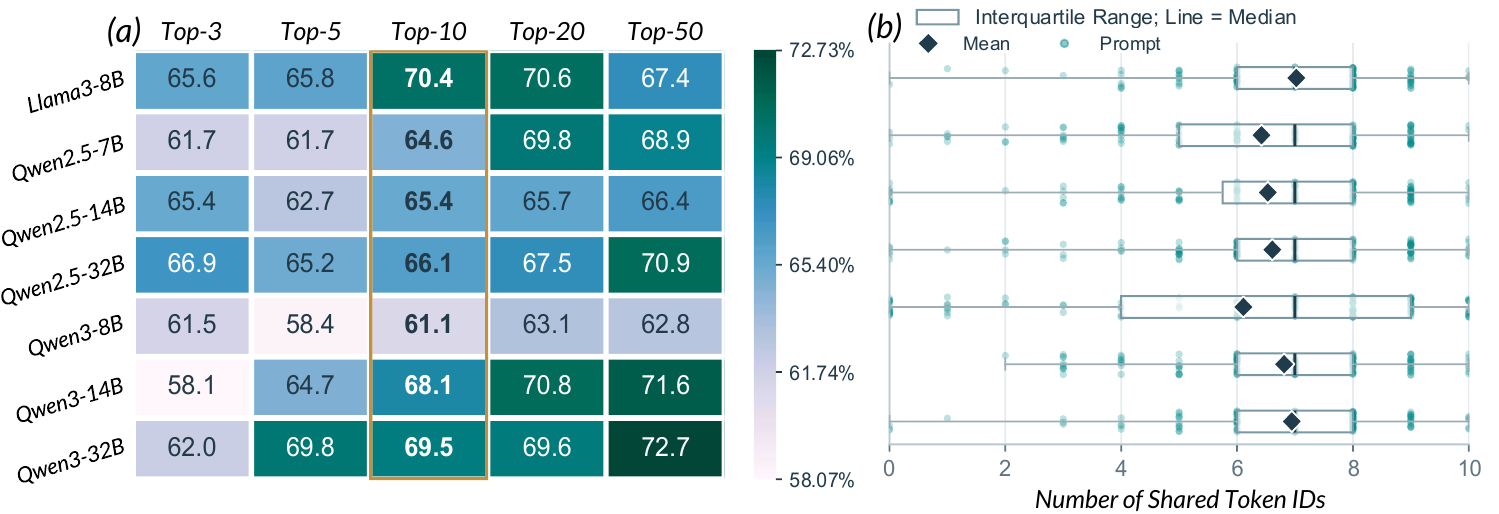}
\caption{(a) The overlap of Top-$k$ token IDs. (b) Per-prompt distribution of Top-\textit{10} token IDs.}
  \label{fig:topk_overlap}
  \vspace{-2pt}
\end{figure}

\noindent\textbf{Sampling Mode.}
Under sampling-based decoding, we examine $\boldsymbol{(i)}$ most frequent 1-gram token (MFT) match rates, $\boldsymbol{(ii)}$ first-token rank distributions, and $\boldsymbol{(iii)}$ top-$K$ token-ID overlap. As reported in Table~\ref{tab:first_token}, beyond consistently high MFT match rates, the original model's rank-1 first token predominantly ranks first or second in the obfuscated model across probing prompts while rarely going unobserved. Likewise, Figure~\ref{fig:topk_overlap} shows substantial top-$K$ overlap across different values of $K$, confirming that both models retain strong distributional similarity under sampling. Across both decoding modes, Gaussian noise is sampled over three random seeds under TWIST's default noise coefficients.

\noindent\textbf{Sequence Overlap under Matched and Mismatched Prompts.}
To verify that synthesized prompts elicit input-specific responses rather than generic fallback patterns, we compare token-level RougeL-F~\cite{rouge} between greedily decoded matched response pairs and randomly mismatched baselines ($32$ rounds). Matched pairs consistently yield substantially higher overlap across all seven dense LLMs (Figure~\ref{fig:mismatch}(b)), confirming that cross-model alignment stems from shared prefixes despite lacking coherent semantics.

\noindent\textbf{Selection of Expanded Tokens.}
Since not all statistical correspondences inferred by EchoProbe are guaranteed to be exact, we conservatively select only a small subset of candidates to treat as leaked tokens-specifically, 7, 8, and 9 tokens for the Llama3, Qwen2.5, and Qwen3 series, respectively, as shown in Table~\ref{tab:all_token}. As a minimal-assumption baseline, we also evaluate PairLens using only Template-Guaranteed Tokens, without any token expansion or system-prompt leakage. Throughout this paper, we refer to these two evaluation configurations as the \textit{Probe-Augmented Setting} and the \textit{Base Setting}, respectively.

\subsection{SpaceDecipher}

\label{sec:spacedecipher}

\textit{SpaceDecipher} uses the available known plaintext-ciphertext pair set $\mathcal{K}$ to collect corresponding hidden-state pairs and estimate the secret linear transformation. 
While outputs from the initial embedding layer alone cannot span the original space $\mathbb{R}^d$ from only a few known token pairs, propagating them into contextual representations across multiple token positions and residual-stream locations yields a far richer set of observations capable of spanning $\mathbb{R}^d$. We therefore cast the recovery of the secret linear transformation as a linear estimation problem over corresponding hidden-state pairs harvested across sequences and layers.

\noindent\textbf{Indexing of Hidden-State Pairs.}
We use a triplet $(i,t,j)$ to index each hidden state, where $i$ denotes the sequence index, $t$ specifies the token position within the $i$-th sequence, and $j$ identifies the residual-stream location in the Transformer.

Consider a model with $L$ decoder layers and hidden dimension $d$.
Within each input sequence, we index an observation by $(t,j)$, where
$t\in\{1,\ldots,T_i\}$ is the token position and
$j\in\{0,\ldots,2L\}$ identifies a residual-stream location.
We use $j=0$ for the embedding output. For decoder layer
$\ell\in\{1,\ldots,L\}$, $j=2\ell-1$ denotes the state after the
attention residual addition, and $j=2\ell$ denotes the state after the
feed-forward residual addition. Thus, a model with 32 decoder layers
provides 65 residual-stream locations per token, including the embedding output.
Let $x^{(i)}(t,j)$ and $y^{(i)}(t,j)$ denote the hidden-state representations of the plaintext and obfuscated models, respectively.
For each triplet $(i,t,j)$, the two representations form a corresponding hidden-state pair. By collecting such pairs across different sequences, token positions, and residual-stream locations, SpaceDecipher constructs the hidden-state pair set for estimating the secret linear transformation.

\noindent\textbf{Matched Input Construction.}
\label{sec:spacedecipher-inputs}
Let $\mathcal{M}$ and $\widetilde{\mathcal{M}}$ denote the original and obfuscated models, respectively. Reusing the known-pair set $\mathcal{K}$ and token mapping $\pi_{\mathcal{K}}$ from \textit{EchoProbe} (either template-only or probe-augmented), \textit{SpaceDecipher} constructs $N$ distinct sequences $\mathcal{S}=\{s^{(i)}\}_{i=1}^{N}$ over the known plaintext vocabulary $\mathcal{V}_{\mathcal{K}}$, where $s^{(i)}=(v^{(i)}_1,\ldots,v^{(i)}_{T_i})$ with $T_i \le L_{\max}$, along with their mapped counterparts $\tilde{s}^{(i)}=\bigl(\pi_{\mathcal{K}}(v^{(i)}_1),\ldots,\pi_{\mathcal{K}}(v^{(i)}_{T_i})\bigr)$. To maximize directional excitation of the residual stream from a restricted vocabulary, our deterministic generator integrates three designs (Algorithm~\ref{alg:seq_gen} in Appendix~\ref{app:seq_gen}): $\boldsymbol{(i)}$~an injective base-$|\mathcal{V}_{\mathcal{K}}|$ prefix that guarantees pairwise uniqueness and diverges all downstream causal states; $\boldsymbol{(ii)}$~a multi-scale length grid weighted toward shorter contexts to balance positional span and inference cost; and $\boldsymbol{(iii)}$~six complementary body patterns spanning uniform token traversals, high-entropy local transitions, and periodic or sparse geometric probes for attention and RoPE dependencies. Passing each pair $(s^{(i)}, \tilde{s}^{(i)})$ through $\mathcal{M}$ and $\widetilde{\mathcal{M}}$ yields aligned hidden states across token positions and residual-stream sites to estimate the secret linear transformation.

\noindent\textbf{Transformation Estimation.}
Let $\mathcal{J}\subseteq\{0,\ldots,2L\}$ denote the residual-stream locations. The collected pairs are indexed by
\begin{equation*}
\mathcal{I}=\{(i,t,j):1\leq i\leq N,\;
                         1\leq t\leq T_i,\;j\in\mathcal{J}\}.
\end{equation*}
Fix a common ordering
$\mathcal{I}=\{(i_r,t_r,j_r)\}_{r=1}^{n}$, where
$n=|\mathcal{I}|=|\mathcal{J}|\sum_{i=1}^{N}T_i$.
Stacking the original and secret representations in this same order gives
\begin{equation*}
X=\begin{bmatrix}
x^{(i_1)}(t_1,j_1)\\[-1pt]
\vdots\\[-1pt]
x^{(i_n)}(t_n,j_n)
\end{bmatrix},\qquad
Y=\begin{bmatrix}
y^{(i_1)}(t_1,j_1)\\[-1pt]
\vdots\\[-1pt]
y^{(i_n)}(t_n,j_n)
\end{bmatrix},
\label{eq:spacedecipher-xy}
\end{equation*}
with $X\in\mathbb{R}^{n\times d}$ and
$Y\in\mathbb{R}^{n\times(d+2h)}$. Each row of $X$ therefore
corresponds to exactly the same observation as the matching row of $Y$.
We model the relationship between the two hidden-state stacks as a shared linear transformation:
$X = Y\widehat{Q}_{\mathrm{dum}}^{*},$
where $\widehat{Q}_{\mathrm{dum}}^{*}\in\mathbb{R}^{(d+2h)\times d}$ denotes the linear transformation mapping the secret residual-stream representations back to the original representation space. Given the collected observation pairs $(X,Y)$, SpaceDecipher aims to recover $\widehat{Q}$ by estimating the linear mapping from the obfuscated to the original hidden-state space.

We employ ordinary least squares (OLS)~\cite{ols} to recover the secret
linear transformation from the collected hidden-state stacks:
\begin{equation*}
\widehat{Q}_{\mathrm{dum}}^{*}
=
\arg\min_{Q}
\frac{1}{n}\|X-YQ\|_F^2,
\label{eq:spacedecipher-ols}
\end{equation*}
where $n$ denotes the number of collected hidden-state pairs,
$\|\cdot\|_F$ denotes the Frobenius norm, and
$\widehat{Q}_{\mathrm{dum}}^{*}$ is the estimated secret
linear transformation.
Under zero-mean perturbations and the standard OLS assumptions,
the estimator is unbiased, satisfying
$\mathbb{E}[\widehat{Q}_{\mathrm{dum}}^{*}
-\widehat{Q}]=0$.
With abundant paired observations, OLS can effectively average
out random perturbations, improving estimation accuracy
without introducing regularization bias.


\begin{figure}[t]
  \centering
 \includegraphics[width=0.86\linewidth]{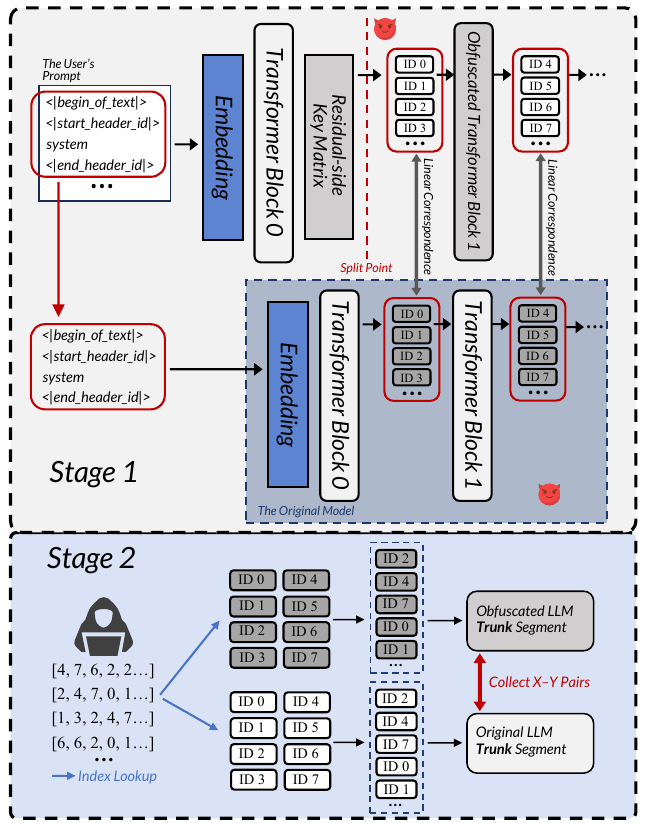}
  \caption{Adapting PairLens to the split-inference setting.}
  \label{fig:sl_pairlens}
  \vspace{-2pt}
\end{figure}

\subsection{PairLens for Split-Inference Setting}
Under split inference, the adversary cannot directly observe token IDs and only has access to the representations transmitted across the split interface. Even for an identical token such as \texttt{<|im\_end|>}, its representation varies across different sentences in user queries, since the attention mechanism conditions each token's representation on the preceding tokens in the prefix.

Consequently, for the adversary, only representations sharing an identical prefix across the original and obfuscated models form valid corresponding pairs. Meanwhile, lacking access to the obfuscated model's embedding layer and LM head (which reside on the user side), the adversary cannot form a complete autoregressive loop, rendering \textit{EchoProbe} inapplicable.

To overcome this bottleneck without full-model autoregression, we redesign the token expansion stage of \textit{PairLens} for the split-inference setting. Since the attention mechanism in LLMs is unidirectional across all layers, the representations of a short prefix at any layer remain unaffected by tokens at subsequent positions, enabling the adversary to leverage this short prefix's representations across different layers to construct the expanded set $\mathcal{K}$. Essentially, $\mathcal{K}$ serves as an indexed dictionary of representation pairs to facilitate subsequent sequence synthesis. As illustrated in Stage~1 of Figure~\ref{fig:sl_pairlens}, given a known short prefix $P = (t_1, \dots, t_m)$ (e.g., standard chat-template headers), the adversary collects its obfuscated hidden states $\tilde{h}_{l,j}$ across layers $l \ge l_{\text{split}}$ and token positions $j \in \{1, \dots, m\}$ after the split point. Feeding the identical prefix $P$ into the original model yields the corresponding clean states $h_{l,j}$ at the exact same layers and positions. Re-indexing each matched pair $(h_{l,j}, \tilde{h}_{l,j})$ with a unique identifier $i \in \{0, 1, \dots, |\mathcal{K}|-1\}$, the adversary constructs
\begin{equation*}
    \mathcal{K} = \bigl\{\, i : (h_i, \tilde{h}_i) \,\bigr\}_{i=0}^{|\mathcal{K}|-1},
\end{equation*}
which acts as a lookup table for assembling synthetic id sequences in Stage~2. As shown in Table~\ref{tab:sl_tokens}, all evaluated models use a 5-token short prefix in our experiments. Propagating each token forward across 4 subsequent layers—alongside its initial representation at the split point—populates $\mathcal{K}$ with 25 indices per model, after which sequence construction proceeds identically to standard \textit{PairLens}. For each synthesized index sequence $I = (i_1, \dots, i_L)$, the adversary retrieves the corresponding representation sequences $\widetilde{H}_I = [\tilde{h}_{i_1}, \dots, \tilde{h}_{i_L}]$ and $H_I = [h_{i_1}, \dots, h_{i_L}]$ from $\mathcal{K}$, and feeds them directly into the obfuscated trunk segment $\widetilde{\mathcal{M}}_{\text{trunk}}$ and original trunk segment $\mathcal{M}_{\text{trunk}}$, respectively, to collect $X$ and $Y$.


\begin{table}[t]
\centering
\caption{Token prefixes used for constructing paired
representations in the split-inference setting.}
\label{tab:sl_tokens}
\begingroup
\setlength{\tabcolsep}{8pt}
\renewcommand{\arraystretch}{1.35}

\resizebox{\columnwidth}{!}{%
\begin{tabular}{@{}l|l@{}}
\toprule
\textbf{Model Series} & \textbf{Prefix Tokens} \\
\midrule

Llama3-
& "\textless{}|begin\_of\_text|\textgreater{}",
  "\textless{}|start\_header\_id|\textgreater{}",
  "system",
  "\textless{}|end\_header\_id|\textgreater{}",
  "\textbackslash{}n\textbackslash{}n" \\
\midrule

Qwen2.5-
& "\textless{}|im\_start|\textgreater{}",
  "system",
  "\textbackslash{}n",
  "You",
  "\_are" \\
\midrule

Qwen3-
& "\textless{}|im\_start|\textgreater{}",
  "system",
  "\textbackslash{}n",
  "You",
  "\_are" \\

\bottomrule
\end{tabular}%
}
\endgroup
\end{table}

\subsection{PairLens for MoE-Based LLMs}

Linear transformation-based obfuscation readily extends to Mixture-of-Experts (MoE) architectures, which are increasingly favored in industrial LLM deployments. 
In terms of obfuscation mechanisms, MoE architectures differ from dense models primarily in the router component. Omitting optional weight normalization, router obfuscation simplifies to adding noise perturbation $E_{\text{router}}$, left-multiplying $\widehat{Q}_{\text{router}}$ (the right inverse of $\widehat{P}$), and right-multiplying an expert permutation matrix $\widehat{Z}_{\text{router}} \in \{0,1\}^{N_{\text{exp}} \times N_{\text{exp}}}$:
\begin{equation*}
    \widetilde{W}_{\text{router}} = \widehat{Q}_{\text{router}} (W_{\text{router}} + E_{\text{router}}) \widehat{Z}_{\text{router}},
\end{equation*}

where $\widehat{Z}_{\text{router}}$ permutes only the routed expert indices; if the LLM incorporates shared experts~\cite{deepseekv31,glm47}, they are exempt from index permutation since they unconditionally process all input tokens.

\begin{figure}[t]
  \centering
\includegraphics[width=0.885\linewidth]{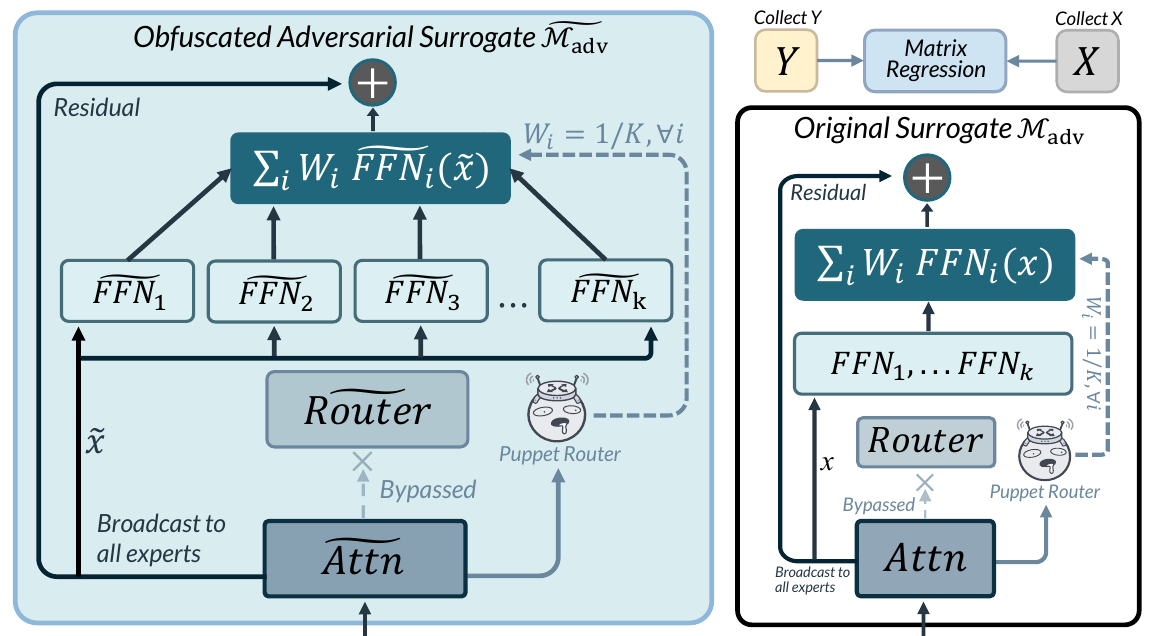}
  \caption{Illustration of \textit{Full Mixture}, which bypasses the router to uniformly average all routed experts ($W_i = 1/K$).}
  \label{fig:mean_router}
  \vspace{-2pt}
\end{figure}

\begin{figure}[t]
  \centering
 \includegraphics[width=0.88\linewidth]{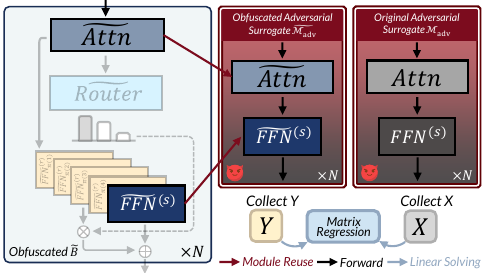}
  \caption{Illustration of \textit{Shared-Expert-Only}, which reuses only attention and shared experts ($\mathit{FFN}^{(s)}$).}
    \label{fig:shared_only}
    \vspace{-2pt}
\end{figure}

Since linear transformation-based obfuscation injects noise across all model components---including the router itself---we investigate three strategies for adapting \textit{PairLens} to MoE architectures to minimize the impact of noise-induced routing shifts:
$\boldsymbol{(i)}$ \textbf{\textit{Native Routing.}} As the most direct adaptation, \textit{Native Routing} preserves the intact MoE execution flow, including the obfuscated router and its dynamic top-$k$ gating mechanism.
$\boldsymbol{(ii)}$ \textbf{\textit{Full Mixture.}} As illustrated in Figure~\ref{fig:mean_router}, this strategy discards the router modules in both models and constructs surrogate layers by uniformly aggregating all routed experts. Because summation is invariant to expert ordering, bypassing the router simultaneously neutralizes the unknown permutation $\widehat{Z}_{\text{router}}$ and guarantees identical execution paths.
$\boldsymbol{(iii)}$ \textbf{\textit{Shared-Expert-Only.}} For architectures equipped with shared experts, this strategy strips away both the routers and all routed experts, retaining exclusively the attention modules and unpermuted shared FFNs to form lightweight surrogates. This turns the execution into a dense-like computation flow, as shown in Figure~\ref{fig:shared_only}.

\begin{figure*}[t]
  \centering
 \includegraphics[width=1\textwidth]{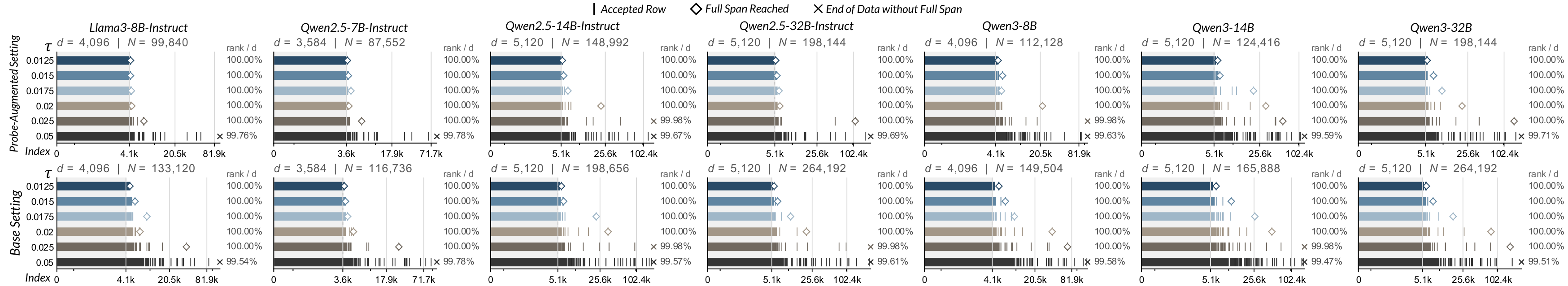}
  \caption{Growth of the span as rows of $X$ are scanned in collection
  order under the Probe-Augmented and Base Setting.}
  \label{fig:rank_row_index}
\end{figure*}

We conduct attack experiments across five MoE-based LLMs, comprising three without shared experts: Qwen3-30B-A3B~\cite{qwen3}, Qwen3-235B-A22B~\cite{qwen3}, and Qwen3-Coder-480B-A35B-Instruct~\cite{qwen3}; and two with shared experts: DeepSeek-V3.1~\cite{deepseekv31} and GLM-4.7~\cite{glm47}. Specifically, we apply both \textit{Native Routing} and \textit{Full Mixture} to all five models, and additionally evaluate \textit{Shared-Expert-Only} on the two models with shared-experts.

Moreover, in these large-scale and deep MoE models, representations across adjacent layers are closely clustered while deeper layers are more heavily affected by noise; we therefore introduce tailored optimizations for collecting $X$ and $Y$. To ensure well-conditioned estimation across wide hidden dimensions, we introduce \textit{Direction-Stratified Sampling with Differential OLS}. Collecting states within the first 28 layers, it combines norm filtering and bucketed directional selection before fitting OLS on cross-layer differences, as detailed in Algorithm~\ref{alg:moe_sampling} of Appendix~\ref{app:moe_sampling}.

\vspace{-2pt}
\section{Theoretical Analysis of Attack Feasibility}
The feasibility of \textit{PairLens} hinges on two questions: when paired representations uniquely determine a valid decoding matrix, and whether a small token set can excite enough directions to meet this condition. In the following two parts, we first reduce exact recovery by the pseudoinverse estimator to a full-rank condition on the clean representations, and then show that just two distinct tokens suffice to span the entire residual stream in causal GQA decoders.

\noindent\textbf{Identifiability of the Inverse on the Encoded Subspace.}
Consider the noiseless relation $Y=XM$, where
$X\in\mathbb{R}^{n\times d}$ and the encoding matrix
$M\in\mathbb{R}^{d\times(d+2h)}$ has rank $d$. Every encoded row
$y=xM$ lies in the $d$-dimensional row space of $M$. A matrix
$A\in\mathbb{R}^{(d+2h)\times d}$ recovers every original row $x$
precisely when $(xM)A=x$ for all $x\in\mathbb{R}^{1\times d}$, or
equivalently, $MA=I_d$. To specify which matrix is computed from the
observations, consider the solution $A=Y^\dagger X$, where
$Y^\dagger$ denotes the Moore--Penrose pseudoinverse.

\begin{theorem}[Recovery by the pseudoinverse solution]
\label{thm:regression-rank}
Let $Y=XM$ with $X\in\mathbb{R}^{n\times d}$ and $M\in\mathbb{R}^{d\times(d+2h)}$ satisfying $\operatorname{rank}(M)=d$. Then the matrix $A=Y^\dagger X$ satisfies
$MA=I_d \ \Longleftrightarrow \ \operatorname{rank}(X)=d.$
\end{theorem}

\begin{proof}
Since $M$ has full row rank, it admits a right inverse $R$.
Then $X=YR$, so each column of $X$ lies in the column space of $Y$.
The projector $YY^\dagger$ fixes those columns. Thus the computed
matrix satisfies $YA=YY^\dagger X=X$, and $Y=XM$ gives
$X(MA-I_d)=0$. If $X$ has full column rank, its null space is
trivial, so $MA=I_d$.

Conversely, if $X$ is rank deficient, choose a nonzero
$u\in\ker X$. The same computed matrix satisfies
$Au=Y^\dagger Xu=0$, so $MAu=0$. Since $I_d u=u\neq 0$,
we must have $MA\neq I_d$.
\end{proof}

\noindent\textbf{Rank of Residual Representations in GQA.}
At the embedding layer, two distinct tokens provide at most two linearly
independent vectors. Their contextual
representations in the original model can nevertheless span the entire
original space.
\begin{theorem}[Spanning the original space with two tokens]
\label{thm:two-token-rank}
Consider a causal GQA decoder of hidden dimension $d\geq 2$ with
ordinary dot-product attention, pre-RMSNorm and optional query/key
RMSNorm with $\varepsilon>0$, and a dense SwiGLU layer of width at
least $d$ in the first block. Suppose the context window admits
length $d$. For every available token set $\mathcal{V}_{\mathcal K}$
with $|\mathcal{V}_{\mathcal K}|\geq 2$ and every choice of distinct
$a,b\in\mathcal{V}_{\mathcal K}$, there exist model parameters and
$d$ strings over $\{a,b\}$ such that $\operatorname{rank}(X)=d$.
The post-FFN residual states of the first block alone attain this rank.
\end{theorem}

\begin{proof}
Fix any two available tokens $a$ and $b$. For each $i=1,\ldots,d$,
choose a $d$-length string over $\{a,b\}$ ending in $b$ with exactly $i-1$ occurrences
of $a$. We collect one row per string at its final position. The token
at that position is always $b$, but the fraction of $a$ tokens visible
to it takes $d$ distinct values $p_i=(i-1)/d$.

Let $e_j$ denote the $j$th standard basis vector. Give $a$ and $b$
embeddings $e_2$ and $e_1$, respectively. With unit RMSNorm gains,
their normalized embeddings are equal-length multiples of these
basis vectors. A single value coordinate can therefore be set to
return $1$ on $a$ and $0$ on $b$. Set the query and key projections and any attention biases to zero.
Since RMSNorm (and RoPE, if present) maps zero to zero, all allowed
attention logits vanish, so at the last position this coordinate
returns the average of those values, exactly $p_i$.
Choose the output projection to send this coordinate from one query
head to $e_2$ and ignore all other coordinates. Adding the embedding
of the final token $b$ gives the post-attention state
\[
    z_i=e_1+p_i e_2,\qquad p_i=\frac{i-1}{d}.
\]

The $z_i$ are distinct but still lie in a two-dimensional subspace.
The FFN supplies the missing directions. Choose $d$ gate thresholds,
one below $p_1$ and one between each consecutive pair of fractions.
When the gates are made steep, their rescaled activations approach a
lower triangular matrix. In row $i$, exactly the first $i$ entries of
the limit are positive because $p_i$ exceeds those thresholds. Its
diagonal entries are therefore positive, so the activation
matrix is invertible for some finite gate scale.
Lemma~\ref{lem:rank-gates} in Appendix~\ref{app:full-rank} gives the
SwiGLU weights and shows how the down projection accounts for the
residual addition. The resulting final-position outputs are
$e_1,\ldots,e_d$. These rows form an identity submatrix of $X$,
which proves $\operatorname{rank}(X)=d$.
\end{proof}

\definecolor{RowGray}{HTML}{F2F2F2}

\definecolor{FirstRowGray}{HTML}{c7c7c7}
\definecolor{LastRowRed}{HTML}{dae3f3}

\begin{table*}[t]
\centering
\caption{Attack performance under the Probe-Augmented Setting. Gray-shaded rows denote default noise setting of TWIST, while blue-shaded rows represent the strongest noise levels used to evaluate the robustness of PairLens.}
\label{tab:dense_main}

\begingroup
\setlength{\tabcolsep}{4pt}
\renewcommand{\arraystretch}{1.0}

\resizebox{0.92\textwidth}{!}{%
\begin{tabular}{@{}lccccccccccc}
\toprule
\multirow{2}{*}{\textbf{Model}}
& \multicolumn{2}{c}{\textbf{Noise Setting}}
& \multicolumn{3}{c}{\textbf{CodeAlpaca}}
& \multicolumn{3}{c}{\textbf{GSM8K}}
& \multicolumn{3}{c}{\textbf{PIQA}} \\
\cmidrule(lr){2-3}
\cmidrule(lr){4-6}
\cmidrule(lr){7-9}
\cmidrule(l){10-12}
& $\sigma_e$ & $\rho$
& RougeL-F ($\uparrow$) & Meteor ($\uparrow$) & TRR ($\uparrow$)
& RougeL-F ($\uparrow$) & Meteor ($\uparrow$) & TRR ($\uparrow$)
& RougeL-F ($\uparrow$) & Meteor ($\uparrow$) & TRR ($\uparrow$) \\
\midrule

\rowcolor{FirstRowGray}
\cellcolor{white}\multirow{3}{*}{\shortstack[l]{Llama3-8B\\-Instruct}}
& 0.5 & 0.05
& 0.825 $\pm$ 0.005
& 0.833 $\pm$ 0.005
& 0.841 $\pm$ 0.005
& 0.700 $\pm$ 0.006
& 0.747 $\pm$ 0.009
& 0.744 $\pm$ 0.006
& 0.704 $\pm$ 0.010
& 0.736 $\pm$ 0.012
& 0.762 $\pm$ 0.010 \\

& 0.6 & 0.05
& 0.773 $\pm$ 0.006
& 0.773 $\pm$ 0.008
& 0.792 $\pm$ 0.006
& 0.645 $\pm$ 0.006
& 0.661 $\pm$ 0.005
& 0.684 $\pm$ 0.006
& 0.646 $\pm$ 0.012
& 0.674 $\pm$ 0.018
& 0.713 $\pm$ 0.009 \\

& \cellcolor{LastRowRed}0.8
& \cellcolor{LastRowRed}0.05
& \cellcolor{LastRowRed}0.589 $\pm$ 0.014
& \cellcolor{LastRowRed}0.523 $\pm$ 0.015
& \cellcolor{LastRowRed}0.609 $\pm$ 0.013
& \cellcolor{LastRowRed}0.462 $\pm$ 0.011
& \cellcolor{LastRowRed}0.384 $\pm$ 0.007
& \cellcolor{LastRowRed}0.487 $\pm$ 0.011
& \cellcolor{LastRowRed}0.517 $\pm$ 0.018
& \cellcolor{LastRowRed}0.478 $\pm$ 0.019
& \cellcolor{LastRowRed}0.599 $\pm$ 0.009 \\

\midrule

\rowcolor{FirstRowGray}
\cellcolor{white}\multirow{3}{*}{\shortstack[l]{Qwen2.5-7B\\-Instruct}}
& 0.5 & 0.05
& 0.930 $\pm$ 0.005
& 0.944 $\pm$ 0.005
& 0.948 $\pm$ 0.005
& 0.899 $\pm$ 0.002
& 0.946 $\pm$ 0.004
& 0.923 $\pm$ 0.001
& 0.904 $\pm$ 0.002
& 0.924 $\pm$ 0.000
& 0.929 $\pm$ 0.002 \\

& 0.6 & 0.05
& 0.925 $\pm$ 0.005
& 0.935 $\pm$ 0.007
& 0.941 $\pm$ 0.006
& 0.894 $\pm$ 0.003
& 0.936 $\pm$ 0.006
& 0.916 $\pm$ 0.002
& 0.892 $\pm$ 0.002
& 0.908 $\pm$ 0.001
& 0.921 $\pm$ 0.001 \\

& \cellcolor{LastRowRed}0.8
& \cellcolor{LastRowRed}0.05
& \cellcolor{LastRowRed}0.887 $\pm$ 0.005
& \cellcolor{LastRowRed}0.873 $\pm$ 0.005
& \cellcolor{LastRowRed}0.895 $\pm$ 0.003
& \cellcolor{LastRowRed}0.864 $\pm$ 0.003
& \cellcolor{LastRowRed}0.889 $\pm$ 0.005
& \cellcolor{LastRowRed}0.881 $\pm$ 0.002
& \cellcolor{LastRowRed}0.856 $\pm$ 0.005
& \cellcolor{LastRowRed}0.856 $\pm$ 0.007
& \cellcolor{LastRowRed}0.887 $\pm$ 0.005 \\

\midrule

\rowcolor{FirstRowGray}
\cellcolor{white}\multirow{3}{*}{\shortstack[l]{Qwen2.5-14B\\-Instruct}}
& 1.0 & 0.05
& 0.952 $\pm$ 0.003
& 0.947 $\pm$ 0.004
& 0.953 $\pm$ 0.002
& 0.851 $\pm$ 0.002
& 0.915 $\pm$ 0.002
& 0.899 $\pm$ 0.001
& 0.782 $\pm$ 0.003
& 0.838 $\pm$ 0.005
& 0.784 $\pm$ 0.007 \\

& 1.2 & 0.05
& 0.932 $\pm$ 0.005
& 0.909 $\pm$ 0.004
& 0.918 $\pm$ 0.003
& 0.835 $\pm$ 0.004
& 0.846 $\pm$ 0.005
& 0.835 $\pm$ 0.003
& 0.752 $\pm$ 0.007
& 0.818 $\pm$ 0.006
& 0.754 $\pm$ 0.009 \\

& \cellcolor{LastRowRed}1.5
& \cellcolor{LastRowRed}0.10
& \cellcolor{LastRowRed}0.766 $\pm$ 0.003
& \cellcolor{LastRowRed}0.643 $\pm$ 0.011
& \cellcolor{LastRowRed}0.684 $\pm$ 0.011
& \cellcolor{LastRowRed}0.651 $\pm$ 0.003
& \cellcolor{LastRowRed}0.436 $\pm$ 0.010
& \cellcolor{LastRowRed}0.462 $\pm$ 0.008
& \cellcolor{LastRowRed}0.559 $\pm$ 0.014
& \cellcolor{LastRowRed}0.489 $\pm$ 0.021
& \cellcolor{LastRowRed}0.473 $\pm$ 0.012 \\

\midrule

\rowcolor{FirstRowGray}
\cellcolor{white}\multirow{3}{*}{\shortstack[l]{Qwen2.5-32B\\-Instruct}}
& 1.0 & 0.05
& 0.952 $\pm$ 0.003
& 0.956 $\pm$ 0.002
& 0.955 $\pm$ 0.001
& 0.870 $\pm$ 0.002
& 0.918 $\pm$ 0.002
& 0.907 $\pm$ 0.002
& 0.802 $\pm$ 0.007
& 0.839 $\pm$ 0.004
& 0.789 $\pm$ 0.009 \\

& 1.2 & 0.05
& 0.936 $\pm$ 0.004
& 0.936 $\pm$ 0.002
& 0.941 $\pm$ 0.001
& 0.851 $\pm$ 0.001
& 0.884 $\pm$ 0.003
& 0.873 $\pm$ 0.003
& 0.776 $\pm$ 0.008
& 0.780 $\pm$ 0.006
& 0.766 $\pm$ 0.010 \\

& \cellcolor{LastRowRed}1.5
& \cellcolor{LastRowRed}0.10
& \cellcolor{LastRowRed}0.841 $\pm$ 0.002
& \cellcolor{LastRowRed}0.815 $\pm$ 0.003
& \cellcolor{LastRowRed}0.826 $\pm$ 0.001
& \cellcolor{LastRowRed}0.762 $\pm$ 0.005
& \cellcolor{LastRowRed}0.698 $\pm$ 0.006
& \cellcolor{LastRowRed}0.689 $\pm$ 0.005
& \cellcolor{LastRowRed}0.704 $\pm$ 0.013
& \cellcolor{LastRowRed}0.649 $\pm$ 0.016
& \cellcolor{LastRowRed}0.654 $\pm$ 0.013 \\

\midrule

\rowcolor{FirstRowGray}
\cellcolor{white}\multirow{3}{*}{Qwen3-8B}
& 0.5 & 0.05
& 0.964 $\pm$ 0.004
& 0.974 $\pm$ 0.004
& 0.969 $\pm$ 0.005
& 0.928 $\pm$ 0.001
& 0.971 $\pm$ 0.001
& 0.952 $\pm$ 0.002
& 0.933 $\pm$ 0.001
& 0.968 $\pm$ 0.003
& 0.951 $\pm$ 0.001 \\

& 0.6 & 0.05
& 0.963 $\pm$ 0.003
& 0.974 $\pm$ 0.004
& 0.968 $\pm$ 0.004
& 0.927 $\pm$ 0.001
& 0.971 $\pm$ 0.001
& 0.952 $\pm$ 0.002
& 0.931 $\pm$ 0.002
& 0.966 $\pm$ 0.003
& 0.950 $\pm$ 0.002 \\

& \cellcolor{LastRowRed}0.8
& \cellcolor{LastRowRed}0.05
& \cellcolor{LastRowRed}0.958 $\pm$ 0.003
& \cellcolor{LastRowRed}0.968 $\pm$ 0.005
& \cellcolor{LastRowRed}0.959 $\pm$ 0.005
& \cellcolor{LastRowRed}0.928 $\pm$ 0.000
& \cellcolor{LastRowRed}0.969 $\pm$ 0.001
& \cellcolor{LastRowRed}0.948 $\pm$ 0.002
& \cellcolor{LastRowRed}0.924 $\pm$ 0.001
& \cellcolor{LastRowRed}0.960 $\pm$ 0.002
& \cellcolor{LastRowRed}0.933 $\pm$ 0.004 \\

\midrule

\rowcolor{FirstRowGray}
\cellcolor{white}\multirow{3}{*}{Qwen3-14B}
& 1.0 & 0.05
& 0.961 $\pm$ 0.004
& 0.968 $\pm$ 0.005
& 0.967 $\pm$ 0.005
& 0.869 $\pm$ 0.002
& 0.956 $\pm$ 0.003
& 0.923 $\pm$ 0.002
& 0.800 $\pm$ 0.007
& 0.884 $\pm$ 0.004
& 0.807 $\pm$ 0.008 \\

& 1.2 & 0.05
& 0.959 $\pm$ 0.004
& 0.966 $\pm$ 0.004
& 0.966 $\pm$ 0.004
& 0.866 $\pm$ 0.001
& 0.955 $\pm$ 0.003
& 0.921 $\pm$ 0.002
& 0.795 $\pm$ 0.009
& 0.879 $\pm$ 0.006
& 0.804 $\pm$ 0.008 \\

& \cellcolor{LastRowRed}1.5
& \cellcolor{LastRowRed}0.10
& \cellcolor{LastRowRed}0.952 $\pm$ 0.005
& \cellcolor{LastRowRed}0.958 $\pm$ 0.008
& \cellcolor{LastRowRed}0.960 $\pm$ 0.006
& \cellcolor{LastRowRed}0.851 $\pm$ 0.002
& \cellcolor{LastRowRed}0.935 $\pm$ 0.002
& \cellcolor{LastRowRed}0.902 $\pm$ 0.002
& \cellcolor{LastRowRed}0.785 $\pm$ 0.005
& \cellcolor{LastRowRed}0.875 $\pm$ 0.004
& \cellcolor{LastRowRed}0.790 $\pm$ 0.006 \\

\midrule

\rowcolor{FirstRowGray}
\cellcolor{white}\multirow{3}{*}{Qwen3-32B}
& 1.0 & 0.05
& 0.966 $\pm$ 0.005
& 0.974 $\pm$ 0.005
& 0.972 $\pm$ 0.004
& 0.881 $\pm$ 0.004
& 0.956 $\pm$ 0.002
& 0.929 $\pm$ 0.002
& 0.805 $\pm$ 0.005
& 0.868 $\pm$ 0.004
& 0.813 $\pm$ 0.006 \\

& 1.2 & 0.05
& 0.964 $\pm$ 0.004
& 0.971 $\pm$ 0.005
& 0.971 $\pm$ 0.004
& 0.879 $\pm$ 0.004
& 0.952 $\pm$ 0.003
& 0.927 $\pm$ 0.002
& 0.804 $\pm$ 0.006
& 0.860 $\pm$ 0.006
& 0.810 $\pm$ 0.007 \\

& \cellcolor{LastRowRed}1.5
& \cellcolor{LastRowRed}0.10
& \cellcolor{LastRowRed}0.956 $\pm$ 0.004
& \cellcolor{LastRowRed}0.964 $\pm$ 0.005
& \cellcolor{LastRowRed}0.965 $\pm$ 0.004
& \cellcolor{LastRowRed}0.876 $\pm$ 0.005
& \cellcolor{LastRowRed}0.944 $\pm$ 0.004
& \cellcolor{LastRowRed}0.922 $\pm$ 0.003
& \cellcolor{LastRowRed}0.792 $\pm$ 0.007
& \cellcolor{LastRowRed}0.872 $\pm$ 0.006
& \cellcolor{LastRowRed}0.791 $\pm$ 0.008 \\

\bottomrule
\end{tabular}%
}
\endgroup
\end{table*}

The argument works for any depth and any valid numbers of query and
KV heads. Within each such architecture, exact full rank holds for
almost every parameter choice (Corollary~\ref{cor:two-token-rank}).

For evaluated LLMs, Figure~\ref{fig:rank_row_index} measures how many
directions remain distinguishable at a positive tolerance. We scan $X$
in order, normalize each nonzero row to a unit
vector $u$, and retain it if $\|u-\Pi_S u\|_2>\tau$, where $\Pi_S$
projects onto the span $S$ of previously retained rows. Each acceptance
adds one dimension to $S$. At $\tau=0.0125$, both the Base and Expanded
vocabularies reach $d$ on all seven checkpoints. At $\tau=0.05$, all seven fall short in
both settings. Theorem~\ref{thm:two-token-rank} concerns exact rank and gives
no lower bound on the smallest singular value.

With only one token, every position starts with the same embedding,
regardless of sequence length. Assume that positional information enters
only through RoPE on queries and keys. If a block's input states are identical, each head has the same value vector $v$ at every position.
Even when attention weights vary with position, their weighted sum
at position $t$ is $\sum_{s\leq t}\alpha_{ts}v=v$. RMSNorm, the
positionwise FFN, and residual addition preserve this equality.
By induction, each residual-stream location contributes at most one
distinct row to $X$ across all positions and lengths. For an $L$-block decoder, counting the embedding output and two residual-addition sites per block gives $\operatorname{rank}(X)\leq\min\{d,2L+1\}$. Thus, for $d>2L+1$, full rank requires two distinct tokens, and
Theorem~\ref{thm:two-token-rank} shows they can suffice. This bound excludes looped architectures with unbounded depth.

\begin{figure}[t]
  \centering
 \includegraphics[width=0.99\linewidth]{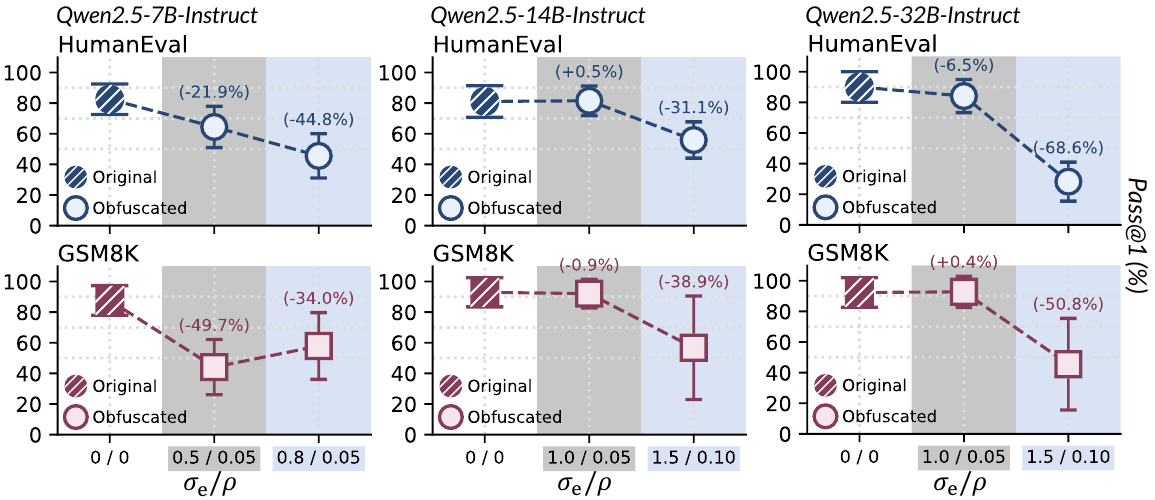}
\caption{Model utility drops significantly within the noise range ($\sigma_{\mathrm{e}}/\rho$) vulnerable to our attack.}
  \label{fig:main_utility}
  \vspace{-2pt}
\end{figure}

\vspace{-2pt}
\section{Experimental Evaluation}

\subsection{Experimental Setup}

\noindent\textbf{Implementation Details.}
For model obfuscation, we follow the TWIST configuration~\cite{twist} with $\lambda = 0.3$ and calibrate the RMSNorm correction scalar $\kappa$ using 65,536 samples. For the noise coefficients $\sigma_{\mathrm{e}}/\rho$ governing TWIST's privacy-utility trade-off, we set $\sigma_{\mathrm{e}}/\rho = 0.5/0.05$ for 7B--8B models and $1.0/0.05$ for larger models, while also evaluating \textit{PairLens} under stronger noise. For attention block permutation, we set the maximum window size to $\beta = 8$ and the window sampling parameter to $\gamma = 10^3$. For data reconstruction, we conduct experiments across three random seeds; for each seed, we run forward inference on the first $600$ samples and reconstruct every $10$th sample, reporting the mean and standard deviation. All sampling-based experiments, including EchoProbe and utility evaluations, use a temperature of $0.65$, $\text{top-}p = 0.95$, and $\text{top-}k = 20$. All utility evaluations are performed in \texttt{bfloat16}, whereas all components of \textit{PairLens} use \texttt{float32} for models up to 14B and \texttt{bfloat16} for larger models. All experiments are conducted on NVIDIA RTX PRO 6000 Blackwell GPUs.


\begin{table*}[t]
\centering
\caption{Attack performance of \textit{PairLens} under the split-inference setting.}
\label{tab:split_attack_performance}

\begingroup
\setlength{\tabcolsep}{4pt}
\renewcommand{\arraystretch}{1.0}

\resizebox{0.92\textwidth}{!}{%
\begin{tabular}{@{}lccccccccc@{}}
\toprule
\multirow{2}{*}{\textbf{Model}}
& \multicolumn{3}{c}{\textbf{CodeAlpaca}}
& \multicolumn{3}{c}{\textbf{GSM8K}}
& \multicolumn{3}{c}{\textbf{PIQA}} \\
\cline{2-4}
\cline{5-7}
\cline{8-10}
& RougeL-F ($\uparrow$)
& Meteor ($\uparrow$)
& TRR ($\uparrow$)
& RougeL-F ($\uparrow$)
& Meteor ($\uparrow$)
& TRR ($\uparrow$)
& RougeL-F ($\uparrow$)
& Meteor ($\uparrow$)
& TRR ($\uparrow$) \\
\hline

Llama3-8B-Instruct
& 0.903{\scriptsize $\pm$0.017}
& 0.922{\scriptsize $\pm$0.010}
& 0.902{\scriptsize $\pm$0.015}
& 0.781{\scriptsize $\pm$0.003}
& 0.865{\scriptsize $\pm$0.006}
& 0.818{\scriptsize $\pm$0.004}
& 0.819{\scriptsize $\pm$0.008}
& 0.905{\scriptsize $\pm$0.006}
& 0.761{\scriptsize $\pm$0.010} \\
\hline

Qwen2.5-7B-Instruct
& 0.961{\scriptsize $\pm$0.008}
& 0.973{\scriptsize $\pm$0.005}
& 0.968{\scriptsize $\pm$0.008}
& 0.919{\scriptsize $\pm$0.003}
& 0.944{\scriptsize $\pm$0.006}
& 0.933{\scriptsize $\pm$0.001}
& 0.946{\scriptsize $\pm$0.003}
& 0.964{\scriptsize $\pm$0.001}
& 0.958{\scriptsize $\pm$0.002} \\
\hline

Qwen2.5-14B-Instruct
& 0.956{\scriptsize $\pm$0.011}
& 0.967{\scriptsize $\pm$0.011}
& 0.959{\scriptsize $\pm$0.012}
& 0.933{\scriptsize $\pm$0.004}
& 0.972{\scriptsize $\pm$0.005}
& 0.950{\scriptsize $\pm$0.001}
& 0.901{\scriptsize $\pm$0.008}
& 0.965{\scriptsize $\pm$0.007}
& 0.902{\scriptsize $\pm$0.007} \\
\hline

Qwen2.5-32B-Instruct
& 0.961{\scriptsize $\pm$0.010}
& 0.970{\scriptsize $\pm$0.010}
& 0.965{\scriptsize $\pm$0.010}
& 0.935{\scriptsize $\pm$0.005}
& 0.968{\scriptsize $\pm$0.005}
& 0.952{\scriptsize $\pm$0.003}
& 0.895{\scriptsize $\pm$0.009}
& 0.960{\scriptsize $\pm$0.010}
& 0.896{\scriptsize $\pm$0.007} \\
\hline

Qwen3-8B
& 0.957{\scriptsize $\pm$0.011}
& 0.966{\scriptsize $\pm$0.011}
& 0.958{\scriptsize $\pm$0.012}
& 0.893{\scriptsize $\pm$0.006}
& 0.947{\scriptsize $\pm$0.003}
& 0.924{\scriptsize $\pm$0.001}
& 0.899{\scriptsize $\pm$0.009}
& 0.970{\scriptsize $\pm$0.008}
& 0.880{\scriptsize $\pm$0.018} \\
\hline

Qwen3-14B
& 0.956{\scriptsize $\pm$0.008}
& 0.965{\scriptsize $\pm$0.012}
& 0.959{\scriptsize $\pm$0.007}
& 0.922{\scriptsize $\pm$0.007}
& 0.965{\scriptsize $\pm$0.004}
& 0.945{\scriptsize $\pm$0.004}
& 0.892{\scriptsize $\pm$0.005}
& 0.964{\scriptsize $\pm$0.008}
& 0.882{\scriptsize $\pm$0.012} \\
\hline

Qwen3-32B
& 0.955{\scriptsize $\pm$0.007}
& 0.959{\scriptsize $\pm$0.006}
& 0.952{\scriptsize $\pm$0.006}
& 0.934{\scriptsize $\pm$0.007}
& 0.973{\scriptsize $\pm$0.004}
& 0.947{\scriptsize $\pm$0.003}
& 0.894{\scriptsize $\pm$0.008}
& 0.946{\scriptsize $\pm$0.005}
& 0.873{\scriptsize $\pm$0.012} \\

\bottomrule
\end{tabular}%
}

\endgroup
\end{table*}


\begin{table*}[t]
\centering
\caption{Comparison of attack strategies on three datasets.
Bold scores indicate the highest mean, while underlined
scores indicate the second-highest distinct mean for
each model and metric.}
\label{tab:moe-attack-comparison}

\begingroup
\setlength{\tabcolsep}{4pt}
\renewcommand{\arraystretch}{1.0}

\resizebox{0.92\textwidth}{!}{%
\begin{tabular}{@{}llccccccccc@{}}
\toprule
\multirow{2}{*}{\textbf{Model}}
& \multirow{2}{*}{\textbf{Attack Strategy}}
& \multicolumn{3}{c}{\textbf{CodeAlpaca}}
& \multicolumn{3}{c}{\textbf{GSM8K}}
& \multicolumn{3}{c}{\textbf{PIQA}} \\
\cmidrule(lr){3-5}
\cmidrule(lr){6-8}
\cmidrule(l){9-11}
& & RougeL-F ($\uparrow$) & Meteor ($\uparrow$) & TRR ($\uparrow$)
  & RougeL-F ($\uparrow$) & Meteor ($\uparrow$) & TRR ($\uparrow$)
  & RougeL-F ($\uparrow$) & Meteor ($\uparrow$) & TRR ($\uparrow$) \\
\cline{1-11}

\multirow{2}{*}{\shortstack[l]{Qwen3-30B\\[-1pt]-A3B}}
& \textbf{\textit{Native Routing}}
& \textbf{0.848}{\scriptsize $\pm$0.005}
& \textbf{0.888}{\scriptsize $\pm$0.010}
& \textbf{0.850}{\scriptsize $\pm$0.010}
& \textbf{0.828}{\scriptsize $\pm$0.004}
& \textbf{0.869}{\scriptsize $\pm$0.004}
& \textbf{0.838}{\scriptsize $\pm$0.001}
& \textbf{0.783}{\scriptsize $\pm$0.004}
& \textbf{0.855}{\scriptsize $\pm$0.004}
& \textbf{0.776}{\scriptsize $\pm$0.007} \\

& \textit{Full Mixture}
& \underline{0.462}{\scriptsize $\pm$0.002}
& \underline{0.347}{\scriptsize $\pm$0.009}
& \underline{0.408}{\scriptsize $\pm$0.008}
& \underline{0.519}{\scriptsize $\pm$0.007}
& \underline{0.438}{\scriptsize $\pm$0.008}
& \underline{0.532}{\scriptsize $\pm$0.009}
& \underline{0.412}{\scriptsize $\pm$0.006}
& \underline{0.308}{\scriptsize $\pm$0.009}
& \underline{0.385}{\scriptsize $\pm$0.005} \\

\cline{1-11}

\multirow{2}{*}{\shortstack[l]{Qwen3-235B\\[-1pt]-A22B}}
& \textbf{\textit{Native Routing}}
& \textbf{0.936}{\scriptsize $\pm$0.006}
& \textbf{0.952}{\scriptsize $\pm$0.006}
& \textbf{0.942}{\scriptsize $\pm$0.007}
& \textbf{0.893}{\scriptsize $\pm$0.005}
& \textbf{0.947}{\scriptsize $\pm$0.006}
& \textbf{0.920}{\scriptsize $\pm$0.001}
& \textbf{0.838}{\scriptsize $\pm$0.004}
& \textbf{0.937}{\scriptsize $\pm$0.003}
& \textbf{0.806}{\scriptsize $\pm$0.004} \\

& \textit{Full Mixture}
& \underline{0.785}{\scriptsize $\pm$0.001}
& \underline{0.778}{\scriptsize $\pm$0.001}
& \underline{0.792}{\scriptsize $\pm$0.001}
& \underline{0.724}{\scriptsize $\pm$0.005}
& \underline{0.763}{\scriptsize $\pm$0.004}
& \underline{0.774}{\scriptsize $\pm$0.003}
& \underline{0.632}{\scriptsize $\pm$0.014}
& \underline{0.628}{\scriptsize $\pm$0.011}
& \underline{0.618}{\scriptsize $\pm$0.015} \\

\cline{1-11}

\multirow{2}{*}{\shortstack[l]{Qwen3-Coder\\[-1pt]-480B-A35B}}
& \textbf{\textit{Native Routing}}
& \textbf{0.929}{\scriptsize $\pm$0.004}
& \textbf{0.947}{\scriptsize $\pm$0.006}
& \textbf{0.941}{\scriptsize $\pm$0.006}
& \textbf{0.888}{\scriptsize $\pm$0.005}
& \textbf{0.941}{\scriptsize $\pm$0.003}
& \textbf{0.918}{\scriptsize $\pm$0.003}
& \textbf{0.842}{\scriptsize $\pm$0.004}
& \textbf{0.892}{\scriptsize $\pm$0.006}
& \textbf{0.842}{\scriptsize $\pm$0.006} \\

& \textit{Full Mixture}
& \underline{0.899}{\scriptsize $\pm$0.005}
& \underline{0.904}{\scriptsize $\pm$0.008}
& \underline{0.903}{\scriptsize $\pm$0.008}
& \underline{0.840}{\scriptsize $\pm$0.010}
& \underline{0.903}{\scriptsize $\pm$0.003}
& \underline{0.881}{\scriptsize $\pm$0.003}
& \underline{0.794}{\scriptsize $\pm$0.008}
& \underline{0.801}{\scriptsize $\pm$0.010}
& \underline{0.756}{\scriptsize $\pm$0.010} \\

\cline{1-11}

\multirow{3}{*}{\shortstack[l]{DeepSeek\\[-1pt]-V3.1}}
& \textbf{\textit{Native Routing}}
& \underline{0.850}{\scriptsize $\pm$0.010}
& \underline{0.834}{\scriptsize $\pm$0.014}
& \underline{0.841}{\scriptsize $\pm$0.014}
& \underline{0.768}{\scriptsize $\pm$0.009}
& \underline{0.720}{\scriptsize $\pm$0.010}
& \underline{0.759}{\scriptsize $\pm$0.008}
& \underline{0.715}{\scriptsize $\pm$0.005}
& \underline{0.719}{\scriptsize $\pm$0.006}
& \underline{0.719}{\scriptsize $\pm$0.003} \\

& \textit{Full Mixture}
& \textbf{0.858}{\scriptsize $\pm$0.005}
& \textbf{0.843}{\scriptsize $\pm$0.010}
& \textbf{0.849}{\scriptsize $\pm$0.011}
& \textbf{0.800}{\scriptsize $\pm$0.009}
& \textbf{0.805}{\scriptsize $\pm$0.006}
& \textbf{0.810}{\scriptsize $\pm$0.003}
& \textbf{0.745}{\scriptsize $\pm$0.011}
& \textbf{0.764}{\scriptsize $\pm$0.008}
& \textbf{0.765}{\scriptsize $\pm$0.010} \\

& \textit{Shared-Expert-Only}
& 0.696{\scriptsize $\pm$0.006}
& 0.633{\scriptsize $\pm$0.008}
& 0.679{\scriptsize $\pm$0.011}
& 0.638{\scriptsize $\pm$0.010}
& 0.552{\scriptsize $\pm$0.019}
& 0.625{\scriptsize $\pm$0.011}
& 0.594{\scriptsize $\pm$0.004}
& 0.564{\scriptsize $\pm$0.003}
& 0.598{\scriptsize $\pm$0.002} \\

\cline{1-11}

\multirow{3}{*}{\shortstack[l]{GLM-4.7}}
& \textbf{\textit{Native Routing}}
& \textbf{0.839}{\scriptsize $\pm$0.001}
& \textbf{0.821}{\scriptsize $\pm$0.004}
& \underline{0.821}{\scriptsize $\pm$0.003}
& \textbf{0.777}{\scriptsize $\pm$0.005}
& \textbf{0.767}{\scriptsize $\pm$0.003}
& \textbf{0.777}{\scriptsize $\pm$0.002}
& \textbf{0.680}{\scriptsize $\pm$0.003}
& \underline{0.668}{\scriptsize $\pm$0.007}
& \underline{0.632}{\scriptsize $\pm$0.005} \\

& \textit{Full Mixture}
& \underline{0.820}{\scriptsize $\pm$0.003}
& \underline{0.810}{\scriptsize $\pm$0.003}
& \textbf{0.823}{\scriptsize $\pm$0.004}
& \underline{0.764}{\scriptsize $\pm$0.006}
& \textbf{0.767}{\scriptsize $\pm$0.005}
& \underline{0.772}{\scriptsize $\pm$0.004}
& \underline{0.672}{\scriptsize $\pm$0.008}
& \textbf{0.691}{\scriptsize $\pm$0.007}
& \textbf{0.645}{\scriptsize $\pm$0.009} \\

& \textit{Shared-Expert-Only}
& 0.774{\scriptsize $\pm$0.012}
& 0.752{\scriptsize $\pm$0.015}
& 0.769{\scriptsize $\pm$0.012}
& 0.678{\scriptsize $\pm$0.008}
& \underline{0.631}{\scriptsize $\pm$0.006}
& 0.656{\scriptsize $\pm$0.006}
& 0.602{\scriptsize $\pm$0.011}
& 0.620{\scriptsize $\pm$0.010}
& 0.569{\scriptsize $\pm$0.009} \\

\bottomrule
\end{tabular}%
}
\endgroup
\end{table*}

\noindent\textbf{Learning-Based Inverter.}
Once \textit{PairLens} estimates the decoding matrix $\widehat{Q}_{\mathrm{dum}}^{*}$ and projects obfuscated hidden states back into the original representation space ($\widehat{H} = \widetilde{H}\widehat{Q}_{\mathrm{dum}}^{*}$), we directly employ the representation inversion attack-specifically, the learning-based forward inversion paradigm from BiSR~\cite{bisr}-to reconstruct plaintext text from $\widehat{H}$. See Appendix~\ref{section_app:sip} for architecture and training details.

\noindent\textbf{Models and Datasets.}
For dense architectures, we evaluate seven models: Llama3-8B-Instruct~\cite{llama3}, Qwen2.5-7B-Instruct, Qwen2.5-14B-Instruct, Qwen2.5-32B-Instruct~\cite{qwen25}, Qwen3-8B, Qwen3-14B, and Qwen3-32B~\cite{qwen3}. We adopt the same seven dense models for the split-inference setting. For large-scale Mixture-of-Experts (MoE) architectures, we evaluate five frontier models: Qwen3-30B-A3B, Qwen3-235B-A22B, Qwen3-Coder-480B-A35B-Instruct~\cite{qwen3}, DeepSeek-V3.1~\cite{deepseekv31}, and GLM-4.7~\cite{glm47}. We conduct data reconstruction attacks on the training splits of three datasets-CodeAlpaca~\cite{codealpaca}, GSM8K~\cite{gsm8k}, and PIQA~\cite{piqa}-targeting the entire question-answer sequence for each sample.

\begin{figure}[t]
  \centering
 \includegraphics[width=0.98\linewidth]{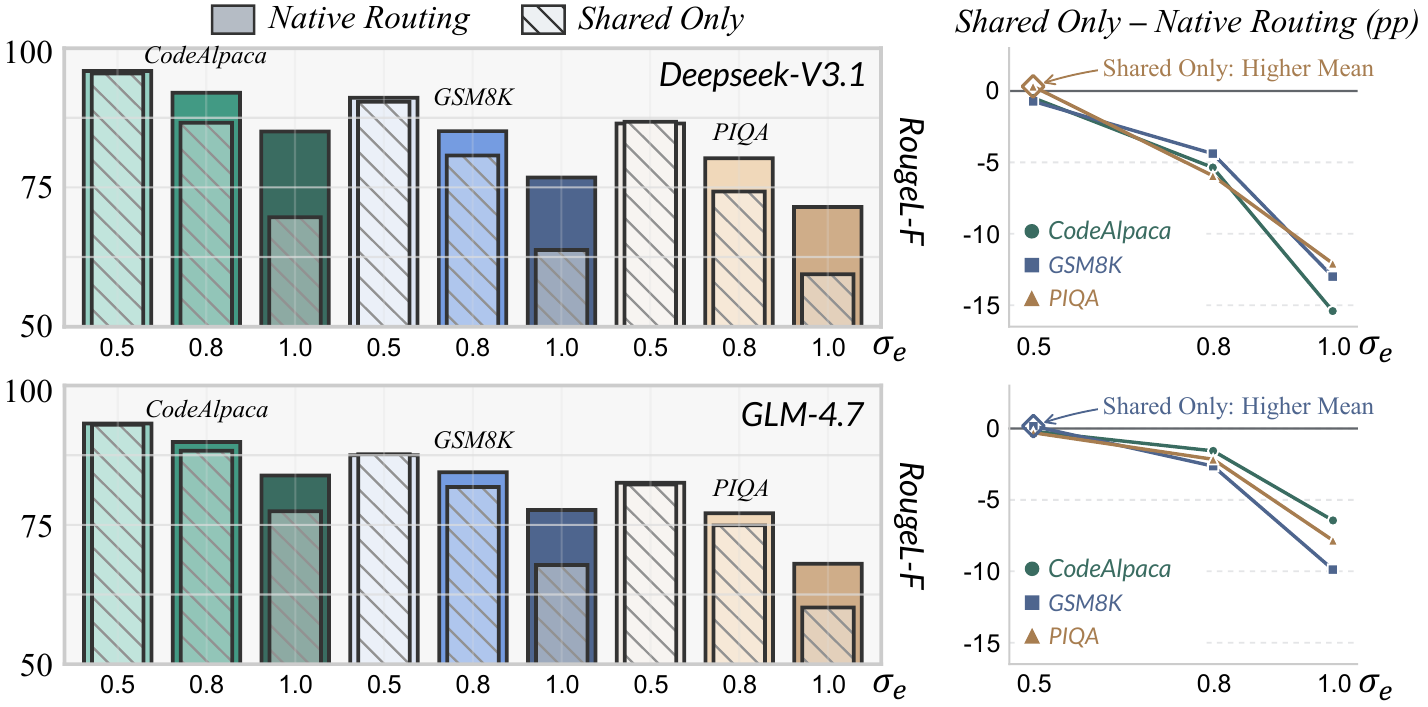}
\caption{Attack performance comparison between \textit{Native Routing} and \textit{Shared-Expert-Only} across noise levels.}
  \label{fig:moe_different_noise}
  \vspace{-6pt}
\end{figure}

\noindent\textbf{Evaluation Metrics.}
We evaluate the text reconstruction performance of \textit{PairLens} using three metrics: $\boldsymbol{(i)}$ ROUGE-L F1 (RougeL-F)~\cite{rouge} for sequence-level overlap; $\boldsymbol{(ii)}$ METEOR~\cite{meteor} as a complementary semantically aware metric; and $\boldsymbol{(iii)}$ Token Recovery Rate (TRR) for exact token-level match accuracy. For model utility evaluation, we measure task performance using Pass@1 under sampling.


\begin{table}[t]
\centering
\caption{Known token correspondences for DeepSeek-V3.1
and GLM-4.7.}
\label{tab:deepseek-glm-tokens}

\begingroup
\setlength{\tabcolsep}{5pt}
\renewcommand{\arraystretch}{1.25}

\resizebox{\columnwidth}{!}{%
\begin{tabular}{@{}l|l|l|c@{}}
\toprule
\textbf{Models}
& \begin{tabular}[c]{@{}l@{}}
  \textbf{Template/Control Tokens}\\
  \textbf{/Token Count}
  \end{tabular}
& \begin{tabular}[c]{@{}l@{}}
  \textbf{System-Prompt-Derived}\\
  \textbf{Tokens/Token Count}
  \end{tabular}
& \begin{tabular}[c]{@{}c@{}}
  \textbf{Total Token}\\
  \textbf{Count}
  \end{tabular} \\
\hline

\shortstack[l]{DeepSeek\\-V3.1}
& \begin{tabular}[c]{@{}l@{}}
"\textless{}|begin\_of\_sentence|\textgreater{}",
"\textless{}|end\_of\_sentence|\textgreater{}" \\
"\textless{}|\_pad\_|\textgreater{}",
"\textless{}|User|\textgreater{}",
"\textless{}|Assistant|\textgreater{}" \\
"\textless{}think\textgreater{}",
"\textless{}/think\textgreater{}" \\
"\textless{}|tool\_calls\_begin|\textgreater{}",
"\textless{}|tool\_calls\_end|\textgreater{}" \\
"\textless{}|tool\_call\_begin|\textgreater{}",
"\textless{}|tool\_call\_end|\textgreater{}" \\
"\textless{}|tool\_output\_begin|\textgreater{}",
"\textless{}|tool\_output\_end|\textgreater{}" \\
"\textless{}|tool\_sep|\textgreater{}" \\
"\textless{}|search\_begin|\textgreater{}",
"\textless{}|search\_end|\textgreater{}" / 16
\end{tabular}
& \begin{tabular}[c]{@{}l@{}}
"You", "\_are", "\_a", "\_helpful" \\
"\_assistant", "." / 6
\end{tabular}
& 22 \\
\hline

GLM-4.7
& \begin{tabular}[c]{@{}l@{}}
"[gMASK]", "\textless{}sop\textgreater{}" \\
"\textless{}|system|\textgreater{}",
"\textless{}|user|\textgreater{}",
"\textless{}|assistant|\textgreater{}" \\
"\textless{}|observation|\textgreater{}",
"\textless{}|endoftext|\textgreater{}" \\
"\textless{}think\textgreater{}",
"\textless{}/think\textgreater{}" \\
"\textless{}tool\_call\textgreater{}",
"\textless{}/tool\_call\textgreater{}" \\
"\textless{}tool\_response\textgreater{}",
"\textless{}/tool\_response\textgreater{}" \\
"\textless{}arg\_key\textgreater{}",
"\textless{}/arg\_key\textgreater{}" \\
"\textless{}arg\_value\textgreater{}",
"\textless{}/arg\_value\textgreater{}" / 17
\end{tabular}
& \begin{tabular}[c]{@{}l@{}}
"You", "\_are", "\_a", "\_helpful" \\
"\_assistant", "." / 6
\end{tabular}
& 23 \\

\bottomrule
\end{tabular}%
}
\endgroup
\vspace{-6pt}
\end{table}

\subsection{Attack Effectiveness}
\noindent\textbf{Attack Effectiveness on Dense LLMs.}
Table~\ref{tab:dense_main} reports the attack results across seven dense LLMs under the Probe-Augmented Setting. \textit{PairLens} remains highly effective even under elevated noise settings, where model utility already suffers substantial degradation, as shown in Figure~\ref{fig:main_utility}. In addition, we report the attack results under the Base Setting, which achieves comparable effectiveness under the default noise configurations in Table~\ref{tab_app:base_setting}. We set the number of randomly collected samples per position, $K_{\text{pair}}$, to $1{,}536$ and $2{,}048$ for the two settings, respectively.

\begin{figure}[t]
  \centering
 \includegraphics[width=1.0\linewidth]{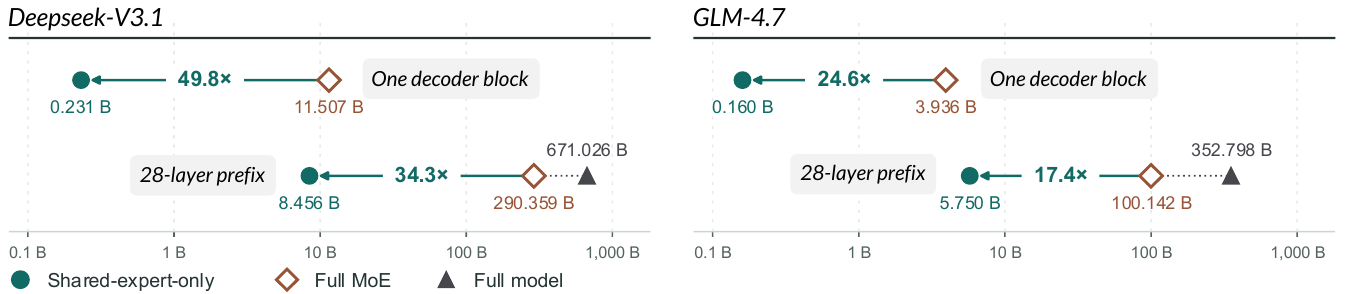}
  \caption{Memory overhead reduction of the shared-expert-only mode over full MoE loading.}
  \label{fig:shared_expert_only_cost}
\end{figure}

\begin{figure}[t]
  \centering
 \includegraphics[width=1.0\linewidth]{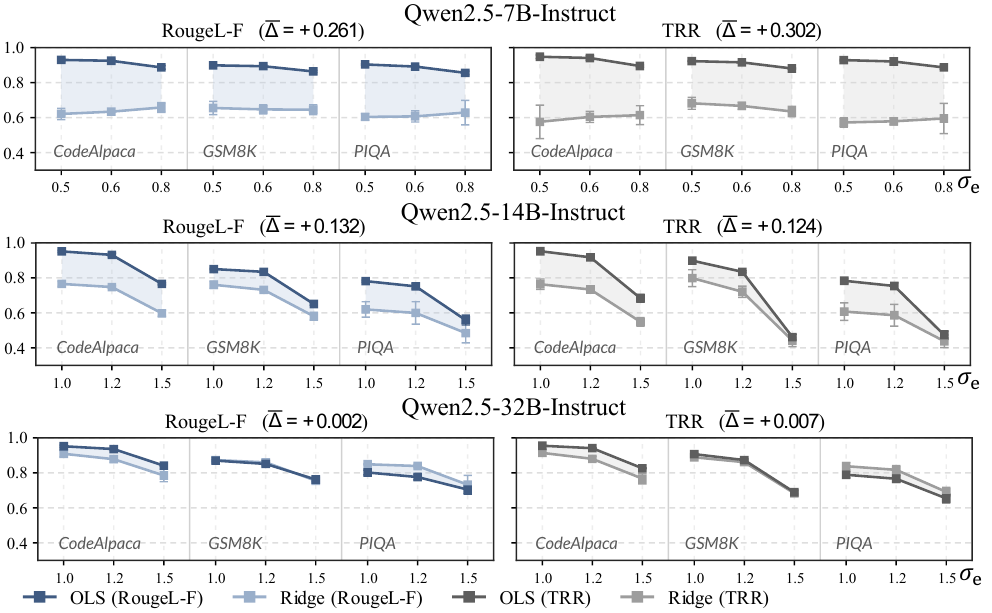}
\caption{Attack Performance comparison between Ordinary Least Squares and Ridge regression.}
  \label{fig:ablation_ols_ridge}
\end{figure}

\begin{figure}[t]
  \centering
 \includegraphics[width=0.94\linewidth]{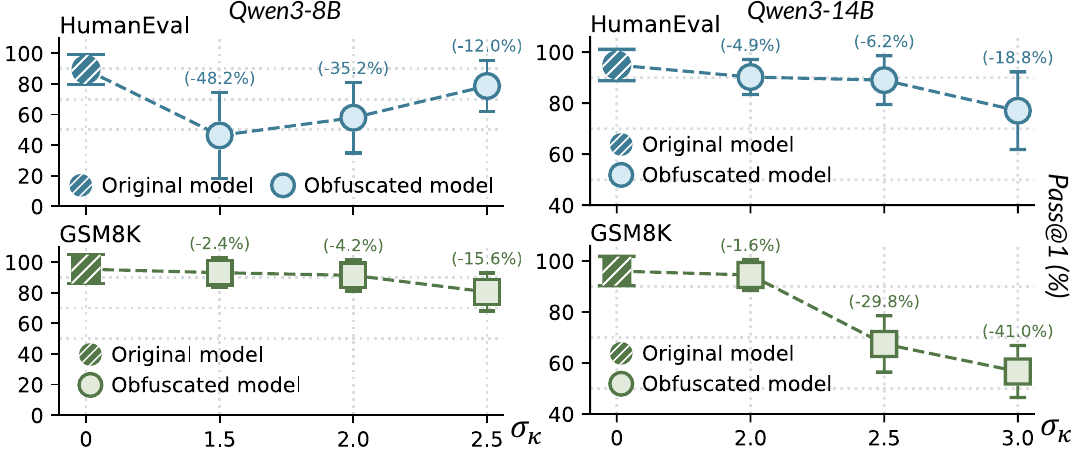}
\caption{Model utility degradation as $\sigma_{\kappa}$ increases.}
  \label{fig:adaptive_utility}
\end{figure}

\noindent\textbf{Attack Effectiveness under Split Inference.}
We keep the embedding layer, first decoder layer, and output head on the client, while obfuscating the server-side trunk via Twist under default noise. Returned hidden states remain in the secret representation space and are projected by the local output head (left-multiplied by the right inverse of $\widehat{P}$). Collecting hidden states from all server-side residual-addition sites, we report the performance of \textit{PairLens} under split-inference in Table~\ref{tab:split_attack_performance}. In addition,  we further evaluate \textit{PairLens} against another split-inference defense, STIP, attack evaluation and details on this scheme are provided in Appendix~\ref{section_app:stip}.

\noindent\textbf{Attack Effectiveness on MoE LLMs.}
For large-scale MoE models, the tokens used for DeepSeek-V3.1 and GLM-4.7 are listed in Table~\ref{tab:deepseek-glm-tokens}, whereas the Qwen3 MoE series adopts the token set from the Probe-Augmented Setting (with \texttt{<think>} and \texttt{</think>} omitted for Qwen3-Coder-480B-A35B-Instruct, which lacks these tags). We set the number of projection directions to $96$, corresponding to $96$ buckets. Across all MoE models, we collect $X$ and $Y$ using only the first $28$ layers. Table~\ref{tab:moe-attack-comparison} reports the results across the three attack modes under default noise setting: native routing achieves favorable performance, while the shared-expert-only mode trails slightly but substantially reduces both memory and runtime overhead, as shown in Figure~\ref{fig:shared_expert_only_cost}. Moreover, as noise decreases, the performance of the shared-expert-only mode rapidly approaches that of native routing, as shown in Figure~\ref{fig:moe_different_noise}.

\begin{figure}[t]
  \centering
 \includegraphics[width=1.0\linewidth]{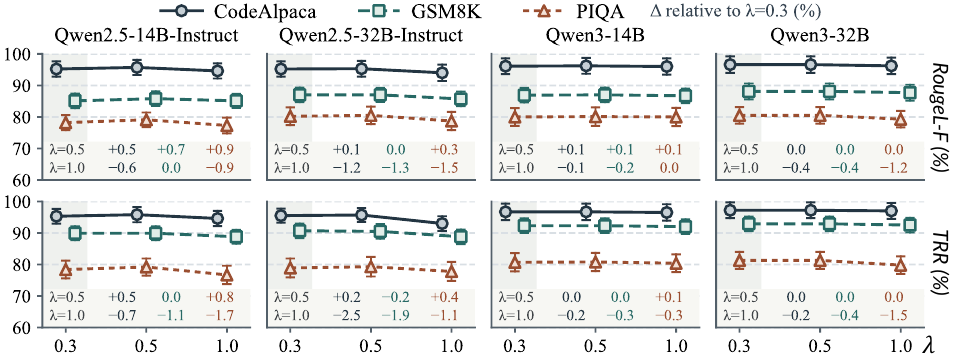}
\caption{Attack performance under adaptive $\lambda$.}
  \label{fig:lamda}
\end{figure}


\begin{table}[t]
\centering
\caption{Attack performance under adaptive $\sigma_{\mathcal{K}}$.}
\label{tab:adaptive}

\begingroup
\setlength{\tabcolsep}{5pt}
\renewcommand{\arraystretch}{1.12}

\resizebox{0.86\columnwidth}{!}{%
\begin{tabular}{@{}c|c|c|ccc@{}}
\toprule
Model
& Dataset
& $\sigma_{\mathcal{K}}$
& RougeL-F ($\uparrow$)
& Meteor ($\uparrow$)
& TRR ($\uparrow$) \\
\hline

\multirow{9}{*}{Qwen3-8B}
& \multirow{3}{*}{CodeAlpaca}
& 1.5
& \textbf{0.914}{\scriptsize $\pm$0.003}
& \textbf{0.912}{\scriptsize $\pm$0.007}
& \textbf{0.900}{\scriptsize $\pm$0.005} \\

\cline{3-6}

& & 2.0
& \underline{0.835}{\scriptsize $\pm$0.004}
& \underline{0.827}{\scriptsize $\pm$0.007}
& \underline{0.837}{\scriptsize $\pm$0.003} \\

\cline{3-6}

& & 2.5
& 0.722{\scriptsize $\pm$0.006}
& 0.669{\scriptsize $\pm$0.003}
& 0.712{\scriptsize $\pm$0.002} \\

\cline{2-6}

& \multirow{3}{*}{GSM8K}
& 1.5
& \textbf{0.868}{\scriptsize $\pm$0.005}
& \textbf{0.871}{\scriptsize $\pm$0.003}
& \textbf{0.856}{\scriptsize $\pm$0.002} \\

\cline{3-6}

& & 2.0
& \underline{0.787}{\scriptsize $\pm$0.006}
& \underline{0.840}{\scriptsize $\pm$0.002}
& \underline{0.833}{\scriptsize $\pm$0.003} \\

\cline{3-6}

& & 2.5
& 0.670{\scriptsize $\pm$0.011}
& 0.627{\scriptsize $\pm$0.008}
& 0.681{\scriptsize $\pm$0.004} \\

\cline{2-6}

& \multirow{3}{*}{PIQA}
& 1.5
& \textbf{0.877}{\scriptsize $\pm$0.006}
& \textbf{0.901}{\scriptsize $\pm$0.002}
& \textbf{0.872}{\scriptsize $\pm$0.008} \\

\cline{3-6}

& & 2.0
& \underline{0.777}{\scriptsize $\pm$0.009}
& \underline{0.768}{\scriptsize $\pm$0.016}
& \underline{0.786}{\scriptsize $\pm$0.009} \\

\cline{3-6}

& & 2.5
& 0.657{\scriptsize $\pm$0.011}
& 0.597{\scriptsize $\pm$0.008}
& 0.622{\scriptsize $\pm$0.001} \\

\hline

\multirow{9}{*}{Qwen3-14B}
& \multirow{3}{*}{CodeAlpaca}
& 2
& \textbf{0.955}{\scriptsize $\pm$0.004}
& \textbf{0.963}{\scriptsize $\pm$0.006}
& \textbf{0.963}{\scriptsize $\pm$0.005} \\

\cline{3-6}

& & 2.5
& \underline{0.943}{\scriptsize $\pm$0.004}
& \underline{0.949}{\scriptsize $\pm$0.006}
& \underline{0.951}{\scriptsize $\pm$0.005} \\

\cline{3-6}

& & 3
& 0.910{\scriptsize $\pm$0.008}
& 0.899{\scriptsize $\pm$0.008}
& 0.915{\scriptsize $\pm$0.005} \\

\cline{2-6}

& \multirow{3}{*}{GSM8K}
& 2
& \textbf{0.863}{\scriptsize $\pm$0.004}
& \textbf{0.949}{\scriptsize $\pm$0.003}
& \textbf{0.916}{\scriptsize $\pm$0.002} \\

\cline{3-6}

& & 2.5
& \underline{0.839}{\scriptsize $\pm$0.005}
& \underline{0.922}{\scriptsize $\pm$0.004}
& \underline{0.892}{\scriptsize $\pm$0.004} \\

\cline{3-6}

& & 3
& 0.820{\scriptsize $\pm$0.005}
& 0.870{\scriptsize $\pm$0.005}
& 0.857{\scriptsize $\pm$0.003} \\

\cline{2-6}

& \multirow{3}{*}{PIQA}
& 2
& \textbf{0.786}{\scriptsize $\pm$0.005}
& \textbf{0.882}{\scriptsize $\pm$0.006}
& \textbf{0.797}{\scriptsize $\pm$0.007} \\

\cline{3-6}

& & 2.5
& \underline{0.770}{\scriptsize $\pm$0.007}
& \underline{0.863}{\scriptsize $\pm$0.008}
& \underline{0.779}{\scriptsize $\pm$0.010} \\

\cline{3-6}

& & 3
& 0.719{\scriptsize $\pm$0.012}
& 0.713{\scriptsize $\pm$0.016}
& 0.663{\scriptsize $\pm$0.016} \\

\bottomrule
\end{tabular}%
}
\endgroup
\end{table}

\subsection{Adaptive Defenses}
We further investigate the effectiveness of \textit{PairLens} against adaptive defenses. Specifically, we consider an informed defender who selectively injects amplified noise-scaled by $\sigma_{\mathcal{K}}$-into the embeddings of the known token set $\mathcal{K}$, while keeping all remaining tokens under the default noise setting. Note that this constitutes a strong, defender-favorable assumption: in practice, defenders rarely know which specific tokens have been compromised, whereas our evaluation grants the defender exact knowledge of $\mathcal{K}$.

As shown in Table~\ref{tab:adaptive} and Figure~\ref{fig:adaptive_utility}, moderate increases in $\sigma_{\mathcal{K}}$ fail to deter \textit{PairLens}, whereas aggressively escalating $\sigma_{\mathcal{K}}$ only partially curbs reconstruction accuracy at the cost of severe utility degradation. Thus, even when the leaked token set is fully known, targeted noise injection faces an untenable utility-privacy trade-off.

\subsection{Ablation Studies}
\noindent\textbf{Impact of Regression Method.}
We compare OLS with Ridge regression~\cite{ridge} for solving the transformation matrix. As shown in Figure~\ref{fig:ablation_ols_ridge}, OLS consistently outperforms Ridge regression. Given sufficient samples, the regression problem is well-conditioned and overdetermined, where OLS provides an unbiased estimator; in contrast, the $\ell_2$ regularization in Ridge regression introduces shrinkage bias that degrades recovery accuracy.

\noindent\textbf{Impact of Orthogonality Deviation Coefficient $\lambda$.}
We increase $\lambda$ beyond the default setting ($\lambda=0.3$) to test whether departing from an orthogonal transformation affects \textit{PairLens}. As shown in Figure~\ref{fig:lamda}, attack performance remains virtually unchanged across models and benchmarks, confirming negligible impact.

See Appendix~\ref{section_app:ablation} for additional ablation studies.

\section{Related Work}

\noindent\textbf{Hidden-State Privacy Preservation in LLMs.}
Defenses for private outsourced LLM inference fall into two paradigms. $\boldsymbol{(i)}$ Cryptographic protocols (e.g., FHE and MPC)~\cite{fhe1, fhe2} and Trusted Execution Environments (TEEs)~\cite{tee1,tee2,tee3} offer strong security guarantees, yet incur prohibitive runtime latency or require specialized hardware. Consequently, $\boldsymbol{(ii)}$ lightweight obfuscation has emerged as a practical alternative spanning three categories: 
(1)~\textit{Noise-injection obfuscation} perturbs hidden states under formal privacy notions-for instance, DP-Forward~\cite{dp-forward} injects matrix-Gaussian noise for $(\epsilon,\delta)$-local differential privacy, while SAP~\cite{sap} and PrivTune~\cite{privtune} apply importance- or direction-aware $d_\chi$-private perturbations-but inevitably degrades generation quality under strict privacy budgets. 
(2)~\textit{Clustering- and fusion-based obfuscation} coarsens or mixes representations to obscure token identities: TextFusion~\cite{textfusion} dynamically fuses token representations, TextObfuscator~\cite{textobfuscator} maps words to clustered prototypes, and ObfusLM~\cite{obfuslm} combines vocabulary shuffling with $(k,\epsilon)$-anonymous embedding clustering and synthesis (with ObfusLM+ extending to intermediate layers); however, these schemes typically require costly model adaptation or sacrifice fine-grained semantic fidelity. 
(3)~\textit{Linear transformation-based obfuscation} maps hidden states into a secret representation space via invertible linear operators that cancel out algebraically during forward propagation, preserving near-lossless utility with negligible latency. Representative designs include STIP~\cite{stip} using secret permutations, ConjFormer~\cite{conjformer} employing orthogonal transformations on equivariant architectures, and TWIST~\cite{twist} and COVERT~\cite{covert} coupling vocabulary permutation with architecture-compatible invertible transformations and calibrated noise. Despite their efficiency and utility, rigorous security evaluations against linear transformation-based defenses remain largely unexplored-a gap we bridge across two practical deployment settings.

\noindent\textbf{Privacy Attacks on LLM Hidden States.}
Prior research~\cite{information_leakage} has demonstrated that LLM hidden states can leak sensitive information. Optimization-based attacks recover inputs by matching observed activations-including PIA~\cite{pia} via constrained embedding discretization, ER and TBS~\cite{depth_gives} across shallow and deep layers, and ActInv~\cite{what_does} at split-point activations-whereas VMA~\cite{hidden_no_more} autoregressively matches hidden states against candidate tokens. Beyond forward hidden states, BiSR~\cite{bisr} jointly exploits split-learning activations and backward gradients, and recent KV-cache attacks~\cite{shadow_cache} further expose leakage from attention representations.
The aforementioned inversion attacks generally assume white- or semi-white-box model access and rely on hidden states aligned with the original representation space. Secret linear transformations disrupt this alignment and introduce dimensional mismatches, rendering direct inversion ineffective. For schemes coupling token-embedding permutation with linear transformations, statistical token-frequency attacks~\cite{frequency_attack_1, frequency_attack_2, frequency_attack_3} exhibit poor effectiveness, recovering only a negligible fraction of tokens under even slight data distribution shifts. Moreover, they rely heavily on massive user interaction, and clients can easily skew the frequency statistics by injecting garbled tokens. Likewise, while vec2vec~\cite{vec2vec} and mini-vec2vec~\cite{mini_vec2vec} explore cross-space representation alignment, they require substantial embedding samples from user interaction and do not directly address fine-grained token-level hidden-state recovery. In contrast, our attack recovers secret transformations from a handful of known pairs without accumulating large volumes of user inference data. Most recently, DeepInvert~\cite{deepinvert} trains a semi-supervised inversion network over obfuscated embeddings, but it relies on substantial unlabeled user interaction, caps at moderate recovery accuracy, and demands costly GPU training by instantiating and fine-tuning the full target LLM backbone alongside multiple shadow models.

\section{Discussion and Limitations}
\textit{PairLens} exposes a fundamental structural vulnerability in linearly obfuscated LLMs: compromising the entire secret representation space requires only a few leaked plaintext--ciphertext token IDs. Driving identical computation flows through the original and obfuscated models on these paired tokens enables an adversary to collect aligned hidden states and recover the underlying linear transformations. Crucially, this attack does not assume arbitrary vocabulary leakage, already achieving strong performance under the minimal base setting. Moreover, while our adaptive defense evaluation conservatively injects noise into every leaked token accessible to the adversary, real-world deployers cannot reliably anticipate all potential leakages. This creates a stark defensive asymmetry: even a single leaked token with insufficient noise can be repeatedly looped across layers in both models, yielding abundant state pairs to reconstruct the secret space.

A primary limitation of PairLens is that the plaintext-ciphertext pairs used to launch the attack must be strictly error-free. Because the attention mechanism mixes token representations across sequence positions, introducing even a single mismatched pair contaminates multiple hidden states, causing them to no longer correspond under the shared linear transformation. Consequently, precision strictly outweighs quantity: it is far preferable to launch PairLens with fewer, high-confidence tokens than with a larger set containing false matches. In practice, this sensitivity can be mitigated via progressive recovery—starting from the reliable base setting to compromise an initial subset of tokens, and then incrementally incorporating additional candidate pairs while monitoring attack performance to filter out erroneous matches.

\section{Conclusion}
We presented \textit{PairLens}, an attack revealing how residual-induced global linear coupling compromises linearly obfuscated LLMs in outsourced inference. By combining representation space recovery (\textit{SpaceDecipher}) with user-interaction-free probing (\textit{EchoProbe}), alongside tailored adaptations for token-free split-inference and MoE routing, \textit{PairLens} generalizes across both cloud-hosted and split deployments. Extensive evaluations across 12 dense and MoE models confirm high-fidelity reconstruction even under aggressive noise perturbations. Ultimately, our results demonstrate that without disrupting global linearity across the residual stream, linear transformation-based obfuscation alone poses severe privacy risks.





\appendix 

\section{Ethical Considerations}
The objective of this research is to reveal the security limitations of linear transformation-based obfuscation as a privacy protection mechanism for LLM inference, rather than to compromise user privacy. All experiments are conducted in controlled environments using publicly available models and datasets, without collecting, accessing, or processing any private data from real users. While our findings may have potential implications for the security of systems relying on linear obfuscation, our research aims to raise awareness of its inherent privacy risks and promote the development of more secure and reliable privacy-preserving inference mechanisms.

\section{Generative AI Usage}
We used generative AI tools (OpenAI's ChatGPT~\cite{gpt} and Google's Gemini~\cite{gemini})
to assist with literature exploration and language polishing.
All technical ideas, method design, theoretical analysis, experimental implementation, result interpretation, and manuscript decisions were carried out and verified by the authors. The authors take full responsibility for the accuracy, originality, and integrity of
this work.
\section{Notations and Abbreviations}
The notations used throughout this paper are summarized in Table~\ref{tab:notation}. All evaluated models from the Qwen2.5 and Llama3 families are instruction-tuned variants. For brevity, we omit the ``-Instruct'' suffix from their model names in space-constrained figures and tables.

\section{Additional Theoretical Results and Proofs}
\label{app:full-rank}

\begin{lemma}[Separation by SwiGLU gates]
\label{lem:rank-gates}
Let $p_1<\cdots<p_d$ and $z_i=e_1+p_i e_2$. A bias-free SwiGLU layer
of width at least $d$, with pre-RMSNorm and residual addition, can map
each $z_i$ to the corresponding basis vector $e_i$.
\end{lemma}

\begin{table}[t]
\centering
\caption{Notation}
\label{tab:notation}
\resizebox{\columnwidth}{!}{%
\begin{tabular}{c|l}
\toprule
\textbf{Notation} & \textbf{Description} \\
\midrule\midrule
$W_{(\cdot)}, \widetilde{W}_{(\cdot)}$
& original and obfuscated weight matrices \\

$\widehat{P}, \widehat{Q}_{(\cdot)}$
& residual-side key matrix and corresponding inverse key matrix \\

$E, \sigma$
& additive Gaussian noise matrix and noise scaling coefficient \\

$\widehat{R}_{qk}, \widehat{H}_{qk}$
& RoPE-compatible rotation and scaling matrix \\

$\widehat{U}_{vo}, \widehat{Z}_{\mathrm{block}}$
& value-output coupling transformation and block permutation matrix \\

$\widehat{\Pi}_{\mathrm{inter}}, \widehat{\Pi}_{\mathrm{intra}}$
& inter-group and intra-group head permutation matrices \\

$\widehat{H}_{\mathrm{ffn}}, \widehat{Z}_{\mathrm{ffn}}$
& FFN scaling and permutation matrices \\

$d, h$
& hidden dimension of the original LLM and expansion parameter \\

$d_a$
& attention head dimension of the original LLM\\

$D_g$
& diagonal matrix of learned RMSNorm channel-wise weights \\

$\lambda$
& key-matrix parameter \\

$\beta, \gamma$
& block permutation maximum window size and sampling parameters \\

$r_{(\cdot)}(\cdot)$ & root-mean-square (RMS) function over a given dimension \\
$\kappa$ & calibrated RMSNorm correction factor \\
$\mathcal{K}$ & known plaintext-ciphertext pair set \\
\bottomrule
\end{tabular}%
}
\end{table}

\begin{proof}
Write $z_i=e_1+p_i e_2$ and $\operatorname{RMSNorm}(z_i)=r_i z_i$
with $r_i>0$ and unit gains. Pick $\tau_1<p_1$ and
$p_{j-1}<\tau_j<p_j$ for $2\leq j\leq d$. In channel $j$, let the
up projection read the first coordinate and let the gate projection
read the linear form $k(e_2-\tau_j e_1)^\top$, with $k>0$.
The matrix of channel activations before the down projection has entries
\[
 F_{ij}(k)=r_i\,\operatorname{SiLU}\!\left(k r_i(p_i-\tau_j)\right).
\]
Since $\operatorname{SiLU}(kx)/k\to\max(x,0)$ as $k\to\infty$,
$F(k)/k$ tends to the lower triangular matrix with entries
$r_i^2\max(p_i-\tau_j,0)$. Every diagonal entry is positive.
Continuity of the determinant gives an invertible $F(k)$ for some
finite $k$. Stack the $z_i^\top$ as the rows of $Z$. In row-vector
notation choose the down projection on these $d$ channels to be
$F(k)^{-1}(I_d-Z)$ and set the remaining output weights to zero.
The residual addition gives $Z+F(k)F(k)^{-1}(I_d-Z)=I_d$.
\end{proof}

\begin{corollary}[Genericity within each GQA architecture]
\label{cor:two-token-rank}
Fix an architecture satisfying Theorem~\ref{thm:two-token-rank} and
the strings from its proof. The parameters giving full column rank
form an open dense set of full Lebesgue measure in the space of free
model parameters. Under any joint parameter distribution with a
density, exact full rank therefore holds with probability one.
\end{corollary}

\begin{proof}
Keep the ordered strings and corresponding first-block final-position
row indices of the theorem fixed, and let $D(\theta)$ be the
determinant of their $d\times d$ matrix as a function of the free
real parameters $\theta$, including the token embeddings. For these
fixed inputs the first block is real analytic in $\theta$: it uses
linear maps, fixed positional rotations (if present), products, SiLU,
softmax on the allowed positions, and RMSNorm with a strictly positive
denominator. Hence $D$ is real analytic, and the constructed
parameters give $D=1$. Since $D$ is not identically zero, its zero set
has Lebesgue measure zero~\cite{zero-set}. Rank deficiency of
$X$ requires $D=0$. Full rank is open because a nonzero minor stays
nonzero under sufficiently small perturbations, and it is dense
because a measure-zero set contains no open ball.
\end{proof}

\begin{algorithm}[t]
\caption{Template-Constrained Probing Prompt Construction}
\label{alg:prompt-construction}
\begin{algorithmic}[1]
\REQUIRE Known pairs $\mathcal{K}=\{(v_i,\tilde{v}_i)\}_{i=1}^{m}$, template $\mathsf{Wrap}(\cdot,\cdot)$, control tokens $\mathcal{V}_{\text{ctrl}}$, families $\mathcal{F}=\{f_0,\dots,f_6\}$, target count $N$.
\ENSURE Duplicate-free paired probing prompt lists $(\mathcal{P}, \widetilde{\mathcal{P}})$ of size $N$.
\STATE $\mathcal{V}_{\text{body}} \leftarrow \mathcal{V}_{\mathcal{K}} \setminus \mathcal{V}_{\text{ctrl}}$; initialize $\mathcal{P}$ with $N_0=6$ distinct curated prompts via $\mathsf{Wrap}$
\FOR{$k = 0$ \textbf{to} $N - N_0 - 1$}
    \STATE $f \leftarrow \mathcal{F}[k \bmod 7]$; $d \leftarrow k \bmod 4$; $a \leftarrow 0$
    \REPEAT
        \STATE Sample lengths and synthesize $(s_{\text{sys}}, s_{\text{usr}})$ over $\mathcal{V}_{\text{body}}$ via $(f, d)$ with seed $(k, a)$
        \STATE $p \leftarrow \mathsf{Wrap}(s_{\text{sys}}, s_{\text{usr}})$; $a \leftarrow a + 1$
    \UNTIL{$p \notin \mathcal{P}$}
    \STATE Append $p$ to $\mathcal{P}$
\ENDFOR
\STATE Map each $p \in \mathcal{P}$ token-wise via $\mathcal{K}$ to obtain $\widetilde{\mathcal{P}}$
\RETURN $(\mathcal{P}, \widetilde{\mathcal{P}})$
\end{algorithmic}
\end{algorithm}

\begin{algorithm}[t]
\caption{Deterministic Matched Sequence Generation}
\label{alg:seq_gen}
\begin{algorithmic}[1]
\REQUIRE Known vocabulary $\mathcal{V}_{\mathcal{K}} = (u_0, \ldots, u_{m-1})$, token mapping $\pi_{\mathcal{K}}$, sequence count $N$, family count $F=6$, length grid $\mathcal{L} \subset (\ell_{\mathrm{pre}}, L_{\max}]$ with weights $w$, seed $\eta$.
\ENSURE Matched sequence pairs $\{(s^{(i)}, \tilde{s}^{(i)})\}_{i=1}^{N}$.
\STATE $\ell_{\mathrm{pre}} \gets \lceil \log_m N \rceil$; choose $a, b \in \mathbb{Z}_{>0}$ with $\gcd(a, m) = 1$
\STATE $\mathcal{C}_m \gets \{c \in \{1, \ldots, m-1\} : \gcd(c, m) = 1\}$
\FOR{$i = 1$ \TO $N$}
    \STATE $f \gets (i - 1) \bmod F$
    \STATE $T_i \gets \textsc{SampleLength}(\mathcal{L}, w; \textsc{Mix}(i, \eta))$
    \STATE $z_i \gets (a \cdot i + b) \bmod m^{\ell_{\mathrm{pre}}}$
    \STATE $(d_1, \ldots, d_{\ell_{\mathrm{pre}}}) \gets \textsc{BaseDigits}(z_i, m, \ell_{\mathrm{pre}})$
    \STATE $p^{(i)} \gets (u_{d_1}, \ldots, u_{d_{\ell_{\mathrm{pre}}}})$ \COMMENT{Unique $\ell_{\mathrm{pre}}$-token prefix}
    \STATE $b^{(i)} \gets \textsc{GenerateBody}_{f}(T_i - \ell_{\mathrm{pre}}, \mathcal{V}_{\mathcal{K}}, \mathcal{C}_m; \textsc{Mix}(i, \eta))$
    \STATE $s^{(i)} \gets p^{(i)} \mathbin{\Vert} b^{(i)}$
    \STATE $\tilde{s}^{(i)} \gets \pi_{\mathcal{K}}(s^{(i)})$ \COMMENT{Apply $\pi_{\mathcal{K}}$ element-wise}
\ENDFOR
\RETURN $\{(s^{(i)}, \tilde{s}^{(i)})\}_{i=1}^{N}$
\end{algorithmic}
\end{algorithm}

\section{Algorithms}

\subsection{Template-Constrained Probing Prompt Construction}
\label{app:prompt_construction}

Algorithm~\ref{alg:prompt-construction} constructs probing prompts for \textit{EchoProbe} from the restricted vocabulary $\mathcal{V}_{\mathcal{K}}$, following the target chat template to produce varied next-token distributions without requiring semantic coherence. Let $\mathcal{V}_{\text{ctrl}} \subset \mathcal{V}_{\mathcal{K}}$ denote the boundary and reasoning control tokens (e.g., \texttt{<|im\_start|>}, \texttt{<|im\_end|>}, \texttt{<think>}, and \texttt{</think>}), and let $\mathcal{V}_{\text{body}} = \mathcal{V}_{\mathcal{K}} \setminus \mathcal{V}_{\text{ctrl}}$ be the tokens permitted in message bodies. Given system and user token sequences $(s_{\text{sys}}, s_{\text{usr}})$, the template wrapper $\mathsf{Wrap}(s_{\text{sys}}, s_{\text{usr}})$ formats both messages with their role headers and delimiters and appends the model- and mode-specific assistant generation suffix (e.g., \texttt{\textbackslash n} after the assistant role token in standard chat templates).

We initialize $\mathcal{P}$ with $N_0 = 6$ fixed short prompts built from empty bodies and preset phrases over $\mathcal{V}_{\text{body}}$. To generate the remaining prompts up to $N=512$, we cycle through four $(\text{system}, \text{user})$ placement modes: filling only the system body, only the user body, both bodies, or pairing a preset system phrase with a generated user body. Message bodies are synthesized by rotating across seven generation families $\mathcal{F}=\{f_0,\dots,f_6\}$: phrase concatenation, coprime-step modular affine traversal, uniform independent sampling, periodic motifs with alternating block reversal, constant backgrounds with sparse substitutions, variable-length repeated runs, and shuffled token blocks. For $f_1$--$f_6$, body lengths are sampled from $\{0, 2, \dots, 96\}$ with weights biased toward shorter sequences. Any duplicate token-ID sequence is discarded and regenerated using deterministic seeds $(k, a)$ so that all $N$ plaintext prompts are distinct, after which each sequence is mapped token-wise via $\mathcal{K}$ to form $\widetilde{\mathcal{P}}$.

\subsection{Deterministic Sequence Generation for \textit{SpaceDecipher}}
\label{app:seq_gen}

Algorithm~\ref{alg:seq_gen} summarizes the model-agnostic sequence generation procedure used by \textit{SpaceDecipher}. Adaptation across LLM families requires only the ordered known plaintext token list $\mathcal{V}_{\mathcal{K}} = (u_0, \ldots, u_{m-1})$ of size $m = |\mathcal{V}_{\mathcal{K}}|$.

For each sequence $i \in \{1, \ldots, N\}$, we draw a target length $T_i$ from a multi-scale grid $\mathcal{L}$ weighted toward shorter lengths via a deterministic index-seeded mixer (\textsc{SplitMix64}) to balance positional coverage and forward-pass cost. To guarantee pairwise uniqueness across all $N$ sequences, we prepend an $\ell_{\mathrm{pre}}$-token prefix ($\ell_{\mathrm{pre}} = \lceil \log_m N \rceil$, e.g., $\ell_{\mathrm{pre}} = 4$ for $N=65{,}536$ in the Probe-Augmented Setting) formed by encoding an injective affine map $z_i = (a i + b) \bmod m^{\ell_{\mathrm{pre}}}$ ($\gcd(a, m) = 1$) in base $m$. The remaining $T_i - \ell_{\mathrm{pre}}$ body tokens cycle evenly through $F = 6$ structural families parameterized by $m$ and its coprime step set $\mathcal{C}_m = \{c \in [1, m-1] : \gcd(c, m) = 1\}$:
(0)~\emph{balanced affine walks} using steps in $\mathcal{C}_m$ with slow drift for uniform marginal frequency;
(1)~\emph{high-entropy hashed walks} for diverse local token contexts;
(2)~\emph{periodic motifs} with phase-shifted repetitions to stimulate repeated-key attention;
(3)~\emph{sparse positional probes} placed at geometric offsets to excite relative-position (RoPE) dependencies;
(4)~\emph{transition/run-length patterns} alternating across small token subsets; and
(5)~\emph{full-vocabulary cyclic sweeps} that traverse all $m$ tokens per window under shifted orders.

\subsection{Direction-Stratified Sampling with Differential OLS}
\label{app:moe_sampling}
In large-scale MoE models with wide hidden dimensions and deep layers, naively sampled hidden states tend to cluster along dominant directions while accumulating noise across depth, resulting in ill-conditioned OLS matrices. Algorithm~\ref{alg:moe_sampling} mitigates this by restricting collection to embedding anchors ($l=0$) and candidate layers within the first 28 layers. On the clean model, we discard states outside the norm range $[a, c_l]$, project the rest onto a random orthonormal basis $A \in \mathbb{R}^{D \times K}$, and group normalized projections into $K$ buckets by their largest coordinate. Samples maximizing $u M^{-1} u^\top$ are iteratively drawn from the least-populated buckets to spread directional coverage, then subsampled with probability $\min(1, \tau^2 / \|x_l - x_0\|_2^2)$ to bound cross-layer drift. Finally, we query the obfuscated model at the surviving coordinates and fit OLS on cross-layer differences, removing shared residual baselines while preserving the linear mapping.

\begin{algorithm}[t]
\caption{Direction-Stratified Sampling with Differential OLS}
\label{alg:moe_sampling}
\begin{algorithmic}[1]
\REQUIRE Models $\mathcal{M}, \widetilde{\mathcal{M}}$, sequences $\mathcal{S}$, layers $\mathcal{L} \subseteq \{1,\dots,28\}$, quotas $\{Q_l\}$, subspace size $K$, bounds $(a, \{c_l\}, \tau)$.
\ENSURE Estimated matrix $\widehat{W} \in \mathbb{R}^{D' \times D}$.
\STATE $\mathcal{R} \leftarrow \text{embedding anchors } (l=0)$; $C \leftarrow \mathbf{0}_K$; $M \leftarrow I_K$
\STATE Sample random orthonormal matrix $A \in \mathbb{R}^{D \times K}$ ($A^\top A = I_K$)
\WHILE{$\exists\, l \in \mathcal{L}$ with $Q_l > 0$}
    \STATE Run $\mathcal{M}$ on next batch from $\mathcal{S}$ up to layer $28$
    \FOR{each $l \in \mathcal{L}$ with $Q_l > 0$}
        \STATE Keep $\mathcal{C}_l = \{x_l : a \le \|x_l\|_2 \le c_l\}$; set $u \leftarrow x_l A / \|x_l A\|_2$
        \STATE Set bucket $b(u) \leftarrow \arg\max_j |u_j|$ and score $q(u) \leftarrow u M^{-1} u^\top$
        \STATE Greedily pick $S_l$ with max $q(u)$ from $\arg\min_b C_b$, updating $C_b$
        \STATE $M \leftarrow M + U_{S_l}^\top U_{S_l}$; $Q_l \leftarrow Q_l - |S_l|$; $\mathcal{R} \leftarrow \mathcal{R} \cup S_l$
    \ENDFOR
\ENDWHILE
\STATE Subsample $l \ge 1$ in $\mathcal{R}$ with prob.\ $\min(1, \tau^2 / \|x_l - x_0\|_2^2)$ to form $\mathcal{T}$
\STATE Replay $\widetilde{\mathcal{M}}$ at $\mathcal{T}$ to collect $y_l$; build $X, Y$ from $(x_0, y_0)$ if $l=0$, $(x_1 - x_0, y_1 - y_0)$ if $l=1$, and $(x_l - x_1, y_l - y_1)$ if $l > 1$
\RETURN $\widehat{W} \leftarrow \arg\min_{W} \|Y W - X\|_F^2$
\end{algorithmic}
\end{algorithm}

\section{Model Obfuscation Procedure}
This section details the parameter-level obfuscation procedure with architectural extensions for Q/K normalization (Qwen3 and GLM-4.7) and Multi-head Latent Attention (DeepSeek-V3.1).

\subsection{Embedding Layer and MoE Router}
The transformed token embedding and MoE router weights are constructed as
\begin{equation*}
\begin{aligned}
    &\widetilde{W}_{\mathrm{embed}}
    = \Pi_{\pi}(W_{\mathrm{embed}} + \sigma_e E_{\mathrm{embed}})\widehat{P},\\
    &\widetilde{W}_{\mathrm{router}}
    = \widehat{Q}_{\mathrm{router}}(W_{\mathrm{router}} + E_{\mathrm{router}})\widehat{Z}_{\mathrm{router}},
\end{aligned}
\end{equation*}
where $\Pi_{\pi}$ permutes the vocabulary rows according to a secret token permutation $\pi$, $\sigma_e$ scales the additive embedding perturbation $E_{\mathrm{embed}}$, and $\widehat{P}$ maps embeddings into the obfuscated residual space. For MoE layers, $\widehat{Q}_{\mathrm{router}}$ decodes the incoming hidden states, while the permutation matrix $\widehat{Z}_{\mathrm{router}}$ reorders routing logits to align with the permuted expert FFNs.

\subsection{Normalization}

For RMSNorm, the normalization operation remains at its original position with its learnable weight vector replaced by an all-ones vector, while the original channel-wise weights are absorbed into the subsequent linear projections. Specifically, let $g \in \mathbb{R}^{d}$ denote the learned RMSNorm weight vector and let $D_g = \operatorname{diag}(g) \in \mathbb{R}^{d \times d}$. For an input activation $x \in \mathbb{R}^{d}$, RMSNorm can be expressed as
\begin{equation*}
    \operatorname{RMSNorm}(x)
    = \frac{x}{r_d(x)} D_g,
    \
    r_d(x) =
    \sqrt{\frac{\|x\|_2^2}{d}+\epsilon_d},
\end{equation*}
where $r_d(x)$ denotes the root mean square of the $d$-dimensional input with a numerical stabilizer $\epsilon_d$.

For the pre-attention RMSNorm, $D_g$ is merged into the full query, key, and value projection matrices by placing it immediately to the right of the corresponding residual-side key matrix. The resulting input-side transformations are given by
\begin{equation*}
\begin{aligned}
    \widetilde{W}_q
    &= \widehat{Q}_q D_g (W_q + E_q), \\
    \widetilde{W}_k
    &= \widehat{Q}_k D_g (W_k + E_k), \\
    \widetilde{W}_v
    &= \widehat{Q}_v D_g (W_v + E_v),
\end{aligned}
\end{equation*}
where the subsequent head-specific transformations (right-multiplied) are omitted for clarity. The same procedure applies to the pre-FFN RMSNorm and its subsequent input projections.

Since the residual transformation expands the hidden dimension from $d$ to $d'=d+2h$, the retained all-ones RMSNorm operates on the transformed activation $x\widehat{P} \in \mathbb{R}^{d'}$. The exact normalization correction is therefore given by
\begin{equation*}
    \kappa(x)
    = \frac{r_{d'}(x\widehat{P})}{r_d(x)}
    = \frac{
    \sqrt{\|x\widehat{P}\|_2^2/d' + \epsilon_{d'}}
    }{
    \sqrt{\|x\|_2^2/d + \epsilon_d}
    }.
\end{equation*}
Ignoring the numerical stabilizers, this expression simplifies to
\begin{equation*}
    \kappa(x)
    = \sqrt{\frac{d}{d'}}
    \frac{\|x\widehat{P}\|_2}{\|x\|_2}.
\end{equation*}

In practice, the activation-dependent correction $\kappa(x)$ is approximated by a global scalar $\kappa$ through Monte Carlo sampling. Specifically, we independently sample $N$ random vectors $x_i \sim \mathcal{N}(0,I_d)$ and estimate
\begin{equation*}
    \kappa = \frac{1}{N}\sum_{i=1}^{N}
    \frac{r_{d'}(x_i\widehat{P})}{r_d(x_i)},
\end{equation*}
where $N=65{,}536$ in our experiments. The calibrated correction factor $\kappa$ is then multiplied into the weight vector of the retained all-ones RMSNorm, yielding
\begin{equation*}
    \widetilde{g} = \kappa\mathbf{1}_{d'},
    \
    \widetilde{\operatorname{RMSNorm}}(x\widehat{P})
    = \kappa \frac{x\widehat{P}}
    {r_{d'}(x\widehat{P})}.
\end{equation*}
The same correction factor is shared across all residual-stream RMSNorm layers operating in the expanded hidden space. This preserves the original learned channel-wise scaling while approximately compensating for the change in the RMS normalization factor induced by the residual transformation.

\subsection{Attention Block Permutation}
Given a rotary dimension $d_r$, RoPE partitions each attention head's rotary subspace into $m=d_r/2$ two-dimensional blocks. The angular frequency of the $i$-th block is defined as
\begin{equation*}
    \omega_i = \theta^{-2i/d_r}, \ i=0,\ldots,m-1,
\end{equation*}
where $\theta$ denotes the RoPE base. Starting from block $i=0$, we determine the maximum admissible window size as $b_i=\min(\beta,m-i)$, where $\beta$ denotes the maximum permutation window size. The actual window size $w\in\{1,\ldots,b_i\}$ is sampled according to
\begin{equation*}
    \Pr(w=k \mid i) =
    \frac{\exp\left[\gamma(\omega_{i+k-1}-\omega_i)\right]}
    {\displaystyle\sum_{j=1}^{b_i}
    \exp\left[\gamma(\omega_{i+j-1}-\omega_i)\right]},
\end{equation*}
where $\gamma$ is a frequency sensitivity coefficient. The $w$ consecutive blocks are then uniformly permuted while preserving the internal structure of each two-dimensional block. The same permutation is applied to the corresponding query and key representations. We subsequently update $i \leftarrow i+w$ and repeat this procedure until all blocks have been processed. This sampling strategy favors smaller permutation windows in high-frequency regions and larger windows in low-frequency regions.

The resulting block permutation matrix
$\widehat{Z}_{\mathrm{block}}$ is applied after the
RoPE-compatible rotation and scaling matrices
$\widehat{R}_{qk}$ and $\widehat{H}_{qk}$.
For each query head $i$ and its paired key head $\eta(i)$,
the transformed projection weights are constructed as
\begin{equation*}
\begin{aligned}
&\widetilde{W}_{q}^{(i)}
= \widehat{Q}_{q} D_g
\left(W_{q}^{(i)} + E_{q}^{(i)}\right)
\widehat{R}_{qk}
\widehat{H}_{qk}
\widehat{Z}_{\mathrm{block}}, \\
&\widetilde{W}_{k}^{(\eta(i))}
= \widehat{Q}_{k} D_g
\left(W_{k}^{(\eta(i))} + E_{k}^{(\eta(i))}\right)
\widehat{R}_{qk}
\widehat{H}_{qk}^{-1}
\widehat{Z}_{\mathrm{block}}.
\end{aligned}
\end{equation*}
All query heads sharing the same key head use an identical
block permutation matrix. Since
$\widehat{Z}_{\mathrm{block}}
\widehat{Z}_{\mathrm{block}}^{\top}=I$,
the permutation preserves query-key inner products before
RoPE. Restricting permutations to blocks with similar rotary
frequencies mitigates the resulting approximation error
after RoPE.

\subsection{Expanded Key Matrix Generation}

The residual representation space is expanded from dimension $d$ to $d' = d + 2h$ for an even expansion parameter $h$. A perturbed orthogonal base matrix $B$ and two low-rank expansion blocks $E_{\mathrm{lr}}, F$ (each of rank at most $h/2$) are initialized as
\begin{equation*}
    B = U + \lambda V, \ E_{\mathrm{lr}} = E_1 E_2, \ F = F_1 F_2,
\end{equation*}
where $U$ is uniformly sampled from the orthogonal group $O(d)$, $\lambda \ge 0$ controls the perturbation magnitude, and the entries of $V \in \mathbb{R}^{d \times d}$, $E_1 \in \mathbb{R}^{d \times h/2}$, $E_2 \in \mathbb{R}^{h/2 \times h}$, $F_1 \in \mathbb{R}^{h \times h/2}$, and $F_2 \in \mathbb{R}^{h/2 \times d}$ are drawn independently from $\mathcal{N}(0, 1/d)$. Qualitatively, a larger $\lambda$ drives $B$ further away from orthogonality.

Let $N_F$ and $N_E$ denote matrices whose columns form bases for $\ker(F^\top)$ and $\ker(E_{\mathrm{lr}})$, respectively. Sampling random coordinate matrices $A_C$ and $A_D$ of compatible dimensions defines $C = A_C N_F^\top \in \mathbb{R}^{d \times h}$ and $D = N_E A_D \in \mathbb{R}^{h \times d}$, satisfying $CF = 0$ and $E_{\mathrm{lr}} D = 0$ by construction. With a uniformly sampled orthogonal matrix $R \in O(d')$ mixing the expanded coordinates, the encoding matrix and its compatible right inverse are assembled as
\begin{equation*}
    \widehat{P} = \begin{bmatrix} B \ C \ E_{\mathrm{lr}} \end{bmatrix} R,
    \
    \widehat{Q} = R^\top
    \begin{bmatrix}
        B^{-1} \\ F \\ D
    \end{bmatrix},
\end{equation*}
yielding $\widehat{P}\widehat{Q} = B B^{-1} + CF + E_{\mathrm{lr}} D = I_d$. Fixing $(B, E_{\mathrm{lr}}, F, R)$ while resampling $C$ and $D$ produces families of cross-compatible keys satisfying $\widehat{P}_i \widehat{Q}_j = I_d$ for any generated pair $(\widehat{P}_i, \widehat{Q}_j)$.

\subsection{Attention}

For each query head $i$ and its associated key/value head $j=\eta(i)$, the query and key projections apply the RoPE-compatible rotation and scaling matrices $\widehat{R}_{qk,j}$ and $\widehat{H}_{qk,j}$ followed by the block permutation matrix $\widehat{Z}_{\mathrm{block},j}$, while the value and output projections are coupled through an invertible matrix $\widehat{U}_{vo,j}$ and its inverse. The transformed projection weights are constructed as
\begin{equation*}
\begin{aligned}
    &\widetilde{W}_q^{(i)}
    = \widehat{Q}_q D_g
    (W_q^{(i)}+E_q^{(i)})
    \widehat{R}_{qk,j}\widehat{H}_{qk,j}
    \widehat{Z}_{\mathrm{block},j},\\
    &\widetilde{W}_k^{(j)}
    = \widehat{Q}_k D_g
    (W_k^{(j)}+E_k^{(j)})
    \widehat{R}_{qk,j}\widehat{H}_{qk,j}^{-1}
    \widehat{Z}_{\mathrm{block},j},\\
    &\widetilde{W}_v^{(j)}
    = \widehat{Q}_v D_g
    (W_v^{(j)}+E_v^{(j)})\widehat{U}_{vo,j},\\
    &\widetilde{W}_o^{(i)}
    = \widehat{U}_{vo,j}^{-1}
    (W_o^{(i)}+E_o^{(i)})\widehat{P}.
\end{aligned}
\end{equation*}
For grouped-query attention (GQA), local transformations are shared within each key/value group. Head permutation reorders the key/value groups with their associated query and output heads, followed by a within-group permutation of query and output heads.

\begin{figure*}[t]
  \centering
 \includegraphics[width=1.0\textwidth]{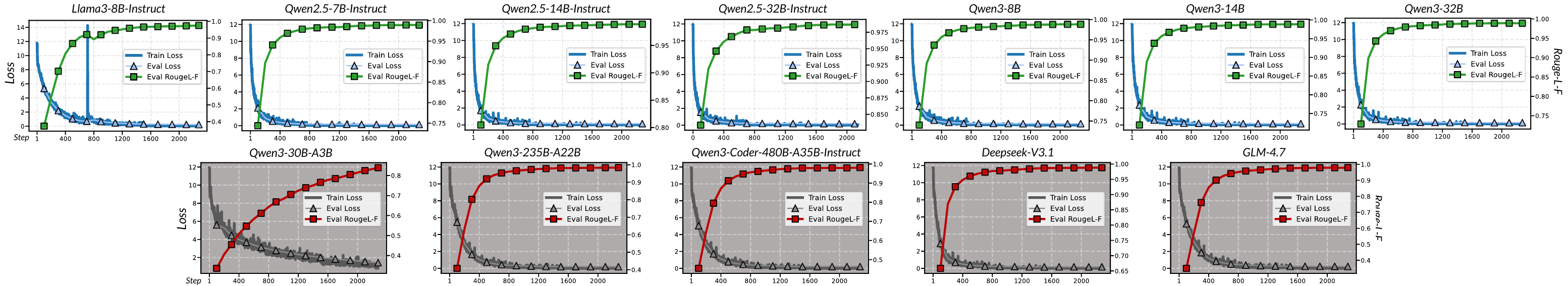}
  \caption{Training dynamics of the learning-based inverter across the evaluated LLMs.}
  \label{fig:sip}
\end{figure*}

\subsection{Feed-Forward Networks}
Let $\widehat{Z}_{\mathrm{ffn}}$ denote a permutation
matrix and $\widehat{H}_{\mathrm{ffn}}$ a positive
diagonal scaling matrix acting on the FFN intermediate
space. The transformed projection weights are
constructed as
\begin{equation*}
\begin{aligned}
    &\widetilde{W}_{\mathrm{gate}}
    = \widehat{Q}_{\mathrm{gate}} D_g
    (W_{\mathrm{gate}}+E_{\mathrm{gate}})
    \widehat{Z}_{\mathrm{ffn}},\\
    &\widetilde{W}_{\mathrm{up}}
    = \widehat{Q}_{\mathrm{up}} D_g
    (W_{\mathrm{up}}+E_{\mathrm{up}})
    \widehat{H}_{\mathrm{ffn}}
    \widehat{Z}_{\mathrm{ffn}},\\
    &\widetilde{W}_{\mathrm{down}}
    = \widehat{Z}_{\mathrm{ffn}}^{-1}
    \widehat{H}_{\mathrm{ffn}}^{-1}
    (W_{\mathrm{down}}+E_{\mathrm{down}})
    \widehat{P}.
\end{aligned}
\end{equation*}
The gate and up projections share a permutation to align their element-wise product. Diagonal scaling is applied only to the up projection to avoid interfering with the nonlinear gate activation. Both intermediate transformations are canceled by the down projection. For MoE architectures, the same transformations are applied to individual expert FFNs.

\subsection{Attention with Q/K Normalization}
Among the evaluated architectures, Qwen3 and GLM-4.7 incorporate Q/K normalization, departing slightly from standard GQA attention by applying an additional RMSNorm to each query and key head prior to RoPE, which requires a corresponding adaptation during obfuscation. Let $d_a$ denote the attention head dimension, and let $D_q = \operatorname{diag}(g_q)$ and $D_k = \operatorname{diag}(g_k)$ denote the learned channel-wise normalization weights. For head-level query and key representations $q,k\in\mathbb{R}^{d_a}$, the normalized outputs are given by
\begin{equation*}
    \bar{q} = \frac{q}{r_{d_a}(q)} D_q, \
    \bar{k} = \frac{k}{r_{d_a}(k)} D_k.
\end{equation*}

To preserve the RMS normalization factors, head-specific orthogonal matrices $\widehat{U}_{q,i},\widehat{U}_{k,j}\in O(d_a)$ are applied before Q/K normalization for each query head $i$ and its associated key head $j=\eta(i)$. The transformed query and key projection weights are constructed as
\begin{equation*}
\begin{aligned}
    &\widetilde{W}_q^{(i)}
    = \widehat{Q}_q D_g
    (W_q^{(i)}+E_q^{(i)})\widehat{U}_{q,i}^\top,\\
    &\widetilde{W}_k^{(j)}
    = \widehat{Q}_k D_g
    (W_k^{(j)}+E_k^{(j)})\widehat{U}_{k,j}^\top.
\end{aligned}
\end{equation*}

The paired RoPE-compatible transformations and block permutation are then absorbed into head-specific Q/K normalization matrices as
\begin{equation*}
\begin{aligned}
    &\widetilde{D}_q^{(i)} = \widehat{U}_{q,i} D_q \widehat{R}_{qk,j}\widehat{H}_{qk,j}\widehat{Z}_{\mathrm{block},j},\\
    &\widetilde{D}_k^{(j)} = \widehat{U}_{k,j} D_k \widehat{R}_{qk,j}\widehat{H}_{qk,j}^{-1}\widehat{Z}_{\mathrm{block},j}.
\end{aligned}
\end{equation*}

Since orthogonal transformations preserve the Euclidean norm, $r_{d_a}(q\widehat{U}_{q,i}^\top)=r_{d_a}(q)$ and $r_{d_a}(k\widehat{U}_{k,j}^\top)=r_{d_a}(k)$. Under zero additive noise and exact pre-attention RMSNorm compensation, the normalized representations satisfy $\widetilde{\bar{q}}=\bar{q}\widehat{R}_{qk,j}\widehat{H}_{qk,j}\widehat{Z}_{\mathrm{block},j}$ and $\widetilde{\bar{k}}=\bar{k}\widehat{R}_{qk,j}\widehat{H}_{qk,j}^{-1}\widehat{Z}_{\mathrm{block},j}$. Consequently, the obfuscated Q/K normalization weights become head-specific and are applied through matrix multiplication rather than element-wise scaling.

\subsection{Multi-head Latent Attention}
DeepSeek-V3.1 adopts Multi-head Latent Attention, which compresses hidden states of dimension $d$ ($7168$) into low-rank latent vectors before head-level up-projection and applies decoupled RoPE exclusively to a rotary sub-vector.

On the query path, the input activation is first projected into a $d_{cq}$-dimensional latent space ($d_{cq}=1536$), normalized via an internal RMSNorm with learned channel-wise weights $D_{cq}=\operatorname{diag}(g_{cq})$, and subsequently up-projected to $n_h$ query heads ($n_h=128$). Each head of dimension $d_c + d_r$ ($192$) splits into a $d_c$-dimensional non-rotary content subspace ($128$) and a $d_r$-dimensional rotary subspace ($64$), partitioning the per-head up-projection into $[W_{qc}^{(i)}, W_{qr}^{(i)}]$. Let $\widehat{U}_{q,1} \in O(d_{cq})$ denote an orthogonal matrix and $\widehat{U}_{q,2} \in \mathbb{R}^{d_{cq} \times d_{cq}}$ an invertible matrix. Retaining an all-ones weight vector $\mathbf{1}_{d_{cq}}$ for the internal latent RMSNorm, the transformed query-path weights and absorbed normalization matrix for each head $i$ are constructed as
\begin{equation*}
\begin{aligned}
    &\widetilde{W}_{dq}
    = \widehat{Q}_{dq} D_g (W_{dq} + E_{dq}) \widehat{U}_{q,1}^\top,\\
    &\widetilde{D}_{cq}
    = \widehat{U}_{q,1} D_{cq} \widehat{U}_{q,2},\\
    &\widetilde{W}_{qc}^{(i)}
    = \widehat{U}_{q,2}^{-1} (W_{qc}^{(i)} + E_{qc}^{(i)}) \widehat{H}_{c,i},\\
    &\widetilde{W}_{qr}^{(i)}
    = \widehat{U}_{q,2}^{-1} (W_{qr}^{(i)} + E_{qr}^{(i)}) \widehat{R}_{r}\widehat{H}_{r},
\end{aligned}
\end{equation*}
where $\widehat{H}_{c,i} \in \mathbb{R}^{d_c \times d_c}$ is a head-specific diagonal scaling matrix on the non-rotary subspace, and $\widehat{R}_{r}, \widehat{H}_{r} \in \mathbb{R}^{d_r \times d_r}$ denote the shared RoPE-compatible rotation and diagonal scaling matrices on the rotary subspace. Because $\widehat{U}_{q,1}$ preserves the Euclidean norm without dimension expansion, the all-ones latent RMSNorm requires no scalar calibration factor $\kappa$, while $\widetilde{D}_{cq}$ is applied via dense matrix multiplication between normalization and up-projection.

\begin{figure*}[t]
  \centering
 \includegraphics[width=1.0\textwidth]{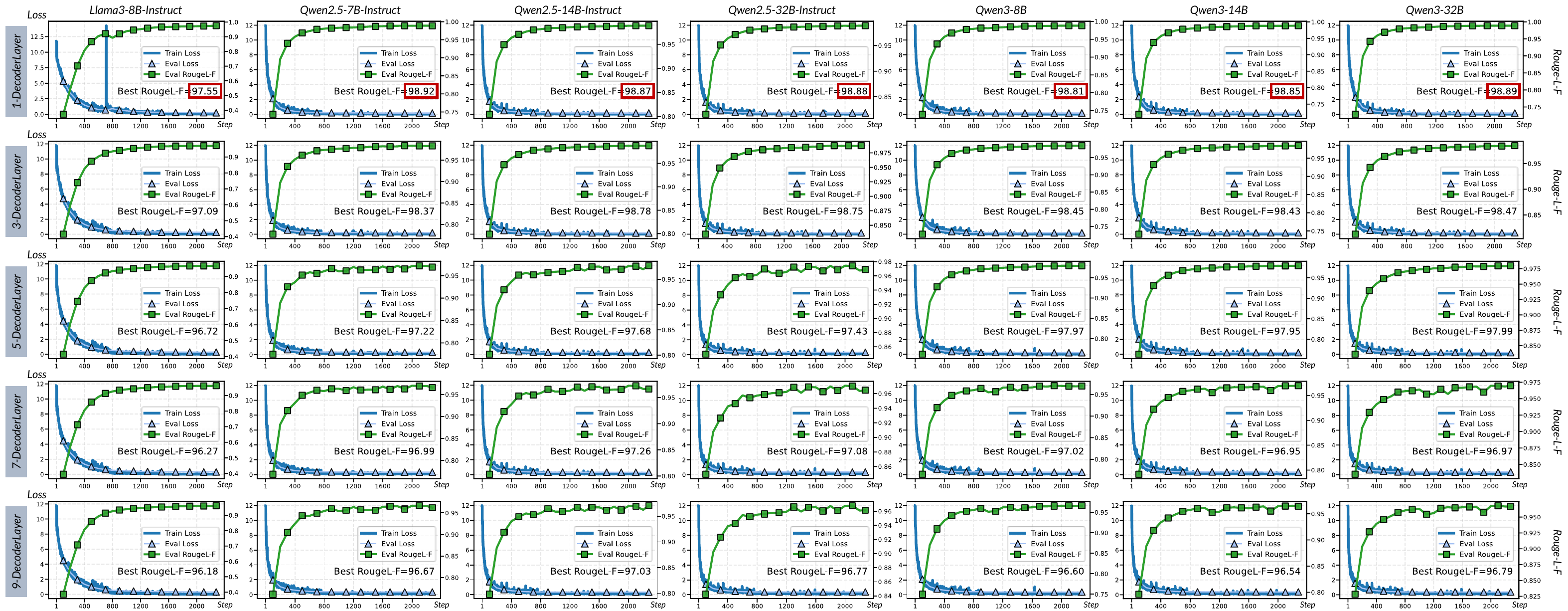}
  \caption{Training dynamics of the learning-based inverter across different target depths (after $1$, $3$, $5$, $7$, and $9$ decoder layers) on evaluated LLMs. Red boxes highlight the highest Best \text{RougeL-F} for each model.}
  \label{fig:multi_sip}
\end{figure*}

\begin{figure*}[t]
  \centering
 \includegraphics[width=0.96\textwidth]{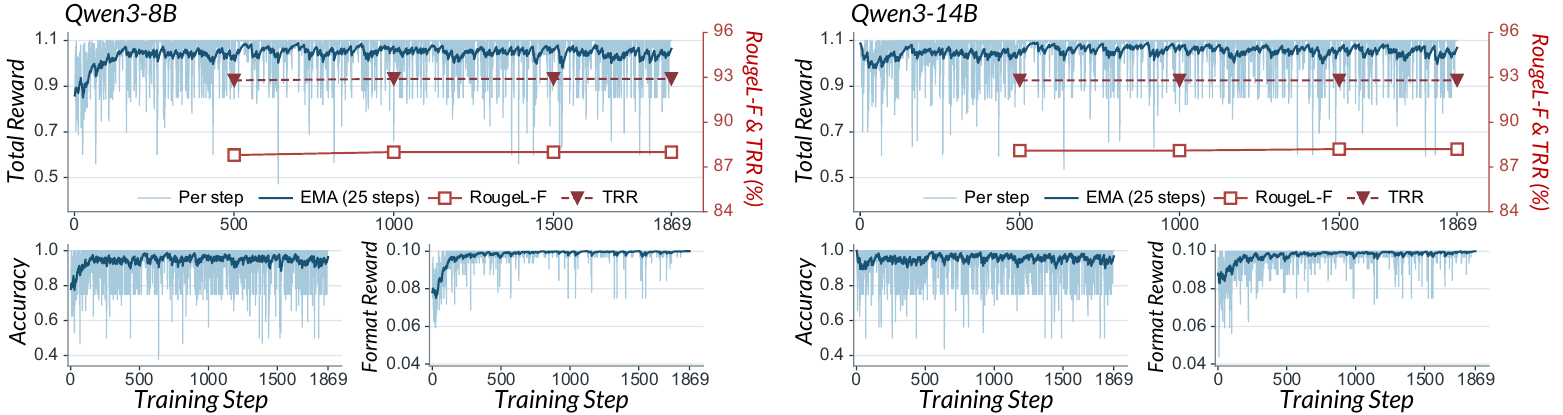}
  \caption{Training dynamics and attack performance of PairLens across training steps on Qwen3-8B and Qwen3-14B.}
  \label{fig_app:grpo}
\end{figure*}

\begin{figure}[t]
  \centering
 \includegraphics[width=1.0\linewidth]{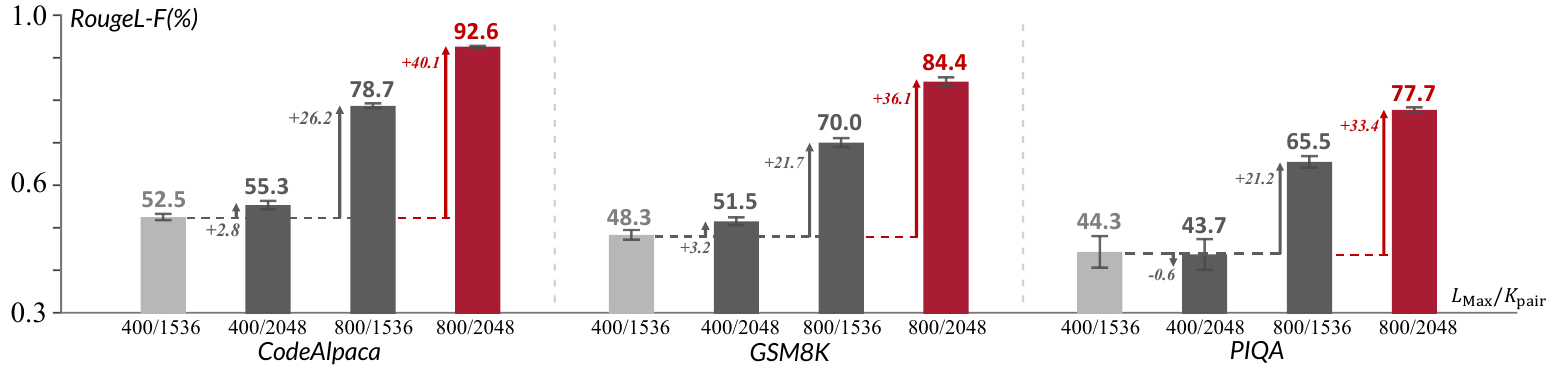}
\caption{Ablation on per-position sample count $K_{\text{pair}}$ and maximum length $L_{\text{max}}$ on Qwen3-14B in the Base Setting.}
  \label{fig_app:ablation_qwen3_14B_weak}
\end{figure}

On the key-value path, the joint down-projection maps the input activation to dimension $d_{ckv} + d_r$ ($576$), comprising a $d_{ckv}$-dimensional compressed key-value latent vector ($d_{ckv}=512$) and a $d_r$-dimensional shared rotary key ($64$). Only the $d_{ckv}$-dimensional latent vector passes through an internal RMSNorm with learned weights $D_{ckv}=\operatorname{diag}(g_{ckv})$ before up-projecting to dimension $n_h(d_c + d_v)$ ($32768$), where each head $i$ yields a $d_c$-dimensional non-rotary key ($128$) and a $d_v$-dimensional value ($128$) via $[W_{kc}^{(i)}, W_{v}^{(i)}]$. Let $\widehat{U}_{kv,1} \in O(d_{ckv})$ denote an orthogonal matrix, and let $\widehat{U}_{kv,2} \in \mathbb{R}^{d_{ckv} \times d_{ckv}}$ and $\widehat{U}_{vo,i} \in \mathbb{R}^{d_v \times d_v}$ denote invertible matrices. Retaining an all-ones latent RMSNorm $\mathbf{1}_{d_{ckv}}$ and pairing with $\widehat{H}_{c,i}, \widehat{R}_{r}, \widehat{H}_{r}$ to preserve query--key inner products, the transformed key-value weights are constructed as
\begin{equation*}
\begin{aligned}
    &\widetilde{W}_{dkv}
    = \widehat{Q}_{dkv} D_g (W_{dkv} + E_{dkv}) \operatorname{blkdiag}\!\left(\widehat{U}_{kv,1}^\top,\, \widehat{R}_{r}\widehat{H}_{r}^{-1}\right),\\
    &\widetilde{D}_{ckv}
    = \widehat{U}_{kv,1} D_{ckv} \widehat{U}_{kv,2},\\
    &\widetilde{W}_{kc}^{(i)}
    = \widehat{U}_{kv,2}^{-1} (W_{kc}^{(i)} + E_{kc}^{(i)}) \widehat{H}_{c,i}^{-1},\\
    &\widetilde{W}_{v}^{(i)}
    = \widehat{U}_{kv,2}^{-1} (W_{v}^{(i)} + E_{v}^{(i)}) \widehat{U}_{vo,i},
\end{aligned}
\end{equation*}
where $\operatorname{blkdiag}(\cdot,\cdot)$ constructs a block-diagonal matrix. Analogously, because $\widehat{U}_{kv,1}$ preserves Euclidean norms without dimension expansion, the internal key-value latent RMSNorm requires no scalar calibration factor $\kappa$, while $\widetilde{D}_{ckv}$ is applied via dense matrix multiplication prior to up-projection.

For the output projection, the concatenated multi-head value representations of dimension $n_h d_v$ ($16384$) are projected back to the residual dimension $d$ ($7168$), partitioned per head into $W_o^{(i)} \in \mathbb{R}^{d_v \times d}$ ($128 \times 7168$). The transformed output weights for each head $i$ are constructed as
\begin{equation*}
    \widetilde{W}_o^{(i)}
    = \widehat{U}_{vo,i}^{-1} (W_o^{(i)} + E_o^{(i)}) \widehat{P},
\end{equation*}
which cancels the head-specific value transformation $\widehat{U}_{vo,i}$ and maps the aggregated attention output back into the $d'$-dimensional obfuscated residual space.

For the output projection, the concatenated multi-head value representations of dimension $n_h d_v$ ($16384$) are projected back to the residual dimension $d$ ($7168$), partitioned per head into $W_o^{(i)} \in \mathbb{R}^{d_v \times d}$ ($128 \times 7168$). The transformed output weights for each head $i$ are constructed as
\begin{equation*}
    \widetilde{W}_o^{(i)}
    = \widehat{U}_{vo,i}^{-1} (W_o^{(i)} + E_o^{(i)}) \widehat{P},
\end{equation*}
which cancels the head-specific value transformation $\widehat{U}_{vo,i}$ and maps the aggregated attention output back into the $d'$-dimensional obfuscated residual space.


\definecolor{FirstRowGray}{HTML}{C7C7C7}
\definecolor{LastRowBlue}{HTML}{DAE3F3}
\definecolor{PositiveGreen}{HTML}{008000}
\definecolor{NegativeRed}{HTML}{FF0000}

\begin{table*}[t]
\centering
\caption{Ablation study on the number of collected samples.
The percentages in parentheses indicate relative changes
in mean scores with respect to the main experimental result in Table~\ref{tab:dense_main}.}
\label{tab_app:ablation_num_length}

\begingroup
\setlength{\tabcolsep}{4pt}
\renewcommand{\arraystretch}{1.0}

\newcommand{\posscore}[3]{%
    #1{\scriptsize $\pm$#2
    \textcolor{PositiveGreen}{(+#3\%)}}}

\newcommand{\negscore}[3]{%
    #1{\scriptsize $\pm$#2
    \textcolor{NegativeRed}{(-#3\%)}}}

\newcommand{\zeroscore}[2]{%
    #1{\scriptsize $\pm$#2 (0.00\%)}}

\resizebox{0.94\textwidth}{!}{%
\begin{tabular}{@{}lccccccccccc}
\toprule
\multirow{2}{*}{\textbf{Model}}
& \multicolumn{2}{c}{\textbf{Noise Setting}}
& \multicolumn{3}{c}{\textbf{CodeAlpaca}}
& \multicolumn{3}{c}{\textbf{GSM8K}}
& \multicolumn{3}{c}{\textbf{PIQA}} \\
\cmidrule(lr){2-3}
\cmidrule(lr){4-6}
\cmidrule(lr){7-9}
\cmidrule(l){10-12}
& $\sigma_e$ & $\rho$
& RougeL-F ($\uparrow$) & Meteor ($\uparrow$) & TRR ($\uparrow$)
& RougeL-F ($\uparrow$) & Meteor ($\uparrow$) & TRR ($\uparrow$)
& RougeL-F ($\uparrow$) & Meteor ($\uparrow$) & TRR ($\uparrow$) \\
\midrule

\rowcolor{FirstRowGray}
\cellcolor{white}\multirow{2}{*}{Llama3-8B}
& 0.5 & 0.05
& \negscore{0.819}{0.009}{0.73}
& \negscore{0.812}{0.016}{2.52}
& \negscore{0.831}{0.010}{1.19}
& \posscore{0.713}{0.007}{1.86}
& \posscore{0.753}{0.008}{0.80}
& \posscore{0.756}{0.005}{1.61}
& \posscore{0.714}{0.005}{1.42}
& \posscore{0.741}{0.012}{0.68}
& \posscore{0.778}{0.003}{2.10} \\

& \cellcolor{LastRowBlue}0.8
& \cellcolor{LastRowBlue}0.05
& \cellcolor{LastRowBlue}\negscore{0.510}{0.004}{13.41}
& \cellcolor{LastRowBlue}\negscore{0.427}{0.004}{18.36}
& \cellcolor{LastRowBlue}\negscore{0.521}{0.007}{14.45}
& \cellcolor{LastRowBlue}\negscore{0.421}{0.004}{8.87}
& \cellcolor{LastRowBlue}\negscore{0.302}{0.003}{21.35}
& \cellcolor{LastRowBlue}\negscore{0.418}{0.001}{14.17}
& \cellcolor{LastRowBlue}\negscore{0.481}{0.008}{6.96}
& \cellcolor{LastRowBlue}\negscore{0.419}{0.012}{12.34}
& \cellcolor{LastRowBlue}\negscore{0.572}{0.001}{4.51} \\

\midrule

\rowcolor{FirstRowGray}
\cellcolor{white}\multirow{2}{*}{\shortstack[l]{Qwen2.5-7B\\-Instruct}}
& 0.5 & 0.05
& \negscore{0.929}{0.006}{0.11}
& \negscore{0.939}{0.007}{0.53}
& \negscore{0.946}{0.005}{0.21}
& \negscore{0.887}{0.002}{1.33}
& \negscore{0.924}{0.006}{2.33}
& \negscore{0.910}{0.003}{1.41}
& \negscore{0.897}{0.003}{0.77}
& \negscore{0.908}{0.000}{1.73}
& \negscore{0.920}{0.001}{0.97} \\

& \cellcolor{LastRowBlue}0.8
& \cellcolor{LastRowBlue}0.05
& \cellcolor{LastRowBlue}\negscore{0.842}{0.004}{5.07}
& \cellcolor{LastRowBlue}\negscore{0.801}{0.005}{8.25}
& \cellcolor{LastRowBlue}\negscore{0.836}{0.006}{6.59}
& \cellcolor{LastRowBlue}\negscore{0.801}{0.004}{7.29}
& \cellcolor{LastRowBlue}\negscore{0.754}{0.008}{15.19}
& \cellcolor{LastRowBlue}\negscore{0.803}{0.004}{8.85}
& \cellcolor{LastRowBlue}\negscore{0.804}{0.003}{6.07}
& \cellcolor{LastRowBlue}\negscore{0.781}{0.002}{8.76}
& \cellcolor{LastRowBlue}\negscore{0.834}{0.002}{5.98} \\

\midrule

\rowcolor{FirstRowGray}
\cellcolor{white}\multirow{2}{*}{\shortstack[l]{Qwen2.5-14B\\-Instruct}}
& 1.0 & 0.05
& \negscore{0.874}{0.008}{8.19}
& \negscore{0.864}{0.007}{8.76}
& \negscore{0.875}{0.004}{8.18}
& \negscore{0.845}{0.003}{0.71}
& \negscore{0.855}{0.008}{6.56}
& \negscore{0.859}{0.006}{4.45}
& \posscore{0.852}{0.000}{8.95}
& \posscore{0.867}{0.005}{3.46}
& \posscore{0.875}{0.003}{11.61} \\

& \cellcolor{LastRowBlue}1.5
& \cellcolor{LastRowBlue}0.10
& \cellcolor{LastRowBlue}\negscore{0.706}{0.004}{7.83}
& \cellcolor{LastRowBlue}\negscore{0.609}{0.008}{5.29}
& \cellcolor{LastRowBlue}\negscore{0.663}{0.006}{3.07}
& \cellcolor{LastRowBlue}\negscore{0.641}{0.005}{1.54}
& \cellcolor{LastRowBlue}\posscore{0.446}{0.001}{2.29}
& \cellcolor{LastRowBlue}\posscore{0.526}{0.001}{13.85}
& \cellcolor{LastRowBlue}\posscore{0.661}{0.004}{18.25}
& \cellcolor{LastRowBlue}\posscore{0.624}{0.003}{27.61}
& \cellcolor{LastRowBlue}\posscore{0.691}{0.005}{46.09} \\

\midrule

\rowcolor{FirstRowGray}
\cellcolor{white}\multirow{2}{*}{\shortstack[l]{Qwen2.5-32B\\-Instruct}}
& 1.0 & 0.05
& \negscore{0.869}{0.003}{8.72}
& \negscore{0.873}{0.002}{8.68}
& \negscore{0.871}{0.002}{8.80}
& \negscore{0.761}{0.003}{12.53}
& \negscore{0.683}{0.011}{25.60}
& \negscore{0.725}{0.011}{20.07}
& \posscore{0.873}{0.004}{8.85}
& \posscore{0.903}{0.005}{7.63}
& \posscore{0.888}{0.007}{12.55} \\

& \cellcolor{LastRowBlue}1.5
& \cellcolor{LastRowBlue}0.10
& \cellcolor{LastRowBlue}\negscore{0.604}{0.009}{28.18}
& \cellcolor{LastRowBlue}\negscore{0.502}{0.012}{38.40}
& \cellcolor{LastRowBlue}\negscore{0.533}{0.008}{35.47}
& \cellcolor{LastRowBlue}\negscore{0.492}{0.005}{35.43}
& \cellcolor{LastRowBlue}\negscore{0.270}{0.003}{61.32}
& \cellcolor{LastRowBlue}\negscore{0.326}{0.003}{52.69}
& \cellcolor{LastRowBlue}\negscore{0.640}{0.010}{9.09}
& \cellcolor{LastRowBlue}\negscore{0.607}{0.012}{6.47}
& \cellcolor{LastRowBlue}\negscore{0.622}{0.011}{4.89} \\

\midrule

\rowcolor{FirstRowGray}
\cellcolor{white}\multirow{2}{*}{Qwen3-8B}
& 0.5 & 0.05
& \negscore{0.963}{0.003}{0.10}
& \zeroscore{0.974}{0.003}
& \zeroscore{0.969}{0.004}
& \posscore{0.932}{0.001}{0.43}
& \posscore{0.973}{0.001}{0.21}
& \posscore{0.953}{0.002}{0.11}
& \posscore{0.942}{0.002}{0.96}
& \zeroscore{0.968}{0.003}
& \posscore{0.956}{0.001}{0.53} \\

& \cellcolor{LastRowBlue}0.8
& \cellcolor{LastRowBlue}0.05
& \cellcolor{LastRowBlue}\posscore{0.960}{0.003}{0.21}
& \cellcolor{LastRowBlue}\posscore{0.971}{0.003}{0.31}
& \cellcolor{LastRowBlue}\posscore{0.963}{0.006}{0.42}
& \cellcolor{LastRowBlue}\posscore{0.933}{0.001}{0.54}
& \cellcolor{LastRowBlue}\posscore{0.971}{0.001}{0.21}
& \cellcolor{LastRowBlue}\zeroscore{0.948}{0.002}
& \cellcolor{LastRowBlue}\posscore{0.936}{0.003}{1.30}
& \cellcolor{LastRowBlue}\posscore{0.962}{0.001}{0.21}
& \cellcolor{LastRowBlue}\posscore{0.943}{0.002}{1.07} \\

\midrule

\rowcolor{FirstRowGray}
\cellcolor{white}\multirow{2}{*}{Qwen3-14B}
& 1.0 & 0.05
& \posscore{0.963}{0.005}{0.21}
& \posscore{0.973}{0.005}{0.52}
& \posscore{0.970}{0.005}{0.31}
& \posscore{0.928}{0.001}{6.79}
& \posscore{0.971}{0.002}{1.57}
& \posscore{0.953}{0.002}{3.25}
& \posscore{0.942}{0.002}{17.75}
& \posscore{0.959}{0.002}{8.48}
& \posscore{0.958}{0.002}{18.71} \\

& \cellcolor{LastRowBlue}1.5
& \cellcolor{LastRowBlue}0.10
& \cellcolor{LastRowBlue}\posscore{0.953}{0.005}{0.11}
& \cellcolor{LastRowBlue}\posscore{0.961}{0.006}{0.31}
& \cellcolor{LastRowBlue}\posscore{0.962}{0.005}{0.21}
& \cellcolor{LastRowBlue}\posscore{0.917}{0.002}{7.76}
& \cellcolor{LastRowBlue}\posscore{0.961}{0.003}{2.78}
& \cellcolor{LastRowBlue}\posscore{0.946}{0.003}{4.88}
& \cellcolor{LastRowBlue}\posscore{0.918}{0.004}{16.94}
& \cellcolor{LastRowBlue}\posscore{0.937}{0.006}{7.09}
& \cellcolor{LastRowBlue}\posscore{0.941}{0.002}{19.11} \\

\midrule

\rowcolor{FirstRowGray}
\cellcolor{white}\multirow{2}{*}{Qwen3-32B}
& 1.0 & 0.05
& \negscore{0.964}{0.005}{0.21}
& \negscore{0.971}{0.006}{0.31}
& \zeroscore{0.972}{0.004}
& \posscore{0.929}{0.002}{5.45}
& \posscore{0.966}{0.003}{1.05}
& \posscore{0.954}{0.002}{2.69}
& \posscore{0.944}{0.001}{17.27}
& \posscore{0.959}{0.001}{10.48}
& \posscore{0.958}{0.001}{17.84} \\

& \cellcolor{LastRowBlue}1.5
& \cellcolor{LastRowBlue}0.10
& \cellcolor{LastRowBlue}\negscore{0.952}{0.004}{0.42}
& \cellcolor{LastRowBlue}\negscore{0.960}{0.007}{0.41}
& \cellcolor{LastRowBlue}\negscore{0.963}{0.003}{0.21}
& \cellcolor{LastRowBlue}\posscore{0.926}{0.005}{5.71}
& \cellcolor{LastRowBlue}\posscore{0.955}{0.003}{1.17}
& \cellcolor{LastRowBlue}\posscore{0.949}{0.002}{2.93}
& \cellcolor{LastRowBlue}\posscore{0.911}{0.005}{15.03}
& \cellcolor{LastRowBlue}\posscore{0.925}{0.006}{6.08}
& \cellcolor{LastRowBlue}\posscore{0.936}{0.002}{18.33} \\

\bottomrule
\end{tabular}%
}
\endgroup
\end{table*}

\definecolor{LastRowGray}{HTML}{c7c7c7}
\definecolor{LastRowBlue}{HTML}{dae3f3}

\begin{table*}[t]
\centering
\caption{Attack performance under the Base setting, using 8, 6, and 8 token IDs across three LLM series, respectively.}
\label{tab_app:base_setting}

\begingroup
\setlength{\tabcolsep}{4pt}
\renewcommand{\arraystretch}{1.0}

\resizebox{0.94\textwidth}{!}{%
\begin{tabular}{@{}lccccccccccc}
\toprule
\multirow{2}{*}{\textbf{Model}}
& \multicolumn{2}{c}{\textbf{Noise Setting}}
& \multicolumn{3}{c}{\textbf{CodeAlpaca}}
& \multicolumn{3}{c}{\textbf{GSM8K}}
& \multicolumn{3}{c}{\textbf{PIQA}} \\
\cmidrule(lr){2-3}
\cmidrule(lr){4-6}
\cmidrule(lr){7-9}
\cmidrule(l){10-12}
& $\sigma_e$ & $\rho$
& RougeL-F ($\uparrow$) & Meteor ($\uparrow$) & TRR ($\uparrow$)
& RougeL-F ($\uparrow$) & Meteor ($\uparrow$) & TRR ($\uparrow$)
& RougeL-F ($\uparrow$) & Meteor ($\uparrow$) & TRR ($\uparrow$) \\
\midrule

\multirow{5}{*}{\shortstack[l]{Llama3-8B\\-Instruct}}
& 0.3 & 0.05
& 0.789 $\pm$ 0.007 & 0.791 $\pm$ 0.012 & 0.821 $\pm$ 0.008
& 0.660 $\pm$ 0.007 & 0.622 $\pm$ 0.006 & 0.682 $\pm$ 0.003
& 0.669 $\pm$ 0.012 & 0.664 $\pm$ 0.025 & 0.753 $\pm$ 0.010 \\

& 0.4 & 0.05
& 0.634 $\pm$ 0.001 & 0.591 $\pm$ 0.008 & 0.673 $\pm$ 0.004
& 0.487 $\pm$ 0.004 & 0.356 $\pm$ 0.004 & 0.489 $\pm$ 0.002
& 0.561 $\pm$ 0.008 & 0.501 $\pm$ 0.011 & 0.660 $\pm$ 0.008 \\

& \cellcolor{LastRowGray}0.5 & \cellcolor{LastRowGray}0.05
& \cellcolor{LastRowGray}0.462 $\pm$ 0.013 & \cellcolor{LastRowGray}0.355 $\pm$ 0.006 & \cellcolor{LastRowGray}0.507 $\pm$ 0.003
& \cellcolor{LastRowGray}0.336 $\pm$ 0.004 & \cellcolor{LastRowGray}0.192 $\pm$ 0.003 & \cellcolor{LastRowGray}0.327 $\pm$ 0.004
& \cellcolor{LastRowGray}0.464 $\pm$ 0.004 & \cellcolor{LastRowGray}0.370 $\pm$ 0.008 & \cellcolor{LastRowGray}0.574 $\pm$ 0.004 \\

& 0.6 & 0.05
& 0.359 $\pm$ 0.005 & 0.229 $\pm$ 0.003 & 0.419 $\pm$ 0.002
& 0.264 $\pm$ 0.003 & 0.133 $\pm$ 0.002 & 0.269 $\pm$ 0.001
& 0.392 $\pm$ 0.008 & 0.290 $\pm$ 0.009 & 0.516 $\pm$ 0.003 \\

& \cellcolor{LastRowBlue}0.8 & \cellcolor{LastRowBlue}0.05
& \cellcolor{LastRowBlue}0.201 $\pm$ 0.004 & \cellcolor{LastRowBlue}0.100 $\pm$ 0.001 & \cellcolor{LastRowBlue}0.231 $\pm$ 0.006
& \cellcolor{LastRowBlue}0.157 $\pm$ 0.007 & \cellcolor{LastRowBlue}0.074 $\pm$ 0.003 & \cellcolor{LastRowBlue}0.133 $\pm$ 0.005
& \cellcolor{LastRowBlue}0.239 $\pm$ 0.001 & \cellcolor{LastRowBlue}0.153 $\pm$ 0.004 & \cellcolor{LastRowBlue}0.364 $\pm$ 0.015 \\

\midrule

\multirow{5}{*}{\shortstack[l]{Qwen2.5-7B\\-Instruct}}
& 0.3 & 0.05
& 0.735 $\pm$ 0.005 & 0.627 $\pm$ 0.002 & 0.700 $\pm$ 0.004
& 0.642 $\pm$ 0.005 & 0.423 $\pm$ 0.012 & 0.503 $\pm$ 0.014
& 0.763 $\pm$ 0.001 & 0.716 $\pm$ 0.006 & 0.785 $\pm$ 0.004 \\

& 0.4 & 0.05
& 0.730 $\pm$ 0.008 & 0.618 $\pm$ 0.004 & 0.696 $\pm$ 0.005
& 0.644 $\pm$ 0.006 & 0.434 $\pm$ 0.008 & 0.522 $\pm$ 0.012
& 0.767 $\pm$ 0.004 & 0.716 $\pm$ 0.007 & 0.786 $\pm$ 0.006 \\

& \cellcolor{LastRowGray}0.5 & \cellcolor{LastRowGray}0.05
& \cellcolor{LastRowGray}0.724 $\pm$ 0.008 & \cellcolor{LastRowGray}0.606 $\pm$ 0.004 & \cellcolor{LastRowGray}0.685 $\pm$ 0.007
& \cellcolor{LastRowGray}0.644 $\pm$ 0.006 & \cellcolor{LastRowGray}0.438 $\pm$ 0.006 & \cellcolor{LastRowGray}0.521 $\pm$ 0.010
& \cellcolor{LastRowGray}0.760 $\pm$ 0.003 & \cellcolor{LastRowGray}0.708 $\pm$ 0.003 & \cellcolor{LastRowGray}0.780 $\pm$ 0.004 \\

& 0.6 & 0.05
& 0.710 $\pm$ 0.006 & 0.588 $\pm$ 0.005 & 0.669 $\pm$ 0.007
& 0.644 $\pm$ 0.004 & 0.426 $\pm$ 0.004 & 0.506 $\pm$ 0.008
& 0.750 $\pm$ 0.004 & 0.702 $\pm$ 0.005 & 0.772 $\pm$ 0.005 \\

& \cellcolor{LastRowBlue}0.8 & \cellcolor{LastRowBlue}0.05
& \cellcolor{LastRowBlue}0.671 $\pm$ 0.006 & \cellcolor{LastRowBlue}0.523 $\pm$ 0.002 & \cellcolor{LastRowBlue}0.612 $\pm$ 0.004
& \cellcolor{LastRowBlue}0.623 $\pm$ 0.003 & \cellcolor{LastRowBlue}0.382 $\pm$ 0.005 & \cellcolor{LastRowBlue}0.458 $\pm$ 0.008
& \cellcolor{LastRowBlue}0.727 $\pm$ 0.003 & \cellcolor{LastRowBlue}0.669 $\pm$ 0.002 & \cellcolor{LastRowBlue}0.749 $\pm$ 0.003 \\

\midrule

\multirow{5}{*}{\shortstack[l]{Qwen2.5-14B\\-Instruct}}
& 0.5 & 0.05
& 0.933 $\pm$ 0.002 & 0.925 $\pm$ 0.006 & 0.931 $\pm$ 0.002
& 0.845 $\pm$ 0.001 & 0.912 $\pm$ 0.002 & 0.889 $\pm$ 0.001
& 0.730 $\pm$ 0.010 & 0.807 $\pm$ 0.009 & 0.726 $\pm$ 0.011 \\

& 0.8 & 0.05
& 0.849 $\pm$ 0.002 & 0.775 $\pm$ 0.001 & 0.795 $\pm$ 0.005
& 0.791 $\pm$ 0.003 & 0.787 $\pm$ 0.007 & 0.785 $\pm$ 0.005
& 0.664 $\pm$ 0.013 & 0.621 $\pm$ 0.024 & 0.598 $\pm$ 0.014 \\

& \cellcolor{LastRowGray}1.0 & \cellcolor{LastRowGray}0.05
& \cellcolor{LastRowGray}0.712 $\pm$ 0.005 & \cellcolor{LastRowGray}0.531 $\pm$ 0.015 & \cellcolor{LastRowGray}0.587 $\pm$ 0.014
& \cellcolor{LastRowGray}0.661 $\pm$ 0.008 & \cellcolor{LastRowGray}0.454 $\pm$ 0.015 & \cellcolor{LastRowGray}0.471 $\pm$ 0.012
& \cellcolor{LastRowGray}0.485 $\pm$ 0.022 & \cellcolor{LastRowGray}0.402 $\pm$ 0.027 & \cellcolor{LastRowGray}0.385 $\pm$ 0.017 \\

& 1.2 & 0.05
& 0.537 $\pm$ 0.006 & 0.297 $\pm$ 0.009 & 0.393 $\pm$ 0.010
& 0.406 $\pm$ 0.007 & 0.160 $\pm$ 0.001 & 0.191 $\pm$ 0.004
& 0.278 $\pm$ 0.009 & 0.162 $\pm$ 0.009 & 0.192 $\pm$ 0.007 \\

& \cellcolor{LastRowBlue}1.5 & \cellcolor{LastRowBlue}0.10
& \cellcolor{LastRowBlue}0.192 $\pm$ 0.006 & \cellcolor{LastRowBlue}0.054 $\pm$ 0.002 & \cellcolor{LastRowBlue}0.197 $\pm$ 0.008
& \cellcolor{LastRowBlue}0.036 $\pm$ 0.005 & \cellcolor{LastRowBlue}0.007 $\pm$ 0.001 & \cellcolor{LastRowBlue}0.016 $\pm$ 0.002
& \cellcolor{LastRowBlue}0.022 $\pm$ 0.004 & \cellcolor{LastRowBlue}0.013 $\pm$ 0.002 & \cellcolor{LastRowBlue}0.021 $\pm$ 0.002 \\

\midrule

\multirow{5}{*}{\shortstack[l]{Qwen2.5-32B\\-Instruct}}
& 0.5 & 0.05
& 0.828 $\pm$ 0.011 & 0.811 $\pm$ 0.015 & 0.825 $\pm$ 0.012
& 0.660 $\pm$ 0.004 & 0.564 $\pm$ 0.010 & 0.626 $\pm$ 0.009
& 0.639 $\pm$ 0.014 & 0.606 $\pm$ 0.018 & 0.603 $\pm$ 0.011 \\

& 0.8 & 0.05
& 0.804 $\pm$ 0.013 & 0.758 $\pm$ 0.021 & 0.780 $\pm$ 0.016
& 0.624 $\pm$ 0.002 & 0.518 $\pm$ 0.004 & 0.568 $\pm$ 0.005
& 0.609 $\pm$ 0.011 & 0.580 $\pm$ 0.015 & 0.581 $\pm$ 0.013 \\

& \cellcolor{LastRowGray}1.0 & \cellcolor{LastRowGray}0.05
& \cellcolor{LastRowGray}0.753 $\pm$ 0.009 & \cellcolor{LastRowGray}0.675 $\pm$ 0.021 & \cellcolor{LastRowGray}0.697 $\pm$ 0.015
& \cellcolor{LastRowGray}0.538 $\pm$ 0.007 & \cellcolor{LastRowGray}0.351 $\pm$ 0.009 & \cellcolor{LastRowGray}0.397 $\pm$ 0.008
& \cellcolor{LastRowGray}0.536 $\pm$ 0.017 & \cellcolor{LastRowGray}0.441 $\pm$ 0.025 & \cellcolor{LastRowGray}0.473 $\pm$ 0.019 \\

& 1.2 & 0.05
& 0.694 $\pm$ 0.005 & 0.580 $\pm$ 0.012 & 0.600 $\pm$ 0.010
& 0.422 $\pm$ 0.008 & 0.206 $\pm$ 0.007 & 0.246 $\pm$ 0.007
& 0.431 $\pm$ 0.013 & 0.324 $\pm$ 0.018 & 0.368 $\pm$ 0.014 \\

& \cellcolor{LastRowBlue}1.5 & \cellcolor{LastRowBlue}0.10
& \cellcolor{LastRowBlue}0.433 $\pm$ 0.004 & \cellcolor{LastRowBlue}0.253 $\pm$ 0.005 & \cellcolor{LastRowBlue}0.336 $\pm$ 0.005
& \cellcolor{LastRowBlue}0.245 $\pm$ 0.008 & \cellcolor{LastRowBlue}0.079 $\pm$ 0.006 & \cellcolor{LastRowBlue}0.110 $\pm$ 0.007
& \cellcolor{LastRowBlue}0.206 $\pm$ 0.012 & \cellcolor{LastRowBlue}0.109 $\pm$ 0.009 & \cellcolor{LastRowBlue}0.146 $\pm$ 0.009 \\

\midrule

\multirow{5}{*}{Qwen3-8B}
& 0.3 & 0.05
& 0.960 $\pm$ 0.005 & 0.970 $\pm$ 0.005 & 0.967 $\pm$ 0.005
& 0.922 $\pm$ 0.001 & 0.966 $\pm$ 0.002 & 0.949 $\pm$ 0.001
& 0.924 $\pm$ 0.002 & 0.951 $\pm$ 0.001 & 0.945 $\pm$ 0.001 \\

& 0.4 & 0.05
& 0.959 $\pm$ 0.004 & 0.968 $\pm$ 0.004 & 0.965 $\pm$ 0.004
& 0.921 $\pm$ 0.001 & 0.962 $\pm$ 0.003 & 0.947 $\pm$ 0.002
& 0.921 $\pm$ 0.003 & 0.947 $\pm$ 0.002 & 0.944 $\pm$ 0.001 \\

& \cellcolor{LastRowGray}0.5 & \cellcolor{LastRowGray}0.05
& \cellcolor{LastRowGray}0.952 $\pm$ 0.004 & \cellcolor{LastRowGray}0.963 $\pm$ 0.005 & \cellcolor{LastRowGray}0.957 $\pm$ 0.005
& \cellcolor{LastRowGray}0.913 $\pm$ 0.002 & \cellcolor{LastRowGray}0.959 $\pm$ 0.002 & \cellcolor{LastRowGray}0.941 $\pm$ 0.002
& \cellcolor{LastRowGray}0.911 $\pm$ 0.002 & \cellcolor{LastRowGray}0.938 $\pm$ 0.001 & \cellcolor{LastRowGray}0.933 $\pm$ 0.002 \\

& 0.6 & 0.05
& 0.943 $\pm$ 0.002 & 0.948 $\pm$ 0.007 & 0.945 $\pm$ 0.007
& 0.905 $\pm$ 0.002 & 0.951 $\pm$ 0.002 & 0.934 $\pm$ 0.003
& 0.899 $\pm$ 0.004 & 0.924 $\pm$ 0.004 & 0.921 $\pm$ 0.002 \\

& \cellcolor{LastRowBlue}0.8 & \cellcolor{LastRowBlue}0.05
& \cellcolor{LastRowBlue}0.902 $\pm$ 0.004 & \cellcolor{LastRowBlue}0.884 $\pm$ 0.007 & \cellcolor{LastRowBlue}0.881 $\pm$ 0.005
& \cellcolor{LastRowBlue}0.867 $\pm$ 0.005 & \cellcolor{LastRowBlue}0.897 $\pm$ 0.002 & \cellcolor{LastRowBlue}0.885 $\pm$ 0.002
& \cellcolor{LastRowBlue}0.841 $\pm$ 0.003 & \cellcolor{LastRowBlue}0.823 $\pm$ 0.002 & \cellcolor{LastRowBlue}0.844 $\pm$ 0.001 \\

\midrule

\multirow{5}{*}{Qwen3-14B}
& 0.5 & 0.05
& 0.963 $\pm$ 0.004 & 0.970 $\pm$ 0.004 & 0.968 $\pm$ 0.004
& 0.876 $\pm$ 0.003 & 0.958 $\pm$ 0.002 & 0.924 $\pm$ 0.002
& 0.814 $\pm$ 0.007 & 0.899 $\pm$ 0.002 & 0.813 $\pm$ 0.006 \\

& 0.8 & 0.05
& 0.958 $\pm$ 0.005 & 0.965 $\pm$ 0.005 & 0.963 $\pm$ 0.005
& 0.876 $\pm$ 0.002 & 0.956 $\pm$ 0.003 & 0.919 $\pm$ 0.002
& 0.805 $\pm$ 0.004 & 0.892 $\pm$ 0.005 & 0.801 $\pm$ 0.006 \\

& \cellcolor{LastRowGray}1.0 & \cellcolor{LastRowGray}0.05
& \cellcolor{LastRowGray}0.926 $\pm$ 0.002 & \cellcolor{LastRowGray}0.933 $\pm$ 0.004 & \cellcolor{LastRowGray}0.938 $\pm$ 0.003
& \cellcolor{LastRowGray}0.844 $\pm$ 0.010 & \cellcolor{LastRowGray}0.906 $\pm$ 0.009 & \cellcolor{LastRowGray}0.883 $\pm$ 0.006
& \cellcolor{LastRowGray}0.777 $\pm$ 0.006 & \cellcolor{LastRowGray}0.779 $\pm$ 0.007 & \cellcolor{LastRowGray}0.758 $\pm$ 0.007 \\

& 1.2 & 0.05
& 0.903 $\pm$ 0.001 & 0.897 $\pm$ 0.004 & 0.911 $\pm$ 0.002
& 0.820 $\pm$ 0.006 & 0.866 $\pm$ 0.007 & 0.851 $\pm$ 0.006
& 0.737 $\pm$ 0.009 & 0.706 $\pm$ 0.014 & 0.675 $\pm$ 0.011 \\

& \cellcolor{LastRowBlue}1.5 & \cellcolor{LastRowBlue}0.10
& \cellcolor{LastRowBlue}0.734 $\pm$ 0.003 & \cellcolor{LastRowBlue}0.576 $\pm$ 0.004 & \cellcolor{LastRowBlue}0.670 $\pm$ 0.002
& \cellcolor{LastRowBlue}0.667 $\pm$ 0.006 & \cellcolor{LastRowBlue}0.597 $\pm$ 0.007 & \cellcolor{LastRowBlue}0.635 $\pm$ 0.005
& \cellcolor{LastRowBlue}0.510 $\pm$ 0.011 & \cellcolor{LastRowBlue}0.398 $\pm$ 0.018 & \cellcolor{LastRowBlue}0.424 $\pm$ 0.014 \\

\midrule

\multirow{5}{*}{Qwen3-32B}
& 0.5 & 0.05
& 0.966 $\pm$ 0.004 & 0.974 $\pm$ 0.005 & 0.972 $\pm$ 0.004
& 0.882 $\pm$ 0.004 & 0.957 $\pm$ 0.002 & 0.928 $\pm$ 0.002
& 0.806 $\pm$ 0.005 & 0.894 $\pm$ 0.002 & 0.814 $\pm$ 0.006 \\

& 0.8 & 0.05
& 0.959 $\pm$ 0.006 & 0.966 $\pm$ 0.007 & 0.967 $\pm$ 0.005
& 0.888 $\pm$ 0.005 & 0.942 $\pm$ 0.004 & 0.924 $\pm$ 0.003
& 0.819 $\pm$ 0.005 & 0.820 $\pm$ 0.008 & 0.775 $\pm$ 0.009 \\

& \cellcolor{LastRowGray}1.0 & \cellcolor{LastRowGray}0.05
& \cellcolor{LastRowGray}0.950 $\pm$ 0.005 & \cellcolor{LastRowGray}0.955 $\pm$ 0.008 & \cellcolor{LastRowGray}0.960 $\pm$ 0.005
& \cellcolor{LastRowGray}0.888 $\pm$ 0.006 & \cellcolor{LastRowGray}0.930 $\pm$ 0.004 & \cellcolor{LastRowGray}0.918 $\pm$ 0.003
& \cellcolor{LastRowGray}0.819 $\pm$ 0.004 & \cellcolor{LastRowGray}0.813 $\pm$ 0.008 & \cellcolor{LastRowGray}0.760 $\pm$ 0.008 \\

& 1.2 & 0.05
& 0.932 $\pm$ 0.006 & 0.931 $\pm$ 0.009 & 0.941 $\pm$ 0.006
& 0.874 $\pm$ 0.004 & 0.912 $\pm$ 0.004 & 0.902 $\pm$ 0.003
& 0.756 $\pm$ 0.011 & 0.737 $\pm$ 0.014 & 0.691 $\pm$ 0.014 \\

& \cellcolor{LastRowBlue}1.5 & \cellcolor{LastRowBlue}0.10
& \cellcolor{LastRowBlue}0.826 $\pm$ 0.003 & \cellcolor{LastRowBlue}0.751 $\pm$ 0.005 & \cellcolor{LastRowBlue}0.781 $\pm$ 0.003
& \cellcolor{LastRowBlue}0.746 $\pm$ 0.009 & \cellcolor{LastRowBlue}0.673 $\pm$ 0.004 & \cellcolor{LastRowBlue}0.689 $\pm$ 0.007
& \cellcolor{LastRowBlue}0.583 $\pm$ 0.015 & \cellcolor{LastRowBlue}0.482 $\pm$ 0.021 & \cellcolor{LastRowBlue}0.489 $\pm$ 0.017 \\

\bottomrule
\end{tabular}%
}
\endgroup
\end{table*}

\section{Additional Experimental Results}
\subsection{Details of Learning-Based Inverter}
\label{section_app:sip}
\noindent\textbf{Auxiliary Data and Evaluation Scenarios.}
To train the learning-based inverter, we construct a 13,493-sample auxiliary dataset by combining the test splits of CNN-DailyMail news~\cite{CNNdaily} (11,490 samples) and CodeAlpaca~\cite{codealpaca} (2,003 samples): the former broadens token coverage across general-domain vocabulary, while the latter familiarizes the inverter with question--answering and instruction-following formats. Crucially, our attack evaluation on CodeAlpaca targets its training split, ensuring strict disjointness from the auxiliary training data. Holding out $10\%$ from each source for validation yields 12,143 training samples (10,341 from CNN-DailyMail and 1,802 from CodeAlpaca) and 1,350 validation samples (1,149 and 201, respectively); we shuffle the corpus and select the checkpoint with the best validation performance for downstream inversion. In our experiments, we evaluate text reconstruction across three target datasets: CodeAlpaca simulates a distribution-aware scenario where the adversary has approximate knowledge of the victim's data distribution, whereas GSM8K~\cite{gsm8k} and PIQA~\cite{piqa} represent distribution-agnostic scenarios with unknown victim distributions. As demonstrated in our main experiments, the inverter generalizes effectively and achieves strong reconstruction performance even on the out-of-distribution GSM8K and PIQA benchmarks.

\noindent\textbf{Architecture and Training Configuration.}
For each target LLM, the inverter accepts input representations matching the model's native hidden dimension $d$ and processes them through a unidirectional GRU~\cite{GRU} with a hidden size of $4096$, followed by a linear projection layer over the vocabulary. A dropout layer with a rate of $0.1$ is placed between the GRU output and the linear layer during training and disabled during evaluation. Across all models, we train the inverter for $3$ epochs using the AdamW optimizer\cite{adamw} with a constant learning rate of $10^{-3}$, a weight decay of $10^{-5}$, a micro-batch size of $16$, and $2$ gradient accumulation steps (yielding an effective batch size of $32$). The training dynamics of the inverter are illustrated in Figure~\ref{fig:sip}.

\subsection{Selection of Attack Position}
We select the position immediately after the first decoder layer to perform inversion as it delivers the strongest reconstruction performance. As shown in Figure~\ref{fig:multi_sip}, across all seven evaluated models and five candidate depths (after $1$, $3$, $5$, $7$, and $9$ decoder layers), inverting representations after the first decoder layer consistently achieves the highest \text{RougeL-F}, whereas deeper positions yield progressively lower scores.

\subsection{Attacking the STIP Scheme}
\label{section_app:stip}
\noindent\textbf{Scenario Setup.}
STIP targets a split-inference scenario. Unlike Twist, it employs permutations (a sparse linear transformation without cross-channel mixing) rather than dense linear transformations; however, because its threat model is formulated as a three-party protocol, we cannot directly treat it as a white-box setting. Instead, we consider a semi-white-box setting~\cite{bisr} in which the model developer fine-tunes an open-source model, and the model obfuscated for the cloud service provider is the fine-tuned version $\mathcal{M}'$. Acting as the malicious party, the cloud service provider aims to compromise user privacy while having access only to $\widetilde{\mathcal{M}}'$ and the weights of the base open-source model.

To simulate the model developer's behavior under this semi-white-box assumption, we post-train the base model via reinforcement learning for one epoch ($1{,}869$ global steps) on the GSM8K dataset using Group Relative Policy Optimization (GRPO)~\cite{grpo} in BF16 precision to induce parameter shift. Specifically, we apply LoRA~\cite{lora} with rank $r = 32$ and $\alpha = 64$, using a learning rate of $1 \times 10^{-6}$, a KL penalty coefficient $\beta = 0.04$, and rewards of $0.1$ for format compliance and $1$ for answer correctness. Each update processes $4$ prompts with a group size of $8$ ($32$ parallel completions in total), sampled with a maximum completion length of $4{,}096$, a temperature of $0.6$, top-$p = 0.95$, and top-$k = 20$; optimization is performed with a per-device batch size of $4$ and $8$ gradient accumulation steps, corresponding to an effective batch size of $32$.

\noindent\textbf{Attack Effectiveness on the STIP Scheme.}
We conduct experiments on Qwen3-8B and Qwen3-14B, and, launching \textit{PairLens} against the checkpoints at global steps $500$, $1{,}000$, $1{,}500$, and $1{,}869$ under the exact same split-inference configuration as in the main text. As shown in Figure~\ref{fig_app:grpo}, attack performance remains virtually unchanged as training steps increase, demonstrating the robustness of \textit{PairLens} to parameter drift: it remains highly effective even when the model used for obfuscation deviates from the open-source checkpoint. The attack is evaluated on GSM8K, while the inverter is still trained under the standard setup on the test sets of CNN/DailyMail and CodeAlpaca.

\subsection{Additional Ablation Studies}
\label{section_app:ablation}

\noindent\textbf{Impact of Per-Position Sample Count and Maximum Sequence Length.}
\label{app:sample_length_ablation}
We further study how the number of collected samples per position $K_{\text{pair}}$ and the maximum sequence length $L_{\text{max}}$ affect attack performance under both the Probe-Augmented and Base settings.

In the Probe-Augmented Setting, expanding the collection budget beyond our default configuration ($K_{\text{pair}}=1536, L_{\text{max}}=400$) sporadically improves reconstruction and lowers scores across most configurations in Table~\ref{tab_app:ablation_num_length}. We conjecture that once \textit{EchoProbe} supplies sufficient paired tokens, collecting extra samples brings marginal gain while potentially amplifying estimation noise, and greater sequence lengths suffer from more severe perturbations to positional encodings.

In contrast, enlarging both parameters yields substantial gains in the Base Setting, where available known tokens are scarce. Figure~\ref{fig_app:ablation_qwen3_14B_weak} reports the results on Qwen3-14B across $L_{\text{max}} \in \{400, 800\}$ and $K_{\text{pair}} \in \{1536, 2048\}$. Increasing $(L_{\text{max}}, K_{\text{pair}})$ from $(400, 1536)$ to $(800, 2048)$ raises RougeL-F by $40.1$, $36.1$, and $33.4$ percentage points on CodeAlpaca, GSM8K, and PIQA, respectively. Specifically, doubling $L_{\text{max}}$ from $400$ to $800$ accounts for the primary jump, while increasing $K_{\text{pair}}$ from $1536$ to $2048$ further boosts RougeL-F by $12.2$--$14.4$ percentage points at $L_{\text{max}}=800$, compensating for the limited token diversity through longer contexts and denser sampling.

\subsection{Attack Performance under the Base Setting}
\label{app:base_setting_results}

Table~\ref{tab_app:base_setting} reports the attack results across all seven dense LLMs under the Base Setting, using only the $8$, $6$, and $8$ known token IDs from the Llama3, Qwen2.5, and Qwen3 chat templates, respectively. Under the default noise settings, \textit{PairLens} remains highly effective across all evaluated models and benchmarks. However, when evaluated under our elevated noise configurations, reconstruction performance degrades noticeably on several models, such as Llama3-8B-Instruct and Qwen2.5-14B-Instruct, highlighting the benefit of expanding token pairs via \textit{EchoProbe} under stronger perturbations.

\end{document}